\pdfoutput=1
\documentclass[11pt,a4paper]{article}

\usepackage[utf8]{inputenc}
\usepackage[T1]{fontenc}
\usepackage{lmodern}
\usepackage[margin=2cm]{geometry}
\usepackage{microtype}
\usepackage{amsmath,amssymb}
\usepackage{upgreek}
\usepackage{siunitx}
\usepackage{booktabs}
\usepackage{graphicx}
\usepackage{placeins}

\usepackage[font=small,labelfont=bf]{caption}
\usepackage{authblk}
\usepackage[numbers,sort&compress]{natbib}

\usepackage{xcolor}
\usepackage{tikz}
\usetikzlibrary{arrows.meta,calc,angles,quotes,positioning,shapes.geometric,decorations.pathmorphing,fit,backgrounds,patterns}
\usepackage{pgfplots}
\pgfplotsset{compat=1.16}

\usepackage{url}
\usepackage[colorlinks=true,allcolors=blue!60!black]{hyperref}

\definecolor{crCol}{RGB}{200,60,40}
\definecolor{grCol}{RGB}{30,100,180}
\definecolor{nuCol}{RGB}{40,140,70}
\definecolor{apCol}{RGB}{150,80,160}

\title{\bfseries Water Cherenkov Radiation Detectors: Principles, Instrumentation, Simulation, and Applications}
\author[1,2]{Luiz Augusto Stuani Pereira\thanks{\href{mailto:luizstuani@uaf.ufcg.edu.br}{luizstuani@uaf.ufcg.edu.br}}}
\affil[1]{Centro de Ciências Naturais e Humanas, Universidade Federal do ABC, Av.\ dos Estados, 5001, Santo André, 09210-580, SP, Brazil}
\affil[2]{Unidade Acadêmica de Física, Universidade Federal de Campina Grande, R.\ Aprígio Veloso, 882, Campina Grande, 58429-900, PB, Brazil}
\date{}

\begin{document}
\maketitle

\begin{abstract}
Water Cherenkov detectors (WCDs) convert the faint, prompt, and directional light emitted by relativistic charged particles in water into measurable electronic signals and have become a cornerstone technology of particle and astroparticle physics. The same detection principle is used in instruments that span more than four orders of magnitude in instrumented volume, from the $\sim$12\,m$^3$ stations of the Pierre Auger Observatory to the hundreds-of-kiloton underground detectors of the Super- and Hyper-Kamiokande family, and from wide-field gamma-ray surveys at high altitude to compact devices for reactor monitoring. Yet the literature describing the underlying radiation physics, the instrumentation, and the simulation tools is fragmented across experiment-specific design reports and proceedings. This review presents a unified, radiation-physics-centered account of water Cherenkov detection. We derive the emission, threshold, and photon-yield relations in water and discuss how the optical properties of the medium shape the detectable signal. We survey detector geometries (single- and double-layer tanks, segmented ponds, underground caverns, and modular concepts), construction materials, and water-purification strategies, and compare photosensor technologies (large-area PMTs, microchannel-plate PMTs, multi-PMT modules, silicon photomultipliers) together with wavelength-shifting and chemical-doping techniques. We describe signal formation, particle identification, muon tagging, ring-imaging reconstruction, and calibration, with the quantitative relations that govern resolution and statistical performance. We then review the Monte Carlo chain that connects air-shower generators, Geant4-based optical-photon transport, and detector-response parameterizations, including machine-learning surrogates. Applications in cosmic-ray physics, ground-based gamma-ray astronomy, neutrino physics, and emerging applied uses are summarized with an emphasis on detector configuration rather than on physics results. We close with the open challenges in cost scaling, photosensor development, simulation fidelity, machine-learning reconstruction, and multi-messenger operation. Schematic figures illustrate the main concepts, and comparative tables collect the principal parameters of representative experiments.

\medskip
\noindent\textbf{Keywords:} water Cherenkov detectors, Cherenkov radiation, extensive air showers, gamma-ray astronomy, neutrino detection, photosensors, Geant4, Monte Carlo simulation
\end{abstract}

\section{Introduction}
\label{sec:introduction}

The detection of ionizing radiation through the Cherenkov effect is one of the most enduring and productive techniques in experimental physics. When a charged particle traverses a transparent dielectric medium with a velocity exceeding the phase velocity of light in that medium, it emits a characteristic cone of electromagnetic radiation, first studied systematically by Cherenkov in the 1930s \cite{Cherenkov1934,Cherenkov1937} (for a historical account, see \cite{Jelley1955,Bolotovsky2009}) and explained theoretically shortly afterwards by Frank and Tamm \cite{FrankTamm1937}. Water is inexpensive, non-toxic, optically transparent over the relevant wavelength range, and trivially scalable to enormous volumes, which makes it an almost ideal radiator. Detectors built around large volumes of water instrumented with photosensors, the Water Cherenkov Detectors (WCDs) that are the subject of this review, have since become a cornerstone technology spanning particle physics, astroparticle physics, and, increasingly, applied radiation detection.

\begin{figure}[htbp]
\centering
\resizebox{\linewidth}{!}{%
\begin{tikzpicture}[
  box/.style={draw,rounded corners=2pt,thick,align=center,font=\footnotesize,minimum height=1.05cm,minimum width=2.05cm,fill=blue!6},
  arr/.style={-{Latex[length=3pt]},thick,gray!60!black},
  tick/.style={thick},
  lab/.style={font=\scriptsize,align=center}]
\node[box,fill=red!8]    (a) at (0,0)    {Primary\\ ($\gamma$, CR, $\nu$)};
\node[box]               (b) at (2.7,0)  {Interaction /\\ shower};
\node[box,fill=cyan!12]  (c) at (5.4,0)  {Cherenkov\\ emission};
\node[box,fill=cyan!12]  (d) at (8.1,0)  {Light transport\\ \& collection};
\node[box,fill=gray!15]  (e) at (10.8,0) {Photosensor\\ (PMT, SiPM)};
\node[box,fill=gray!15]  (f) at (13.5,0) {Digitization\\ \& DAQ};
\node[box,fill=green!10] (g) at (16.2,0) {Reconstruction\\ \& calibration};
\foreach \x/\y in {a/b,b/c,c/d,d/e,e/f,f/g}{\draw[arr] (\x) -- (\y);}
\node[lab,anchor=north] at (5.4,-0.75) {Sec.~\ref{sec:cherenkov_physics}};
\node[lab,anchor=north] at (8.1,-0.75) {Secs.~\ref{sec:detector_design}, \ref{sec:photosensors}};
\node[lab,anchor=north] at (10.8,-0.75) {Sec.~\ref{sec:photosensors}};
\node[lab,anchor=north] at (16.2,-0.75) {Sec.~\ref{sec:signal_reconstruction}};
\node[lab,anchor=north] at (2.7,-0.75) {Sec.~\ref{sec:simulation}};
\draw[decorate,decoration={brace,amplitude=4pt,mirror},thick,gray!60!black] (-1.0,-1.55) -- (16.2+1.0,-1.55)
   node[midway,below=4pt,font=\footnotesize\itshape,text=gray!50!black] {Monte Carlo simulation (Geant4, CORSIKA, WCSim, \dots) models every link of the chain (Sec.~\ref{sec:simulation})};
\def\yl{-4.3}
\draw[thick,-{Latex}] (-1.0,\yl) -- (17.6,\yl);
\newcommand{\msup}[3]{\draw[thick] (#1,\yl-0.1) -- (#1,\yl+0.1);
  \node[lab,anchor=south] at (#1,\yl+0.12) {\textbf{#2}\\ #3};}
\newcommand{\msdn}[3]{\draw[thick] (#1,\yl-0.1) -- (#1,\yl+0.1);
  \node[lab,anchor=north] at (#1,\yl-0.12) {\textbf{#2}\\ #3};}
\msup{0.2}{1934}{Cherenkov\\ observation}
\msdn{1.8}{1937}{Frank--Tamm\\ theory}
\msup{3.4}{1967--87}{Haverah Park\\ water-tank array}
\msdn{5.0}{1987}{SN1987A\\ (Kamiokande-II, IMB)}
\msup{6.7}{1998}{Super-K:\\ $\nu$ oscillations}
\msdn{8.3}{2000}{SNO,\\ Milagro}
\msup{10.0}{2004}{Auger SD\\ data taking}
\msdn{11.7}{2015}{HAWC\\ full array}
\msup{13.4}{2021}{LHAASO\\ WCDA}
\msdn{15.1}{$\sim$2028}{Hyper-K start\\ (planned)}
\msup{16.7}{future}{SWGO\\ construction}
\end{tikzpicture}%
}
\caption{Roadmap of water Cherenkov detection. Upper panel: the signal chain from the primary particle to the physics result, with pointers to the sections of this review in which each link is discussed. Lower panel: selected milestones in the development of the technique, from the discovery and theory of Cherenkov radiation \cite{Cherenkov1934,Cherenkov1937,FrankTamm1937}, through the pioneering water-tank arrays and underground detectors \cite{Lawrence1991HP,Hirata1987,Bionta1987,SuperK1998Osc,SNO2000,Milagro2000}, to the current and planned facilities \cite{PierreAuger2015NIM,HAWCCrab2017,LHAASOWCDA2021,HyperK2018,SWGO2019}. Dates for planned facilities are indicative and subject to change.}
\label{fig:roadmap}
\end{figure}
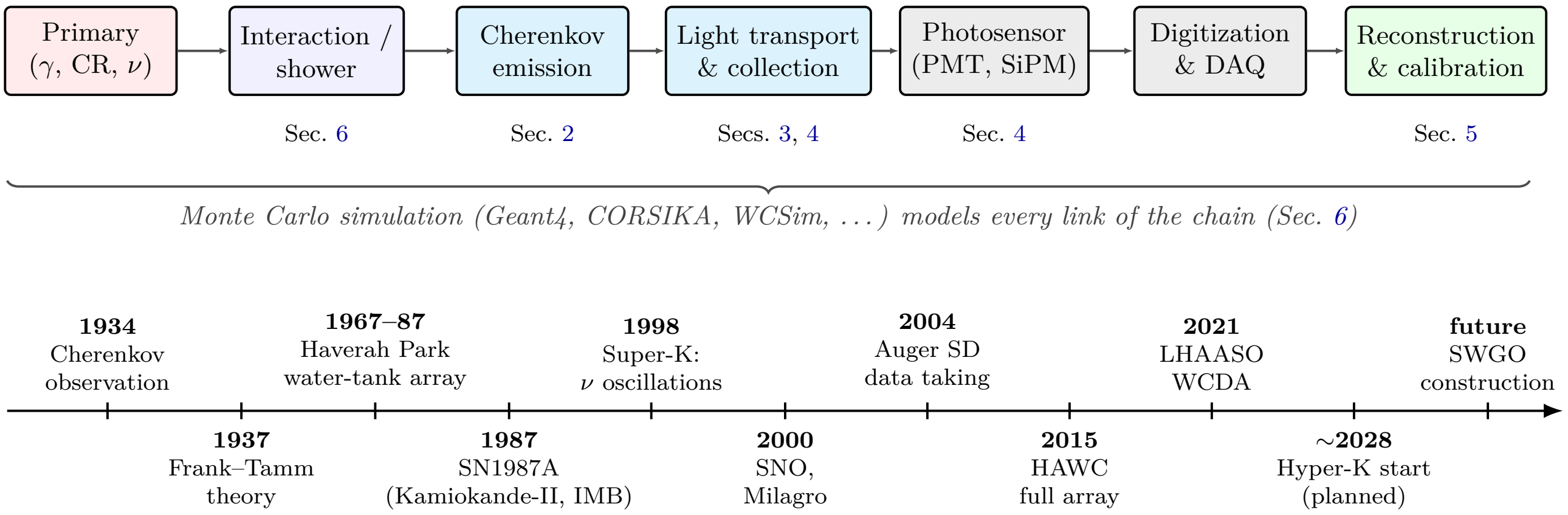

The historical roots of the technique are broader than often stated. Water-tank arrays were already used to sample extensive air showers at Haverah Park in the 1960s--1980s \cite{Lawrence1991HP}, in parallel with the large underground water detectors that were originally conceived to search for nucleon decay and that went on to detect the neutrino burst from SN1987A \cite{Hirata1987,Bionta1987} and to establish atmospheric-neutrino oscillations \cite{SuperK1998Osc}. Heavy-water and wide-field gamma-ray instruments such as SNO \cite{SNO2000} and Milagro \cite{Milagro2000} extended the approach to solar neutrinos and to TeV gamma rays, respectively (Fig.~\ref{fig:roadmap}). Two lineages, the surface air-shower array and the deep underground ring-imaging detector, therefore evolved in parallel around the same radiation-physics foundation.

The appeal of the WCD lies in a rare combination of properties. The radiator costs almost nothing and poses no environmental hazard; the Cherenkov signal is prompt, directional, and related in a well-understood way to the path length and velocity of the radiating particle; and the same basic principle scales across more than four orders of magnitude in volume. A single surface-array station of the Pierre Auger Observatory contains roughly \SI{12}{m^3} of water \cite{PierreAuger2015NIM}, whereas Super-Kamiokande holds \SI{50}{kton} \cite{SuperK2003} and its successor, Hyper-Kamiokande, is designed for a total mass of \SI{258}{kton}, of which about \SI{187}{kton} constitutes the fiducial volume \cite{HyperK2018}. Despite this vast range in scale and scientific purpose, all of these instruments rest on the same foundation: the generation, propagation, and detection of Cherenkov photons in water.

Notwithstanding the maturity and ubiquity of the technique, the literature describing it is fragmented. Detailed accounts of detector design, photosensor selection, water purification, calibration, and simulation are typically distributed across experiment-specific technical design reports, conference proceedings, and internal collaboration notes, each written from the standpoint of a particular application. Existing reviews and monographs cover neighboring ground, including Cherenkov radiation and its applications in general \cite{Jelley1958}, ring-imaging counters based on gaseous and aerogel radiators \cite{YpsilantisSeguinot1994}, general particle-detector textbooks \cite{Grupen2008,KolanoskiWermes2020}, ultrahigh-energy cosmic rays \cite{LetessierSelvonStanev2011}, air-shower physics \cite{Engel2011EAS}, and TeV gamma-ray astronomy \cite{Hinton2009TeVA}. As summarized in Table~\ref{tab:prior_reviews}, these works treat either a single scientific domain, a single class of radiators, or detectors in general, and, to the best of our knowledge, none places water Cherenkov detection, across all of its application domains, at the center.

\begin{table}[htbp]
\centering
\caption{Representative earlier treatments of Cherenkov detection and neighboring topics, and the way in which the present review differs. The comparison is qualitative, refers to the primary emphasis of each work, and is not exhaustive.}
\label{tab:prior_reviews}
\small
\begin{tabular}{p{3.3cm}p{5.0cm}p{5.6cm}}
\toprule
Reference & Primary emphasis & Complement provided by this review \\
\midrule
Jelley \cite{Jelley1958} & Cherenkov radiation and its general applications & Water as radiator, large-volume instrumentation, modern photosensors and simulation \\
Ypsilantis \& Seguinot \cite{YpsilantisSeguinot1994} & Theory of ring-imaging counters with gas and aerogel radiators & Bulk water volumes, calorimetric (non-imaging) operation, air-shower arrays \\
Grupen \& Shwartz \cite{Grupen2008}; Kolanoski \& Wermes \cite{KolanoskiWermes2020} & General principles of particle detectors & Dedicated treatment of WCD design, calibration, and simulation across applications \\
Letessier-Selvon \& Stanev \cite{LetessierSelvonStanev2011} & Physics of ultrahigh-energy cosmic rays & Detector physics of the water-Cherenkov surface array, independent of the science results \\
Hinton \& Hofmann \cite{Hinton2009TeVA} & TeV gamma-ray astronomy (mostly imaging telescopes) & Wide-field water-Cherenkov arrays, double-layer muon tagging \\
Engel \textit{et al.} \cite{Engel2011EAS} & Air showers and hadronic interactions & Detector response, signal formation, and simulation interfaces in WCDs \\
\bottomrule
\end{tabular}
\end{table}

The present review aims to fill that gap. Its organizing principle is the physics of Cherenkov detection in water rather than any one scientific goal, and it deliberately draws examples from across the full breadth of WCD applications so that the common technological thread becomes visible. The timing is opportune, because several next-generation facilities are under construction or in commissioning. The Southern Wide-field Gamma-ray Observatory (SWGO) has selected Pampa La Bola, in the Atacama Astronomical Park in Chile at an altitude of \SI{4770}{m}, as its site, with a planned footprint of about \SI{1}{km^2}, and is preparing an on-site pathfinder with double-layer tanks \cite{SWGO2019,SWGOManufacture2023,SWGOFinal2025}. Hyper-Kamiokande is under construction in Japan, with a fiducial region of about \SI{187}{kton} to be instrumented with 20{,}000 20-inch PMTs and 808 multi-PMT modules (the 2018 baseline foresaw 40{,}000 20-inch PMTs \cite{HyperK2018}); at the time of writing, the start of operation is scheduled for 2028 \cite{HyperK2018,HyperKPMT2020,HyperKmPMT2025}. The JUNO experiment in China employs a \SI{40}{kton} ultrapure-water Cherenkov veto instrumented with microchannel-plate photomultipliers \cite{JUNOWCD2026}. The Pierre Auger Observatory has completed the installation of the AugerPrime surface detectors, small PMTs, and upgraded electronics across its array and has entered its second phase of data taking, which is expected to extend operations by roughly a decade \cite{AugerPrime2016,AugerPrimeStatus2025}. The LHAASO water Cherenkov detector array is producing frontier results in gamma-ray astronomy \cite{LHAASOWCDA2021}. A consolidated reference that synthesizes the state of the art across these efforts is therefore particularly valuable at this moment.

The scope of this review is defined by radiation physics and instrumentation rather than by astrophysical or particle-physics results. Section~\ref{sec:cherenkov_physics} develops the fundamental physics of Cherenkov radiation in water, including photon yield, spectral and angular distributions, and the optical properties of the medium. Section~\ref{sec:detector_design} surveys detector geometries, construction materials, water purification, and environmental considerations. Section~\ref{sec:photosensors} reviews the photosensor technologies that convert Cherenkov light into measurable signals. Section~\ref{sec:signal_reconstruction} treats signal formation, particle identification, event reconstruction, and calibration, with the relations that govern resolution. Section~\ref{sec:simulation} discusses Monte Carlo simulation frameworks, with particular attention to Geant4. Section~\ref{sec:applications} presents the major application domains and representative experiments. Section~\ref{sec:challenges} discusses current challenges and future directions, and Section~\ref{sec:conclusions} offers concluding remarks. Throughout, the scientific context of each application is sketched only briefly, with the emphasis on the detector physics that unites them.

\section{Cherenkov Radiation in Water: Fundamental Physics}
\label{sec:cherenkov_physics}

\subsection{Theoretical framework}
\label{subsec:frank_tamm}

\begin{figure}[htbp]
\centering
\resizebox{\linewidth}{!}{%
\begin{tikzpicture}[>=Latex]
\begin{scope}[scale=0.86,transform shape,local bounding box=A]
\def\tankw{6.4}\def\tankh{4.4}\def\ryell{0.75}
\coordinate (BL) at (0,0);\coordinate (BR) at (\tankw,0);
\coordinate (TL) at (0,\tankh);\coordinate (TR) at (\tankw,\tankh);
\coordinate (TC) at (\tankw/2,\tankh);
\begin{scope}
  \clip (0,0) -- (0,\tankh) arc (180:360:{\tankw/2} and \ryell) -- (\tankw,0)
        arc (0:-180:{\tankw/2} and \ryell) -- cycle;
  \fill[blue!12] (0,-\ryell) rectangle (\tankw,\tankh);
  \foreach \yy in {0.6,1.4,2.2,3.0,3.8}{\draw[blue!20,very thin] (0,\yy)--(\tankw,\yy);}
\end{scope}
\draw[thick] (BL)--(TL);
\draw[thick] (BR)--(TR);
\draw[thick] (\tankw,0) arc (0:-180:{\tankw/2} and \ryell);
\draw[thick,dashed] (0,0) arc (180:0:{\tankw/2} and \ryell);
\draw[thick] (TC) ellipse ({\tankw/2} and \ryell);
\node[anchor=west,font=\scriptsize,gray!55!black,align=left] at (\tankw+0.12,3.3){reflective liner\\(Tyvek)};
\draw[gray!55!black,->,thin] (\tankw+0.08,3.3)--(\tankw-0.12,3.35);
\foreach \px in {1.35,3.2,5.05}{
   \fill[gray!35] (\px,0.16) ++(-0.3,0) arc (180:360:0.3 and 0.17);
   \draw[thick,gray!50!black] (\px,0.16) ++(-0.3,0) arc (180:360:0.3 and 0.17);
   \draw[gray!50!black,thin] (\px-0.3,0.16)--(\px+0.3,0.16);}
\node[anchor=east,font=\scriptsize,gray!55!black] at (-0.1,0.55){PMTs};
\draw[gray!55!black,->,thin] (-0.08,0.55)--(1.0,0.26);
\coordinate (Pin)  at (1.85,\tankh+0.6);
\coordinate (Pentry) at (2.15,\tankh-0.02);
\coordinate (Pend) at (4.55,0.75);
\draw[->,very thick,red!75!black] (Pin)--(Pend);
\node[red!70!black,font=\small,anchor=south west] at ($(Pin)+(-0.1,0.02)$){charged particle};
\coordinate (Pc) at ($(Pentry)!0.5!(Pend)$);
\fill[red!75!black] (Pc) circle (0.05);
\def\trackang{-56.5}
\def\cang{41.2}\def\Lcone{2.45}
\coordinate (fwd)   at ($(Pc)+({\trackang}:1.6)$);
\coordinate (edgeA) at ($(Pc)+({\trackang+\cang}:\Lcone)$);
\coordinate (edgeB) at ($(Pc)+({\trackang-\cang}:\Lcone)$);
\fill[cyan!30,opacity=0.45] (Pc)--(edgeA)
     arc ({\trackang+\cang}:{\trackang-\cang}:\Lcone)--cycle;
\draw[blue!60!black,thick] (Pc)--(edgeA);
\draw[blue!60!black,thick] (Pc)--(edgeB);
\draw[blue!60!black,thick] (edgeA) arc ({\trackang+\cang}:{\trackang-\cang}:\Lcone);
\draw[red!60!black,dotted] (Pc)--(fwd);
\pic[draw,"$\theta_C$",angle radius=0.85cm,angle eccentricity=1.55,font=\small,black]
   {angle=fwd--Pc--edgeA};
\foreach \t in {0.2,0.5,0.8}{
  \coordinate (ph) at ($(edgeA)!\t!(edgeB)$);
  \draw[cyan!55!black,-{Latex[length=2.4pt]},thin] (Pc)--(ph);}
\node[blue!60!black,font=\small,align=center] at ($(Pc)+(1.75,0.2)$){Cherenkov\\wavefront};
\node[font=\bfseries,anchor=south west] at (-0.6,\tankh+0.9) {(a)};
\end{scope}
\begin{scope}
\begin{axis}[
   at={(A.south east)},anchor=south west,xshift=2.5cm,yshift=0.15cm,
   width=7.6cm, height=6.0cm,
   xlabel={particle velocity $\beta = v/c$},
   ylabel={Cherenkov angle $\theta_C$ (deg)},
   xmin=0.6, xmax=1.0, ymin=0, ymax=48,
   domain=0.7519:1.0, samples=200,
   axis lines=left,
   xtick={0.6,0.7,0.8,0.9,1.0},ytick={0,10,20,30,40},
   clip=false,]
\addplot[blue!60!black,very thick]{acos(1/(1.33*x))};
\addplot[red!60!black,dashed,thick] coordinates {(0.75188,0)(0.75188,48)};
\node[red!60!black,anchor=west,font=\footnotesize,align=left] at (axis cs:0.635,15)
   {threshold\\ $\beta=\tfrac{1}{n}\approx0.752$};
\addplot[gray,dotted,very thick] coordinates {(0.6,41.24)(1.0,41.24)};
\node[gray!60!black,anchor=south east,font=\footnotesize] at (axis cs:1.0,41.6)
   {$\theta_{C}^{\max}\approx41.2^\circ$};
\addplot[mark=*,only marks,blue!60!black] coordinates {(1.0,41.24)};
\end{axis}
\node[font=\bfseries] at ($(A.south east)+(1.0,5.2)$) {(b)};
\end{scope}
\end{tikzpicture}%
}
\caption{Cherenkov emission in a water Cherenkov detector and the dependence of the emission angle on particle velocity. (a)~A relativistic charged particle enters a cylindrical water tank along an inclined trajectory and, while its reduced velocity $\beta = v/c$ exceeds $1/n$, radiates a cone of Cherenkov light of half-angle $\theta_C$ about its direction of motion, with $\cos\theta_C = 1/(n\beta)$, where $n$ is the refractive index of water. The wavefront propagates forward and is collected by the photomultiplier tubes (PMTs) on the tank floor, after direct paths and reflections off the diffusively reflective liner. (b)~The Cherenkov angle in water ($n \approx 1.33$) as a function of $\beta$, computed from Eq.~\eqref{eq:cherenkov_angle}, showing the emission threshold at $\beta = 1/n \approx 0.752$ and the saturation towards $\theta_C^{\max}\approx 41.2^\circ$ for ultrarelativistic particles ($\beta \to 1$).}
\label{fig:cherenkov_geometry}
\end{figure}
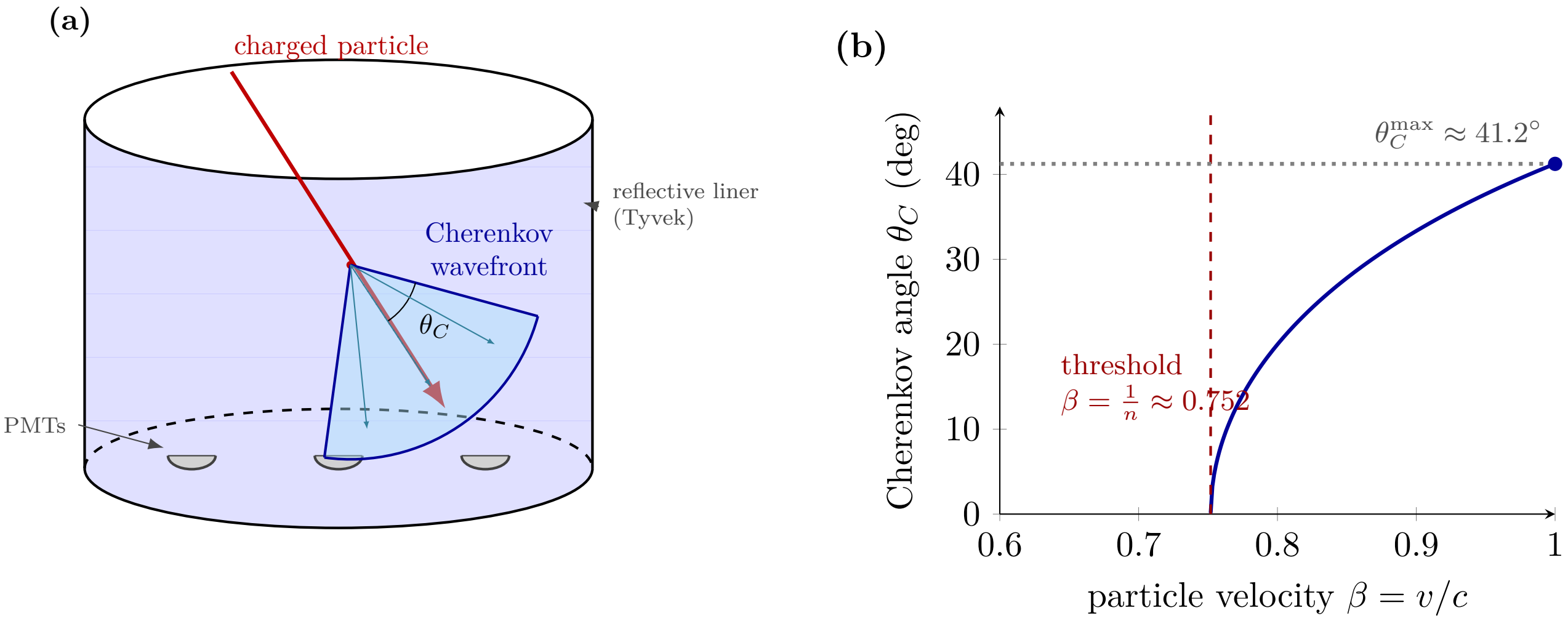

Cherenkov radiation arises when a charged particle moves through a dielectric medium of refractive index $n$ with a speed $v=\beta c$ that exceeds the phase velocity of light in that medium, $c/n$ \cite{FrankTamm1937,Jackson1999,Cherenkov1937}. The moving charge polarizes the medium along its path; when the coherence condition $\beta n > 1$ is satisfied, the resulting time-varying dipole fields add constructively along a wavefront, producing a coherent cone of radiation. The half-angle $\theta_C$ of this cone, measured with respect to the particle trajectory, is fixed by the geometric relation
\begin{equation}
    \cos\theta_C = \frac{1}{n\beta},
    \label{eq:cherenkov_angle}
\end{equation}
which follows directly from the requirement of constructive interference \cite{FrankTamm1937,Jackson1999,Bolotovsky2009}. For a fully relativistic particle ($\beta \rightarrow 1$) in water ($n \approx 1.33$ in the visible), the maximum Cherenkov angle is approximately $41.2^\circ$. Figure~\ref{fig:cherenkov_geometry} illustrates the emission geometry in a water Cherenkov detector together with the dependence of the emission angle on velocity.

The spectral and intensity distribution of the radiation is given by the Frank--Tamm result \cite{FrankTamm1937,Jackson1999,PDG2024,Jelley1958}. The number of photons $N$ emitted per unit path length $x$ per unit wavelength $\lambda$ by a particle of charge $ze$ is
\begin{equation}
    \frac{\mathrm{d}^2 N}{\mathrm{d}x\,\mathrm{d}\lambda}
    = \frac{2\pi\alpha z^2}{\lambda^2}
      \left(1 - \frac{1}{\beta^2 n^2(\lambda)}\right)
    = \frac{2\pi\alpha z^2}{\lambda^2}\,\sin^2\theta_C(\lambda),
    \label{eq:frank_tamm}
\end{equation}
where $\alpha$ is the fine-structure constant. Two features of Eq.~\eqref{eq:frank_tamm} are of central importance for detector design. First, the emission spectrum scales as $\lambda^{-2}$, so the photon yield is strongly weighted towards short wavelengths; in the absence of absorption, the ultraviolet dominates. Second, the yield depends on velocity only through $\sin^2\theta_C$, which rises rapidly from zero at threshold and saturates for ultrarelativistic particles. This near-saturation is what makes the WCD, in many regimes, a counter of relativistic particles rather than a spectrometer of their individual energies.

\subsection{Cherenkov threshold}
\label{subsec:threshold}

The condition $\beta n > 1$ defines a velocity threshold $\beta_{\mathrm{thr}} = 1/n$ below which no Cherenkov light is produced. Expressed in terms of the particle energy, the threshold kinetic energy of a particle of rest mass $m$ is
\begin{equation}
    T_{\mathrm{thr}} = mc^2\left(\gamma_{\mathrm{thr}}-1\right), \qquad
    \gamma_{\mathrm{thr}} = \frac{n}{\sqrt{n^2-1}},
    \label{eq:threshold}
\end{equation}
and the corresponding momentum is $p_{\mathrm{thr}} = m\beta_{\mathrm{thr}}\gamma_{\mathrm{thr}}c$. In water, $\beta_{\mathrm{thr}} \approx 0.752$ and $\gamma_{\mathrm{thr}}\approx 1.52$. For electrons, the threshold kinetic energy is only about \SI{0.26}{MeV}, so essentially all electrons and positrons produced in electromagnetic showers radiate; for muons, the threshold momentum is about \SI{120}{MeV/c}, and for protons about \SI{1070}{MeV/c}. The strong mass dependence of the threshold is exploited directly in several detector concepts: a light, relativistic electron radiates copiously, while a heavier particle of the same momentum may fall below threshold, providing an intrinsic particle-discrimination handle. Because different references quote the threshold as a momentum, a total energy, or a kinetic energy, and adopt slightly different values of $n$ (typically $1.33$--$1.34$), some spread appears in the literature. Table~\ref{tab:thresholds} lists internally consistent values computed from Eq.~\eqref{eq:threshold} for $n = 1.33$, using rest masses from the Particle Data Group \cite{PDG2024}; the general treatment of Cherenkov thresholds can be found in \cite{Jelley1958,Leo1994}.

\begin{table}[htbp]
\centering
\caption{Cherenkov threshold parameters in water for selected charged particles, computed for a refractive index $n = 1.33$ (giving $\beta_{\mathrm{thr}} = 1/n = 0.752$ and $\gamma_{\mathrm{thr}}=1.517$). The threshold momentum is $p_{\mathrm{thr}} = mc\,\beta_{\mathrm{thr}}\gamma_{\mathrm{thr}}$, the total energy $E_{\mathrm{thr}} = \gamma_{\mathrm{thr}} m c^2$, and the kinetic energy $T_{\mathrm{thr}} = E_{\mathrm{thr}} - mc^2$. Rest masses from \cite{PDG2024}.}
\label{tab:thresholds}
\begin{tabular}{lcccc}
\toprule
Particle & $mc^2$ (\si{MeV}) & $p_{\mathrm{thr}}$ (\si{MeV/c}) & $E_{\mathrm{thr}}$ (\si{MeV}) & $T_{\mathrm{thr}}$ (\si{MeV}) \\
\midrule
Electron & 0.511 & 0.58 & 0.78 & 0.26 \\
Muon     & 105.7 & 120  & 160  & 55   \\
Pion     & 139.6 & 159  & 212  & 72   \\
Kaon     & 493.7 & 563  & 749  & 255  \\
Proton   & 938.3 & 1070 & 1423 & 485  \\
\bottomrule
\end{tabular}
\end{table}

\subsection{Optical properties of water}
\label{subsec:water_optics}

Because the useful Cherenkov signal must propagate from its point of emission to a photosensor, the optical properties of water are as important to detector performance as the emission physics itself. Three properties dominate: the refractive index and its dispersion, the absorption length, and the scattering length. Each is wavelength-dependent, and it is their combined action across the emission band that determines how much light, carrying how much directional information, ultimately reaches the photosensors.

The refractive index of water varies with wavelength from roughly $1.34$ in the near-ultraviolet to $1.33$ in the visible. This dispersion has two consequences. First, through Eq.~\eqref{eq:cherenkov_angle}, it makes the Cherenkov angle itself weakly wavelength-dependent, so that the emission cone is slightly chromatic; in a ring-imaging detector, this contributes an irreducible width to the reconstructed ring. Second, through Eq.~\eqref{eq:frank_tamm}, it modulates the emission spectrum. For most WCD purposes, the dispersion is a small effect compared with absorption and scattering, but it sets a floor on the achievable angular resolution in large ring-imaging detectors. A subtlety worth noting is the distinction between the phase and group refractive indices: the Cherenkov angle is set by the phase velocity and hence the phase index, whereas the propagation of a photon wave packet, and therefore its arrival time, is governed by the group index, which in water is appreciably larger \cite{IceCube2001GroupPhase}; timing reconstruction in large detectors must use the group index consistently.

More consequential for large detectors is absorption. In ultrapure water, the absorption length exceeds \SI{100}{m} between roughly \SI{400}{nm} and \SI{450}{nm} \cite{PopeAndFry1997}, precisely the wavelength region where photomultiplier quantum efficiency peaks. It falls steeply in the red, where vibrational overtone absorption of the water molecule dominates, and in the ultraviolet, where it is limited by the intrinsic absorption bands of water and by any dissolved organic content \cite{QuickendenIrvin1980,Mason2016UV}. Since the Pope and Fry measurements cover only \SIrange{380}{700}{nm} \cite{PopeAndFry1997}, the ultraviolet behavior must be taken from dedicated measurements \cite{QuickendenIrvin1980,Mason2016UV}. The practical implication is that although the Frank--Tamm spectrum favors the ultraviolet, the detectable spectrum is confined to a window of roughly \SIrange{300}{550}{nm}, bounded below by water and photosensor-window absorption and above by declining photosensor sensitivity. The exact position of the short-wavelength cutoff depends sensitively on water purity: parts-per-billion levels of dissolved organics or colored ions can shorten the ultraviolet absorption length dramatically, which is one reason the purification and monitoring systems of large detectors are held to such demanding standards.

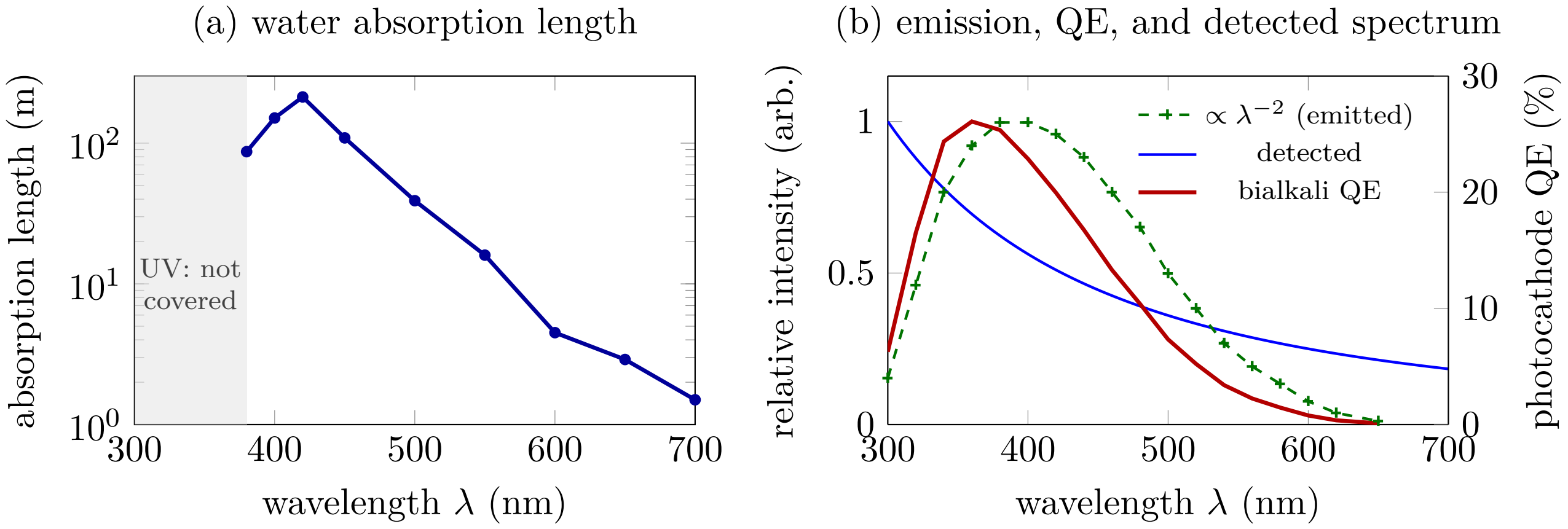
\begin{figure}[htbp]
\centering
\resizebox{\linewidth}{!}{%
\begin{tikzpicture}
\begin{axis}[
  name=abs,
  width=7.4cm,height=5.2cm,
  xlabel={wavelength $\lambda$ (nm)},
  ylabel={absorption length (m)},
  ylabel near ticks,
  xmin=300,xmax=700,ymin=1,ymax=300,
  ymode=log,
  title={(a) water absorption length},
]
\addplot[blue!60!black,very thick,mark=*,mark size=1.1pt] coordinates {
 (380,87)(400,151)(420,213)(450,109)(500,39)(550,16)(600,4.5)(650,2.9)(700,1.5)};
\fill[gray!20,opacity=0.6] (axis cs:300,1) rectangle (axis cs:380,300);
\node[font=\scriptsize,align=center,gray!50!black] at (axis cs:340,10) {UV: not\\ covered};
\end{axis}
\begin{axis}[
  name=ft,at={(abs.south east)},anchor=south west,xshift=2.0cm,
  width=7.4cm,height=5.2cm,
  xlabel={wavelength $\lambda$ (nm)},
  ylabel={relative intensity (arb.)},
  ylabel near ticks,
  axis y line*=left,
  xmin=300,xmax=700,ymin=0,ymax=1.15,
  title={(b) emission, QE, and detected spectrum},
]
\addplot[blue,thick,domain=300:700,samples=80]{(300/x)^2};
\label{plt:emit}
\addplot[red!70!black,very thick] coordinates {
 (300,0.240)(320,0.633)(340,0.934)(360,1.000)(380,0.972)(400,0.877)
 (420,0.765)(440,0.642)(460,0.510)(480,0.398)(500,0.281)(520,0.200)
 (540,0.130)(560,0.086)(580,0.056)(600,0.030)(620,0.014)(650,0.004)};
\label{plt:det}
\end{axis}
\begin{axis}[
  at={(abs.south east)},anchor=south west,xshift=2.0cm,
  width=7.4cm,height=5.2cm,
  axis y line*=right,axis x line=none,
  ylabel={photocathode QE (\%)},
  ylabel near ticks,
  xmin=300,xmax=700,ymin=0,ymax=30,
  legend style={font=\scriptsize,at={(0.97,0.97)},anchor=north east,draw=none,fill=none},
]
\addplot[green!45!black,thick,dashed,mark=+,mark size=1.6pt] coordinates {
 (300,4)(320,12)(340,20)(360,24)(380,26)(400,26)(420,25)(440,23)(460,20)
 (480,17)(500,13)(520,10)(540,7)(560,5)(580,3.5)(600,2)(620,1)(650,0.3)};
\addlegendimage{/pgfplots/refstyle=plt:emit}\addlegendentry{$\propto\lambda^{-2}$ (emitted)}
\addlegendimage{/pgfplots/refstyle=plt:det}\addlegendentry{detected}
\addlegendentry{bialkali QE}
\end{axis}
\end{tikzpicture}%
}
\caption{Optical properties of water and the resulting effective Cherenkov detection window. (a)~Absorption length of pure water as a function of wavelength, plotted from the data of Pope and Fry \cite{PopeAndFry1997}, which cover 380--700\,nm; the absorption length exceeds $100$\,m between roughly 400 and 450\,nm and falls steeply towards the red. The shaded region below 380\,nm is not covered by that data set (see \cite{QuickendenIrvin1980,Mason2016UV}). (b)~The Frank--Tamm emission spectrum ($\propto\lambda^{-2}$, blue, left axis), the quantum-efficiency curve of a representative bialkali photocathode (green dashed, right axis; digitized from the characteristic response of a Hamamatsu R5912-type tube \cite{Kaptanoglu2018R5912}), and the resulting detected spectrum (red, left axis) obtained by folding the emission with this response. The detected-spectrum curve is schematic and does not include the wavelength-dependent water transmission. Although emission favors short wavelengths, detection is confined to a window of roughly 300--550\,nm, peaking near 350--400\,nm.}
\label{fig:water_optics}
\end{figure}

Scattering further shapes the propagation of Cherenkov light. Rayleigh scattering, with its characteristic $\lambda^{-4}$ dependence, arises from microscopic density fluctuations in the water itself and redistributes short-wavelength photons in direction without absorbing them; it blurs the sharp Cherenkov ring in large detectors while preserving the total photon count, and because of its steep wavelength dependence, it affects the ultraviolet far more than the visible. Mie scattering from suspended particulates, by contrast, is only weakly wavelength-dependent and becomes significant when water purity degrades or when biological growth introduces micron-scale scatterers; its control is one of the principal motivations for the purification systems described in Section~\ref{subsec:water_quality}. The two mechanisms have different consequences for reconstruction: Rayleigh scattering preserves photons but degrades their directional information, whereas absorption removes them outright, and a well-designed detector distinguishes and monitors both. The interplay of absorption and scattering means that the effective attenuation length of a real detector is a continuously monitored figure of merit rather than a fixed material constant, and its stability over time is one of the clearest indicators of detector health. Figure~\ref{fig:water_optics} shows the absorption length of pure water alongside the Frank--Tamm emission spectrum and the detected spectrum that results from folding the emission with the photocathode response.

\subsection{Cherenkov photon yield}
\label{subsec:photon_yield}

Integrating Eq.~\eqref{eq:frank_tamm} over the detectable wavelength window gives the number of photons available for detection per unit track length. For a relativistic particle ($\beta \approx 1$), the Cherenkov angle is essentially constant across the visible band, so the integral separates, and the number of emitted photons per unit path length between wavelengths $\lambda_1$ and $\lambda_2$ is
\begin{equation}
    \frac{\mathrm{d}N}{\mathrm{d}x} = 2\pi\alpha z^2 \sin^2\theta_C
      \left(\frac{1}{\lambda_1} - \frac{1}{\lambda_2}\right),
    \label{eq:integrated_yield}
\end{equation}
where the $\lambda^{-2}$ weighting has been integrated to give the difference of reciprocal wavelengths, making explicit the strong preference for the short-wavelength end of the band \cite{FrankTamm1937,Jackson1999,PDG2024,Jelley1958}. For a singly charged particle with $\beta\approx1$ in water, $\sin^2\theta_C = 1-1/n^2 \approx 0.43$. Evaluating Eq.~\eqref{eq:integrated_yield} between $\lambda_1 = \SI{300}{nm}$ and $\lambda_2 = \SI{600}{nm}$ gives about $3\times10^{2}$ photons per centimeter of track, and extending the lower bound into the ultraviolet increases this substantially. These are the photons \emph{emitted}; the number ultimately detected is far smaller.

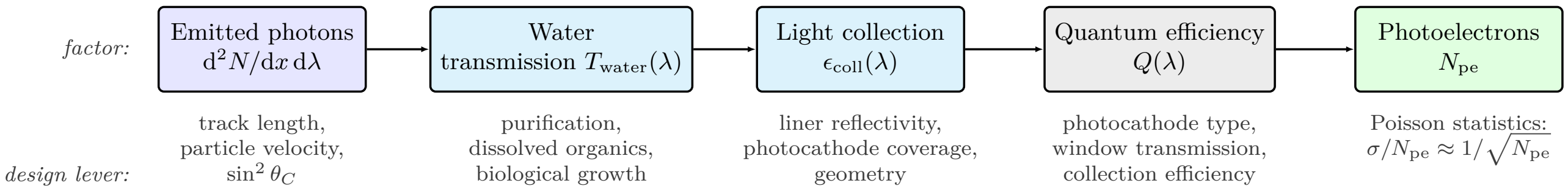
\begin{figure}[htbp]
\centering
\resizebox{\linewidth}{!}{%
\begin{tikzpicture}[
  st/.style={draw,rounded corners=2pt,thick,align=center,font=\footnotesize,minimum height=1.1cm,minimum width=2.7cm},
  lv/.style={font=\scriptsize,align=center,text=gray!45!black},
  arr/.style={-{Latex[length=3pt]},thick}]
\node[st,fill=blue!10]   (n0) at (0,0)    {Emitted photons\\ $\mathrm{d}^2N/\mathrm{d}x\,\mathrm{d}\lambda$};
\node[st,fill=cyan!12]   (n1) at (3.9,0)  {Water\\ transmission $T_\mathrm{water}(\lambda)$};
\node[st,fill=cyan!12]   (n2) at (7.8,0)  {Light collection\\ $\epsilon_\mathrm{coll}(\lambda)$};
\node[st,fill=gray!15]   (n3) at (11.7,0) {Quantum efficiency\\ $Q(\lambda)$};
\node[st,fill=green!12]  (n4) at (15.6,0) {Photoelectrons\\ $N_\mathrm{pe}$};
\foreach \a/\b in {n0/n1,n1/n2,n2/n3,n3/n4}{\draw[arr] (\a) -- (\b);}
\node[lv,anchor=north] at (n0.south) [yshift=-0.15cm] {track length,\\ particle velocity,\\ $\sin^2\theta_C$};
\node[lv,anchor=north] at (n1.south) [yshift=-0.15cm] {purification,\\ dissolved organics,\\ biological growth};
\node[lv,anchor=north] at (n2.south) [yshift=-0.15cm] {liner reflectivity,\\ photocathode coverage,\\ geometry};
\node[lv,anchor=north] at (n3.south) [yshift=-0.15cm] {photocathode type,\\ window transmission,\\ collection efficiency};
\node[lv,anchor=north] at (n4.south) [yshift=-0.15cm] {Poisson statistics:\\ $\sigma/N_\mathrm{pe}\approx1/\sqrt{N_\mathrm{pe}}$};
\node[font=\scriptsize\itshape,anchor=east,text=gray!45!black] at (-1.6,0) {factor:};
\node[font=\scriptsize\itshape,anchor=east,text=gray!45!black] at (-1.6,-1.65) {design lever:};
\end{tikzpicture}%
}
\caption{Efficiency chain from emitted Cherenkov photons to detected photoelectrons, Eq.~\eqref{eq:npe}. Each factor is a design variable, and improvements in one trade against the others and against cost. The lower row lists the main levers that control each factor.}
\label{fig:efficiency_chain}
\end{figure}

It is useful to separate the chain of factors that reduce the emitted yield to a detected photoelectron count (Fig.~\ref{fig:efficiency_chain}). The number of photoelectrons registered can be written schematically as
\begin{equation}
    N_{\mathrm{pe}} = \int_{\mathrm{track}}\!\mathrm{d}x\int \mathrm{d}\lambda\;
    \frac{\mathrm{d}^2 N}{\mathrm{d}x\,\mathrm{d}\lambda}\,
    \epsilon_{\mathrm{coll}}(\lambda,x)\, T_{\mathrm{water}}(\lambda,x)\,
    Q(\lambda),
    \label{eq:npe}
\end{equation}
where the outer integral runs along the portion of the particle trajectory inside the water, $T_{\mathrm{water}}(\lambda,x)$ is the wavelength-dependent transmission of the water over the photon path from the emission point $x$ to the photosensor, $\epsilon_{\mathrm{coll}}(\lambda,x)$ is the light-collection efficiency set by the reflectivity of the liner and the photosensor coverage fraction, and $Q(\lambda)$ is the quantum efficiency of the photosensor \cite{PopeAndFry1997,Kaptanoglu2018R5912}. Each factor is well below unity: the water transmission and the collection efficiency each remove a substantial fraction of the light in a large tank, and the quantum efficiency of a bialkali photocathode peaks near \SI{25}{\percent} \cite{Kaptanoglu2018R5912}. In a realistic detector, the product of these factors reduces the number of detected photoelectrons by two to three orders of magnitude relative to the emitted yield \cite{Grupen2008,Leo1994}, depending on whether the count is taken per photosensor or for the whole tank.

As a worked example, consider a vertical, central through-going muon ($\beta\approx1$, $z=1$) crossing the \SI{1.2}{m} of water of an Auger-type tank, the particle that defines the vertical-equivalent-muon (VEM) unit. In the band \SIrange{300}{600}{nm}, Eq.~\eqref{eq:integrated_yield} with $\sin^2\theta_C\approx0.43$ gives $\approx3.3\times10^{2}$ photons per centimeter, i.e.\ $\approx4\times10^{4}$ emitted photons over the whole track. The mean number of photoelectrons per VEM is $\approx94$ per PMT \cite{AugerCalib2006}, an overall detection fraction of $\approx2.4\times10^{-3}$ per tube (a loss of $\approx2.6$ orders of magnitude). Summing the three PMTs of the tank gives $\approx2.8\times10^{2}$ photoelectrons, a fraction of $\approx7\times10^{-3}$ (a loss of $\approx2.1$ orders of magnitude). The light-collection efficiency is small because the PMTs cover only a small fraction of the tank surface, and the effective quantum efficiency is lower than the peak value of \SI{25}{\percent}, since it is averaged over the Cherenkov spectrum. The effective photon yield is therefore best understood not as a property of the medium alone, but as the convolution in Eq.~\eqref{eq:npe} of the emission spectrum with the transmission of the water, the reflectivity of the walls, and the response of the photosensor. It is precisely because each factor in this chain is a design variable that the optimization of a WCD is a multidimensional problem, in which improvements in water clarity, liner reflectivity, photocathode coverage, and quantum efficiency all trade against one another and against cost \cite{FabjanGianotti2003,Grupen2008}. Dedicated Geant4 studies of the photoelectron yield of a meter-scale tank illustrate these trade-offs \cite{WCDGeant4Characterization2025}.

\subsection{Comparison with other radiator media}
\label{subsec:other_media}

Water is not the only Cherenkov radiator in use, and comparison with alternatives clarifies why it is so often chosen \cite{Grupen2008}. The relevant figures of merit are the refractive index, which sets both the Cherenkov angle and the energy threshold; the transparency over the wavelength band of interest; the density, which governs the rate of energy deposition; and the practical considerations of cost, safety, and scalability.

Natural ice, exploited on enormous scales by IceCube at the South Pole \cite{IceCube2017Instr}, offers an even cheaper and larger radiator, with a refractive index close to that of water \cite{IceCube2019Calibration,IceCube2001GroupPhase}. Its optical properties, however, vary with depth and are affected by residual air bubbles and by dust layers laid down over glacial time, so the effective scattering and absorption lengths are position-dependent and must be mapped in situ, which complicates the reconstruction of event geometry relative to a uniform water volume \cite{Ackermann2006IceCube,IceCube2001GroupPhase}. Organic liquid scintillators, as used in the JUNO central detector \cite{JUNORefIndex2024,Abusleme2020JUNO} and in SNO+ \cite{SNOPlus2021}, have a higher refractive index ($n \approx 1.5$) and add a scintillation signal that provides energy information below the Cherenkov threshold, at the cost of higher price, flammability, and more demanding handling and purification \cite{Abusleme2020JUNO}. Hybrid water-based liquid scintillators attempt to combine the two behaviors \cite{Yeh2011WbLS,Theia2020}. In such media, the prompt, directional Cherenkov light is superimposed on the more intense, isotropic, and slightly delayed scintillation light, and a substantial experimental effort is directed at separating the two, by timing, by wavelength, or by the angular distribution of the hits \cite{Borexino2014,SNOPlusDirection2024}, in order to recover the directional information that pure Cherenkov detection provides naturally. Aerogels and pressurized gases, with refractive indices close to unity, produce Cherenkov light only for the most relativistic particles and radiate at very small angles; they serve as radiators in ring-imaging Cherenkov (RICH) detectors at collider experiments \cite{Bourdinaud1976,BelleII_ARICH2016,LHCbRICH2013,YpsilantisSeguinot1994}, where the goal is particle identification through precise measurement of the Cherenkov angle over a range of momenta rather than bulk calorimetry, and where the low photon yield of a thin, low-index radiator is an acceptable price for the resulting velocity resolution.

Table~\ref{tab:media} compares the salient properties of these media. Among them, water remains distinguished by the combination of negligible cost, environmental safety, adequate transparency over the wavelength band matched to common photosensors, and effectively unlimited scalability that has made it the default choice for the large-volume detectors reviewed here. The very features that make aerogel or gas attractive for particle identification, a refractive index tuned close to unity for a sharp velocity threshold, are precisely those that make them unsuitable for the bulk detection of showers, where a copious, easily collected photon yield matters more than a precise angle. This complementarity, rather than any single medium being universally superior, has led each radiator to its own niche.

\begin{table}[htbp]
\centering
\caption{Comparison of common Cherenkov radiator media. Refractive indices are representative values in the visible; for dispersive media a range across the optical band is given. The electron kinetic-energy threshold $T_{\mathrm{thr}}^{e}$ is computed from Eq.~\eqref{eq:threshold} for the quoted $n$ (the range corresponds to the range in $n$). Water \cite{PopeAndFry1997}; glacial ice \cite{IceCube2019Calibration,IceCube2001GroupPhase}; LAB-based liquid scintillator \cite{JUNORefIndex2024}; silica aerogel \cite{Bourdinaud1976,BelleII_ARICH2016}; pressurized gas radiators \cite{YpsilantisSeguinot1994}.}
\label{tab:media}
\begin{tabular}{lcccc}
\toprule
Medium & Refractive index $n$ & $T_{\mathrm{thr}}^{e}$ & Rel.\ cost & Scalability \\
\midrule
Ultrapure water           & 1.33          & \SI{0.26}{MeV}            & very low & excellent \\
Glacial ice               & 1.30--1.35    & \SIrange{0.25}{0.29}{MeV} & very low & excellent (in situ) \\
Liquid scintillator (LAB) & 1.48--1.51    & \SIrange{0.17}{0.18}{MeV} & high     & moderate \\
Silica aerogel            & 1.01--1.10    & \SIrange{0.7}{3.1}{MeV}   & high     & poor \\
Pressurized gas           & $\approx$1.001 & $\sim$\SI{11}{MeV}       & moderate & poor \\
\bottomrule
\end{tabular}
\end{table}

\section{Detector Design and Engineering}
\label{sec:detector_design}

The physical realization of a WCD spans an enormous range of scales and geometries, yet every design confronts the same core engineering problem: to collect, with maximum efficiency and stability, the faint Cherenkov light produced in a volume of water, while controlling the optical quality of that water over the lifetime of the experiment. This section surveys the principal geometries in use, the materials and construction techniques they employ, the water-purification systems that sustain them, and the environmental constraints imposed by their diverse deployment sites.

\subsection{Tank geometries and configurations}
\label{subsec:geometries}

\begin{figure}[htbp]
\centering
\resizebox{\linewidth}{!}{%
\begin{tikzpicture}[every node/.style={font=\footnotesize}]
\begin{scope}[shift={(0,0)}]
  \def\w{2.0}\def\h{1.5}\def\ry{0.42}
  \begin{scope}
    \clip (0,0) -- (0,\h) arc (180:360:{\w/2} and \ry) -- (\w,0)
          arc (0:-180:{\w/2} and \ry) -- cycle;
    \fill[blue!12] (0,-\ry) rectangle (\w,\h);
  \end{scope}
  \draw[thick] (0,0)--(0,\h);
  \draw[thick] (\w,0)--(\w,\h);
  \draw[thick] (\w,0) arc (0:-180:{\w/2} and \ry);
  \draw[thick,dashed] (0,0) arc (180:0:{\w/2} and \ry);
  \draw[thick] (\w/2,\h) ellipse ({\w/2} and \ry);
  \foreach \px in {0.55,1.0,1.45}{
     \fill[gray!40] (\px,\h) ++(-0.14,0) arc (180:360:0.14 and 0.08);
     \draw[thin,gray!55!black] (\px,\h) ++(-0.14,0) arc (180:360:0.14 and 0.08);
     \draw[thin,gray!55!black] (\px-0.14,\h)--(\px+0.14,\h);}
  \node[align=center] at (\w/2,-1.05){(a) single-layer\\Auger, LAGO};
\end{scope}
\begin{scope}[shift={(3.0,0)}]
  \def\w{2.0}\def\h{2.5}\def\ry{0.42}\def\sep{0.6}
  \begin{scope}
    \clip (0,0) -- (0,\h) arc (180:360:{\w/2} and \ry) -- (\w,0)
          arc (0:-180:{\w/2} and \ry) -- cycle;
    \fill[blue!14] (0,\sep) rectangle (\w,\h);
    \fill[blue!5]  (0,-\ry) rectangle (\w,\sep);
  \end{scope}
  \draw[thick] (0,0)--(0,\h);
  \draw[thick] (\w,0)--(\w,\h);
  \draw[thick] (\w,0) arc (0:-180:{\w/2} and \ry);
  \draw[thick,dashed] (0,0) arc (180:0:{\w/2} and \ry);
  \draw[thick] (\w/2,\h) ellipse ({\w/2} and \ry);
  \draw[thick,gray!55!black] (\w,\sep) arc (0:-180:{\w/2} and \ry);
  \draw[thin,dashed,gray] (0,\sep) arc (180:0:{\w/2} and \ry);
  \fill[gray!40] (\w/2,\sep) ++(-0.16,0) arc (180:0:0.16 and 0.10);      
  \draw[thin,gray!55!black] (\w/2,\sep) ++(-0.16,0) arc (180:0:0.16 and 0.10);
  \fill[gray!40] (\w/2,\sep) ++(-0.16,0) arc (180:360:0.16 and 0.10);    
  \draw[thin,gray!55!black] (\w/2,\sep) ++(-0.16,0) arc (180:360:0.16 and 0.10);
  \draw[thin,gray!55!black] (\w/2-0.16,\sep)--(\w/2+0.16,\sep);
  \node[right,font=\scriptsize] at (\w+0.05,\sep+1.0){upper};
  \node[right,font=\scriptsize] at (\w+0.05,\sep-0.3){lower ($\upmu$)};
  \node[align=center] at (\w/2,-1.05){(b) double-layer\\SWGO};
\end{scope}
\begin{scope}[shift={(7.0,0)}]
  \def\cw{1.15}\def\h{1.0}\def\ry{0.26}
  \foreach \i in {0,1,2}{
    \begin{scope}[shift={(\i*\cw,0)}]
      \begin{scope}
        \clip (0,0) -- (0,\h) arc (180:360:{\cw/2} and \ry) -- (\cw,0)
              arc (0:-180:{\cw/2} and \ry) -- cycle;
        \fill[blue!12] (0,-\ry) rectangle (\cw,\h);
      \end{scope}
      \draw[thick] (0,0)--(0,\h);
      \draw[thick] (\cw,0)--(\cw,\h);
      \draw[thick] (\cw,0) arc (0:-180:{\cw/2} and \ry);
      \draw[thick,dashed] (0,0) arc (180:0:{\cw/2} and \ry);
      \draw[thick] (\cw/2,\h) ellipse ({\cw/2} and \ry);
      \fill[gray!40] (\cw/2,0.05) ++(-0.11,0) arc (180:360:0.11 and -0.06);
      \draw[thin,gray!55!black] (\cw/2-0.11,0.05)--(\cw/2+0.11,0.05);
    \end{scope}}
  \node[align=center] at (3*\cw/2,-1.05){(c) segmented pond\\LHAASO WCDA};
\end{scope}
\begin{scope}[shift={(11.1,0)}]
  \def\w{2.3}\def\h{2.6}\def\ry{0.5}
  \begin{scope}
    \clip (0,0) -- (0,\h) arc (180:360:{\w/2} and \ry) -- (\w,0)
          arc (0:-180:{\w/2} and \ry) -- cycle;
    \fill[blue!12] (0,-\ry) rectangle (\w,\h);
  \end{scope}
  \draw[thick] (0,0)--(0,\h);
  \draw[thick] (\w,0)--(\w,\h);
  \draw[thick] (\w,0) arc (0:-180:{\w/2} and \ry);
  \draw[thick,dashed] (0,0) arc (180:0:{\w/2} and \ry);
  \draw[thick] (\w/2,\h) ellipse ({\w/2} and \ry);
  \foreach \yy in {0.5,1.0,1.5,2.0}{
     \fill[gray!40] (0.02,\yy) ++(0,-0.11) arc (-90:90:0.07 and 0.11);
     \draw[thin,gray!55!black] (0.02,\yy-0.11)--(0.02,\yy+0.11);
     \fill[gray!40] (\w-0.02,\yy) ++(0,0.11) arc (90:270:0.07 and 0.11);
     \draw[thin,gray!55!black] (\w-0.02,\yy-0.11)--(\w-0.02,\yy+0.11);}
  \foreach \xx in {0.65,1.15,1.65}{
     \fill[gray!40] (\xx,0.05) ++(-0.11,0) arc (180:360:0.11 and -0.06);
     \draw[thin,gray!55!black] (\xx-0.11,0.05)--(\xx+0.11,0.05);}
  \node[align=center,font=\scriptsize] at (\w/2,\h/2){inner\\detector};
  \node[align=center] at (\w/2,-1.05){(d) cavern\\Super-K / Hyper-K};
\end{scope}
\end{tikzpicture}%
}
\caption{Representative WCD geometries (schematic, not to scale) spanning more than four orders of magnitude in water volume, from $\sim$12\,m$^3$ per station in (a) to $\sim$258\,kton in (d). (a)~Single-layer surface station with downward-facing PMTs \cite{PierreAuger2015NIM}; (b)~double-layer tank with two optically isolated chambers: an upper chamber (\SI{2.5}{m} deep in the reference design) with a black or reflective lining and an upward-facing PMT, and a shallow, highly reflective lower chamber (\SI{0.5}{m}) with a downward-facing PMT, the two PMTs being mounted back to back at the interface \cite{SWGODoubleLayer2023}; (c)~an optically partitioned pond, drawn as adjacent cells each viewed by an upward-facing PMT \cite{LHAASOWCDA2021}; (d)~a large underground cavern with an inner detector viewed by densely packed wall PMTs and an outer veto region \cite{SuperK2003}.}
\label{fig:geometries}
\end{figure}
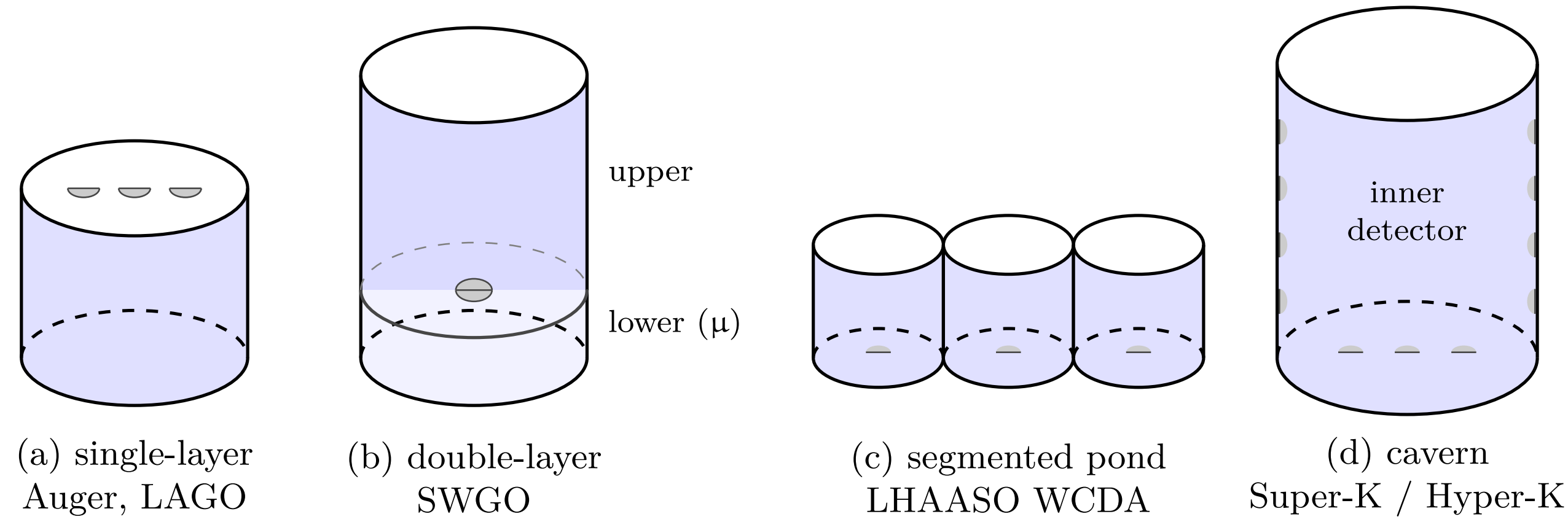

The principal WCD geometries in use are compared schematically in Fig.~\ref{fig:geometries}, ranging from the compact single-layer surface station to the large underground cavern.

\subsubsection{Single-layer cylindrical tanks}
\label{subsubsec:single_layer}

The simplest and most widely replicated WCD is the single-layer cylindrical tank used in extensive air-shower arrays. In the Pierre Auger Observatory surface detector, each station is a cylindrical tank of \SI{3.6}{m} diameter holding \SI{12}{m^3} of ultrapure water to a depth of \SI{1.2}{m}, viewed from above by three nine-inch photomultiplier tubes looking down into the water through the transparent upper surface of a sealed liner \cite{PierreAuger2015NIM,Allekotte2008NIMA}. The array comprises about 1660 such stations spread over \SI{3000}{km^2} on a \SI{1.5}{km} triangular grid. The design priorities are robustness, autonomy, and uniformity across a very large number of identical, remotely powered units, rather than fine spatial resolution within a single tank.

The Latin American Giant Observatory (LAGO) operates as a spatially distributed network of autonomous, low-cost WCDs spanning from sea level to above \SI{4300}{m} a.s.l., with sites from Mexico to Antarctica (and Spain), across a broad range of geomagnetic and atmospheric conditions \cite{LAGO2026}. Originating as a spin-off of the Pierre Auger Observatory experience and formally launched in the mid-2000s with the goal of detecting the high-energy component of gamma-ray bursts at high-altitude Andean sites, LAGO has evolved from a detector network into a multidisciplinary scientific ``networking'' platform that integrates astroparticle physics, space-weather studies (including Forbush-decrease measurements over the South Atlantic Magnetic Anomaly), muon radiography of volcanoes and industrial reactors, neutron-based soil-moisture sensing for precision agriculture, and capacity building through ERASMUS+ partnerships \cite{LAGO2026,LAGO2017}. The LAGO WCD unit consists of a sealed, light-tight water volume viewed by a single \SIrange{8}{9}{in} photomultiplier, with tank dimensions adapted to local availability; a new data-acquisition system currently being deployed provides higher-resolution pulse timing and energy spectra, and a complementary calibration method based on the detection of Michel electrons from muon decays has been demonstrated to improve the signal-to-noise ratio under the diverse conditions of the network \cite{LAGO2026,LAGO2017}. HAWC, at \SI{4100}{m} on the flank of Sierra Negra in Mexico, uses larger cylindrical tanks of \SI{7.3}{m} diameter and \SI{5}{m} height, filled with \SI{4.5}{m} of water and each instrumented with three 8-inch and one 10-inch PMT, to survey the northern gamma-ray sky \cite{HAWC2013,HAWCCrab2017}. Across these instruments, the single-layer tank has proven to be an exceptionally reliable and inexpensive detector element.

\subsubsection{Double-layer tanks}
\label{subsubsec:double_layer}

\begin{figure}[htbp]
\centering
\resizebox{\linewidth}{!}{%
\begin{tikzpicture}[>=Latex,font=\footnotesize]
\begin{scope}[shift={(0,0)}]
  \node[font=\bfseries,anchor=east] at (-0.2,6.0) {(a)};
  \node at (1.5,6.2) {$\gamma$-induced};
  \draw[red!70!black,very thick,->] (1.5,5.8) -- (1.5,4.7);
  \node[anchor=west,font=\scriptsize] at (1.6,5.3) {$\gamma$};
  \foreach \y in {4.7,4.2,3.7,3.2,2.7}{
    \foreach \a in {-105,-97,-90,-83,-75}{
      \draw[blue!60!black,thin] (1.5,\y) -- ++(\a:0.55);}}
  \draw[blue!60!black,thick] (1.5,4.7) -- (1.5,2.3);
  \node[anchor=west,font=\scriptsize,text=blue!60!black] at (2.2,3.6) {EM component};
  \draw[red!70!black,thick,->,dashed] (1.5,2.7) -- (1.3,1.2);
  \node[font=\scriptsize,anchor=west,text=red!70!black] at (1.5,1.75) {few $\upmu$};
  \draw[thick] (-0.3,1.1) -- (3.5,1.1);
  \node[font=\scriptsize,anchor=north,text=gray!50!black] at (1.6,1.05) {ground level};
\end{scope}
\begin{scope}[shift={(5.2,0)}]
  \node[font=\bfseries,anchor=east] at (-0.2,6.0) {(b)};
  \node at (1.5,6.2) {hadron-induced};
  \draw[red!70!black,very thick,->] (1.5,5.8) -- (1.5,4.7);
  \node[anchor=west,font=\scriptsize] at (1.6,5.3) {p, nuclei};
  \foreach \a in {-120,-100,-80,-60}{
    \draw[green!40!black,thick,->] (1.5,4.7) -- ++(\a:1.3);}
  \node[anchor=west,font=\scriptsize,text=green!40!black] at (2.55,4.1) {hadronic core};
  \foreach \x/\y in {0.85/3.55,1.5/3.4,2.15/3.55}{
    \foreach \a in {-105,-90,-75}{\draw[blue!60!black,thin] (\x,\y) -- ++(\a:0.6);}}
  \foreach \x in {0.2,0.65,1.1,1.5,1.9,2.35,2.8}{
    \draw[red!70!black,thick,->,dashed] (1.5,3.3) -- (\x,1.15);}
  \node[anchor=west,font=\scriptsize,text=red!70!black] at (2.9,2.0) {many $\upmu$};
  \draw[thick] (-0.3,1.1) -- (3.5,1.1);
\end{scope}
\begin{scope}[shift={(11.9,1.7)}]
  \node[font=\bfseries,anchor=east] at (-0.2,4.3) {(c)};
  \def\w{2.6}\def\ry{0.45}\def\hu{2.4}\def\hl{1.0}
  \pgfmathsetmacro{\htot}{\hl+\hu}
  \begin{scope}
    \clip (0,0) -- (0,\hl) arc (180:360:{\w/2} and \ry) -- (\w,0) arc (0:-180:{\w/2} and \ry) -- cycle;
    \fill[blue!5] (-0.1,-\ry) rectangle (\w+0.1,\hl+\ry);
  \end{scope}
  \draw[thick] (0,0)--(0,\hl);
  \draw[thick] (\w,0)--(\w,\hl);
  \draw[thick] (\w,0) arc (0:-180:{\w/2} and \ry);
  \draw[thick,dashed] (0,0) arc (180:0:{\w/2} and \ry);
  \begin{scope}
    \clip (0,\hl) -- (0,\htot) arc (180:360:{\w/2} and \ry) -- (\w,\hl) arc (0:-180:{\w/2} and \ry) -- cycle;
    \fill[blue!18] (-0.1,\hl-\ry) rectangle (\w+0.1,\htot+\ry);
  \end{scope}
  \draw[thick] (0,\hl)--(0,\htot);
  \draw[thick] (\w,\hl)--(\w,\htot);
  \draw[thick] (\w/2,\htot) ellipse ({\w/2} and \ry);
  \draw[very thick,gray!55!black] (\w,\hl) arc (0:-180:{\w/2} and \ry);
  \draw[thick,dashed,gray!55!black] (0,\hl) arc (180:0:{\w/2} and \ry);
  \fill[gray!50] (\w/2,\hl) ++(-0.22,0) arc (180:0:0.22 and 0.13);     
  \fill[gray!50] (\w/2,\hl) ++(-0.22,0) arc (180:360:0.22 and 0.13);   
  \draw[thin,gray!55!black] (\w/2-0.22,\hl)--(\w/2+0.22,\hl);
  \node[font=\scriptsize,anchor=west] at (\w+0.15,\hl+1.4) {upper chamber};
  \node[font=\scriptsize,anchor=west] at (\w+0.15,\hl+0.35) {PMT (upper, facing up)};
  \node[font=\scriptsize,anchor=west,text=gray!45!black] at (\w+0.15,\hl-0.05) {optical separation};
  \node[font=\scriptsize,anchor=west] at (\w+0.15,\hl-0.5) {PMT (lower, facing down)};
  \node[font=\scriptsize,anchor=west] at (\w+0.15,0.1) {lower chamber};
  \draw[blue!60!black,thin] (0.55,\htot-0.1) -- (0.65,\hl+0.55);
  \draw[blue!60!black,thin] (0.95,\htot-0.1) -- (0.85,\hl+0.8);
  \draw[blue!60!black,thin] (2.0,\htot-0.1) -- (1.9,\hl+0.6);
  \node[font=\scriptsize,text=blue!60!black,anchor=west,align=left] at (-4.15,1.5) {EM particles\\ mostly absorbed};
  \draw[red!70!black,very thick,->] (0.9,\htot+0.7) -- (0.8,-0.5);
  \node[red!70!black,anchor=west] at (0.95,\htot+0.7) {$\upmu$};
  \node[align=center,font=\scriptsize] at (\w/2,-1.25) {$\upmu$ crosses both chambers $\Rightarrow$\\ lower-chamber signal flags\\ a hadronic candidate};
\end{scope}
\end{tikzpicture}%
}
\caption{Gamma/hadron discrimination with a double-layer water Cherenkov tank (schematic). (a)~A gamma-ray-induced shower is dominated by its electromagnetic component and contains few muons. (b)~A hadron-induced shower of the same energy is far richer in muons. (c)~In a double-layer tank, with the two PMTs mounted back to back at the interface between the chambers, most electromagnetic particles are absorbed within the upper chamber, whereas a penetrating muon crosses both chambers and produces light in each, giving a distinct signal in the optically isolated lower chamber. The number of such muon candidates across the array statistically tags the shower as hadronic background. Energetic electromagnetic particles can punch through and produce a residual lower-chamber signal (mistag) \cite{SWGODoubleLayer2023,SWGOManufacture2023}.}
\label{fig:shower_doublelayer}
\end{figure}
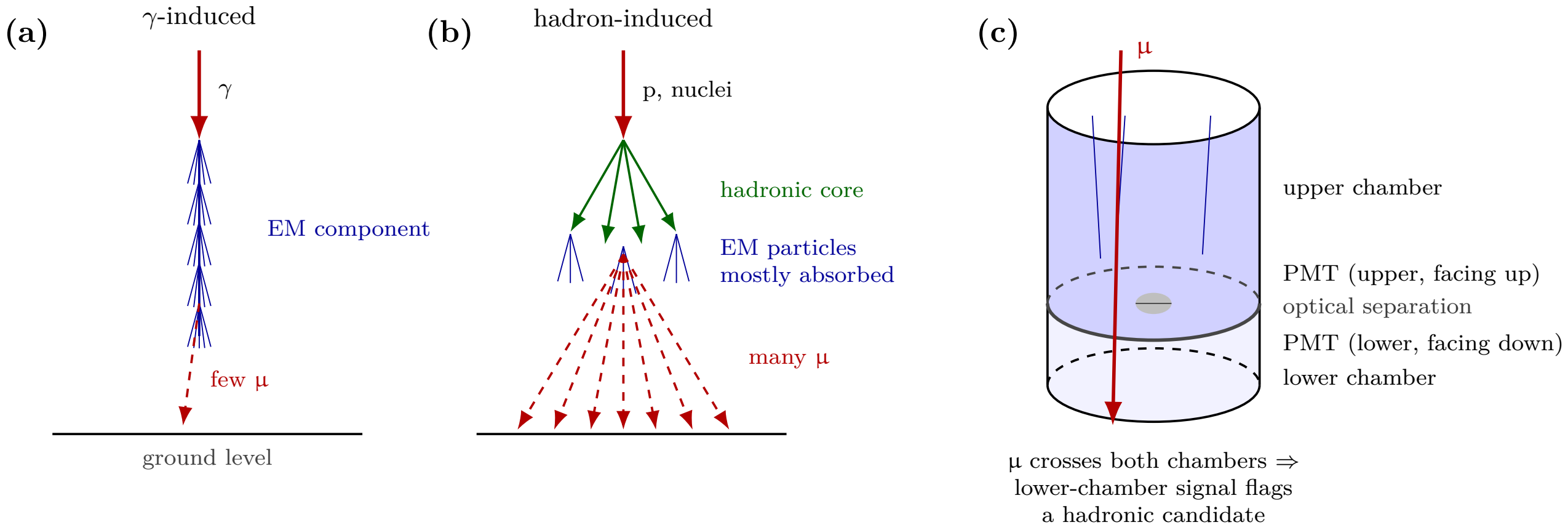

The principal limitation of the single-layer tank for gamma-ray astronomy is its restricted ability to distinguish the electromagnetic showers initiated by gamma rays from the far more numerous hadronic showers initiated by charged cosmic rays. The double-layer tank addresses this by partitioning the water volume optically into an upper and a lower chamber (Fig.~\ref{fig:shower_doublelayer}). In the SWGO reference design studied by \cite{SWGODoubleLayer2023}, the detector unit is a cylindrical tank of \SI{3.8}{m} diameter with two optically isolated chambers: an upper chamber \SI{2.5}{m} deep, with a black or reflective lining and an upward-facing \SI{8}{in} PMT, and a \SI{0.5}{m}-deep lower chamber with a highly reflective lining and a downward-facing \SI{8}{in} PMT; prototype tanks of this concept have been built \cite{SWGOManufacture2023,SWGOTankDesign2021}. The on-site pathfinder foreseen for Pampa La Bola will test two to three steel tanks of this type, with a diameter of \SI{5.2}{m}, together with smaller rotomolded tanks housing multi-PMT units for the low-fill-factor outer array \cite{SWGOFinal2025}. Electromagnetic particles deposit their energy predominantly in the upper chamber, whereas penetrating muons, the signature of hadronic showers, reach the lower chamber and produce a distinguishable signal there. This muon-tagging capability provides the gamma/hadron discrimination on which the sensitivity of the observatory depends. The manufacture of the bladder that separates the two chambers, while maintaining the correct optical properties in each, has been one of the principal engineering challenges of the SWGO prototyping program \cite{SWGOManufacture2023}.

The physical basis of the separation is the difference in penetrating power between the electromagnetic and muonic components of an air shower \cite{PDG2024,Grupen2008}. The electromagnetic component (electrons, positrons, and photons) is attenuated through the usual cascade of bremsstrahlung and pair production, with a radiation length in water of about \SI{36}{cm} \cite{PDG2024,Leo1994}. One meter of water corresponds to only $2.77\,X_0$, which is not sufficient to contain an electromagnetic shower; the design study of \cite{SWGODoubleLayer2023} requires $4$--$5\,X_0$ (about \SIrange{1.5}{1.8}{m}) for substantial containment. Containment is never complete: for an upper chamber \SI{2.5}{m} deep, a \SI{1}{GeV} gamma ray still yields $\approx 38$ photoelectrons in the lower chamber, comparable to the $\approx 40$ photoelectrons from a \SI{2}{GeV} muon \cite{SWGODoubleLayer2023}. Energetic photons and shower particles that punch through the upper chamber therefore mimic a muon signal and determine the mistag rate, i.e.\ the fraction of gamma-induced events wrongly flagged as hadronic. Muons, being some two hundred times heavier than electrons, radiate negligibly and lose energy almost entirely through ionization at a rate of about \SI{2}{MeV/cm} \cite{PDG2024,Grupen2008}, so a minimum-ionizing muon penetrates several meters of water and reaches the lower chamber, where its signal is recorded with little contamination from the electromagnetic component absorbed above. Because hadron-induced showers are far richer in muons than gamma-induced showers of the same energy \cite{Albrecht2022MuonPuzzle,Engel2011EAS,Hinton2009TeVA}, the presence and number of lower-chamber signals across the array provide a statistical tag that separates the rare gamma-ray events from the cosmic-ray background \cite{SWGODoubleLayer2023}. The depth of the upper chamber, the optical isolation between chambers, and the relative sizing of the two volumes are all optimized to maximize this discrimination at the energies of interest. The same principle underlies the muon detectors deployed alongside the water Cherenkov array in LHAASO (the KM2A array) \cite{LHAASOKM2A2021}, and the addition of scintillator and radio detectors in the AugerPrime upgrade pursues the same goal of measuring the muonic and electromagnetic components separately \cite{AugerPrime2016,AugerPrimeSSD2025}.

\subsubsection{Lake- and pond-based detectors}
\label{subsubsec:pond}

At the largest surface scales, constructing thousands of individual tanks becomes impractical, and a single large water volume subdivided optically into cells is preferred. The LHAASO water Cherenkov detector array (WCDA) instruments a water surface of about \SI{78000}{m^2}, partitioned into 3120 cells, each \SI{5}{m}$\times$\SI{5}{m} and viewed by upward-facing photomultipliers at the bottom, with about \SI{4}{m} of water above the photocathodes, the whole volume being held in large ponds \cite{LHAASOWCDA2021}. The optical partitioning, achieved with black curtains between cells, plays the role that the tank walls play in a distributed array: it localizes each shower particle's light to the cell it entered, preserving the spatial sampling of the shower front that is essential for reconstructing its direction and core position. Pond-based designs bring their own challenges: maintaining optical isolation between cells over a very large area, managing temperature stratification and convection in a large open volume, controlling algal and bacterial growth over a very large surface, and circulating and purifying water on a correspondingly large scale. Against these costs they offer a very high active-area fraction and a lower cost per unit area than an equivalent number of separate tanks, which is why the pond design is favored for dense, high-altitude gamma-ray arrays.

\subsubsection{Large underground cavern detectors}
\label{subsubsec:underground}

The neutrino-physics application demands the largest volumes of all, together with very low radioactive backgrounds, and these are achieved by siting enormous instrumented water volumes deep underground. Super-Kamiokande consists of a stainless-steel tank \SI{39}{m} in diameter and \SI{42}{m} in height holding \SI{50}{kton} of ultrapure water, optically divided into an inner detector viewed by about 11{,}000 inward-facing 20-inch PMTs and an outer detector that serves as an active veto \cite{SuperK2003}. The inner and outer volumes serve complementary purposes: the densely instrumented inner detector reconstructs the Cherenkov rings of neutrino-induced particles, while the outer detector, viewed by a sparser set of PMTs, tags cosmic-ray muons entering from outside and provides a shield against gamma rays and neutrons from the surrounding rock. The photocathode coverage fraction of the inner detector, the fraction of the wall area that is light-sensitive, is a defining parameter, since it sets the number of photoelectrons collected per unit deposited energy and hence the energy threshold and resolution. Hyper-Kamiokande, under construction, extends this concept to a total mass of \SI{258}{kton} (about \SI{187}{kton} fiducial), instrumented with 20{,}000 20-inch PMTs supplemented by 808 multi-PMT modules \cite{HyperK2018,HyperKmPMT2025}, and its design must balance the increased photocathode cost of a larger volume against the physics gain of greater target mass. JUNO employs a \SI{40}{kton} ultrapure-water Cherenkov detector, instrumented with microchannel-plate PMTs, as an active veto surrounding its central liquid-scintillator target, simultaneously shielding against radioactivity from the surrounding rock and tagging cosmic muons \cite{JUNOWCD2026}; here the water Cherenkov detector is not the primary target at all, but an enabling subsystem, a role it also plays in several other underground experiments.

\subsubsection{Modular and novel concepts}
\label{subsubsec:novel}

Between the compact tank and the giant cavern lies a growing family of modular and cost-driven concepts. The CHIPS approach places modular Cherenkov cells inside a flooded mine pit, exploiting existing excavation to achieve an order-of-magnitude reduction in cost per kiloton relative to purpose-built caverns \cite{CHIPS2015}. Modular multi-cell designs allow a degree of directionality and particle identification within a compact footprint. Recent conceptual work has proposed hemispherical two-chamber detectors with bladder-embedded light traps read out by silicon photomultipliers, aimed at enhanced muon tagging and improved acceptance for inclined air showers in future arrays \cite{HemisphericalWCD2026}. These concepts illustrate the continuing evolution of WCD engineering in response to the twin pressures of cost and performance.

\subsection{Materials and construction}
\label{subsec:materials}

The mechanical enclosure of a WCD must contain the water, exclude ambient light, and support the internal optical surfaces and photosensors, all over an operational lifetime that for the largest experiments extends to decades. Corrugated and stainless steel, fiberglass, and concrete are all in use, the choice being governed by volume, site logistics, and cost \cite{PierreAuger2015NIM,SuperK2003,HAWC2013}. For distributed surface arrays, tanks that can be flat-packed and assembled on site are strongly favored: the SWGO prototype tanks, for example, are delivered as steel-frame kits with an internal bladder, designed so that many units fit into a single shipping container and can be assembled at remote high-altitude sites with modest equipment \cite{SWGOManufacture2023}. The bladder itself is a critical component: it must be watertight, mechanically durable, and, on its inner surface, present the correct optical properties, whether reflective or absorptive (black), depending on the chamber and the surface \cite{SWGOManufacture2023,SWGODoubleLayer2023}. For the largest underground detectors, the enclosure is instead a purpose-built stainless-steel tank within an excavated cavern, and here the dominant concerns shift to the radiopurity of the structural materials, since any radioactive contamination in the tank walls or supports contributes background \cite{Heusser1995,BorexinoCosmogenic2013} and to the mechanical integrity of a structure that must support thousands of tons of water and tens of thousands of photosensors for decades \cite{SuperK2003}.

The internal optical surfaces are decisive for light-collection efficiency. Diffusively reflective liners such as Tyvek, with a reflectivity of the order of \SIrange{92}{96}{\percent} across the detectable wavelength window (\SI{92}{\percent} at \SI{450}{nm} \cite{Nozka2011}; \SI{96}{\percent} at \SI{430}{nm} for the \SI{600}{\micro m} multi-layer film of JUNO \cite{JUNOWCD2026}), are widely used to maximize the probability that a Cherenkov photon reaches a photosensor after multiple reflections \cite{AugerPrototype2004}; the diffuse, near-Lambertian character of the reflection is as important as its magnitude, since it randomizes photon directions and helps to homogenize the response of the tank to particles crossing at different positions \cite{AugerPrototype2004}. The trade-off is that this same randomization destroys the directional information of the original Cherenkov cone, which is acceptable in a small integrating tank but not in a ring-imaging detector, where the walls are instead made absorptive or are placed far enough away that most detected light is direct \cite{SuperK2003,HyperK2018}. In the double-layer design of \cite{SWGODoubleLayer2023}, the two chambers are optically isolated (in the SWGO prototypes by a bladder \cite{SWGOManufacture2023}); the lower chamber has a highly reflective liner, whereas the upper chamber may be black or reflective (white walls with black top and bottom in the reference configuration). It is the optical isolation between the chambers, rather than absorption in the lower chamber, that prevents light from the upper chamber from contaminating the muon signal, and this isolation is a key design parameter. The long-term optical and mechanical stability of these liners under continuous water immersion and, at surface sites, intense ultraviolet exposure is an important determinant of detector longevity, and the gradual degradation of liner reflectivity is one of the aging mechanisms that must be characterized and monitored over the life of an experiment \cite{AllekotteLongTerm2005}.

\subsection{Water purification and quality control}
\label{subsec:water_quality}

\begin{figure}[htbp]
\centering
\resizebox{\linewidth}{!}{%
\begin{tikzpicture}[
  blk/.style={draw,rounded corners=2pt,thick,align=center,font=\footnotesize,minimum height=1.0cm,minimum width=2.6cm,fill=blue!7},
  arr/.style={-{Latex[length=3pt]},thick},
  lab/.style={font=\scriptsize,align=center,text=gray!45!black}]
\node[blk,fill=cyan!15,minimum width=2.8cm,minimum height=1.8cm] (tank) at (0,0) {Detector\\ water volume};
\node[blk] (f1) at (4.6,0)  {Filtration};
\node[blk] (ro) at (8.2,0)  {Reverse osmosis\\ / deionization};
\node[blk] (uv) at (11.8,0) {UV sterilization};
\node[blk] (dg) at (15.4,0) {Degassing};
\node[blk,fill=green!12,minimum width=4.2cm] (mon) at (8.2,2.5) {In-situ transparency monitoring\\ (laser / LED light injection)};
\draw[arr] (tank.east) -- (f1.west);
\draw[arr] (f1) -- (ro);
\draw[arr] (ro) -- (uv);
\draw[arr] (uv) -- (dg);
\draw[arr] (dg.east) -- ++(0.7,0) -- ++(0,-2.3) -- (0,-2.3) -- (tank.south);
\node[lab,fill=white,inner sep=2pt] at (8.0,-2.3) {purified water returned to the detector};
\draw[arr,dashed,gray!60!black] (tank.north) |- (mon.west);
\draw[arr,dashed,gray!60!black] (mon.south) -- (ro.north);
\node[lab,anchor=north] at ([yshift=-0.1cm]f1.south) {particulates\\ (Mie scattering)};
\node[lab,anchor=north] at ([yshift=-0.1cm]ro.south) {dissolved ions\\ (UV absorption)};
\node[lab,anchor=north] at ([yshift=-0.1cm]uv.south) {biological\\ growth};
\node[lab,anchor=north] at ([yshift=-0.1cm]dg.south) {Rn, O$_2$\\ (backgrounds)};
\end{tikzpicture}%
}
\caption{Schematic of a continuous water-recirculation and purification loop. Water is drawn from the detector volume and passes through filtration, ion removal, ultraviolet sterilization, and degassing before being returned, while in-situ light-injection measurements (dashed) monitor its transparency. The annotations below each stage indicate the contaminant or optical effect it addresses \cite{SuperK2003}.}
\label{fig:purification}
\end{figure}
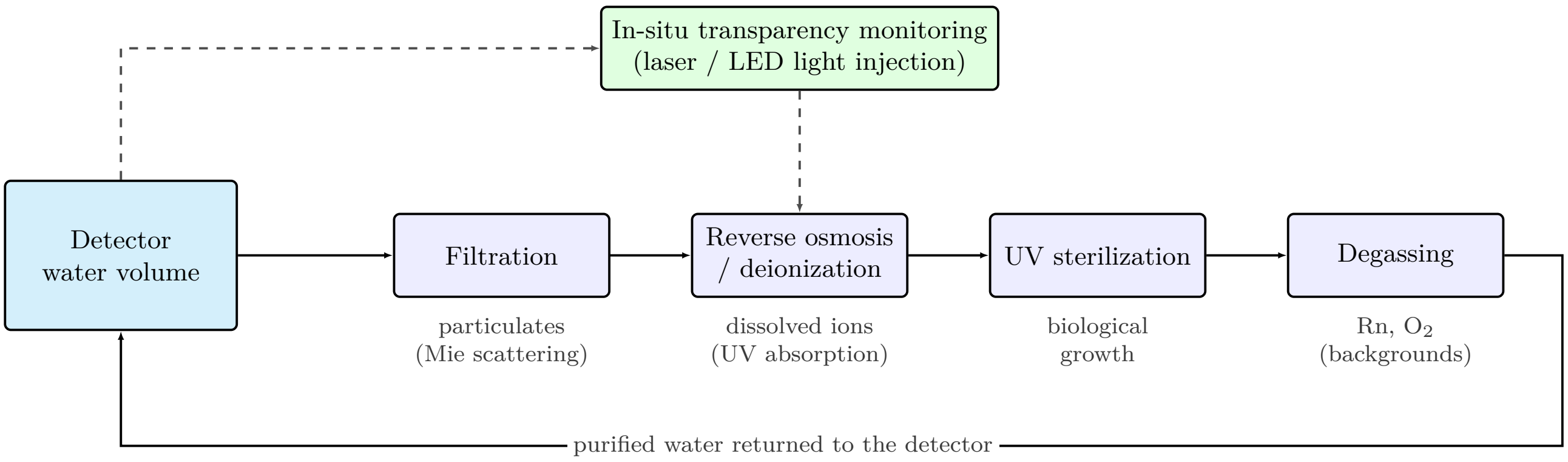

The optical clarity of the water directly sets the effective attenuation length and hence the light-collection efficiency, so water purification is not an ancillary system but a core part of detector performance. Large detectors employ multi-stage purification combining filtration, reverse osmosis, deionization, ultraviolet sterilization, and degassing to remove dissolved ions, organic matter, particulates, and dissolved gases such as radon that would otherwise contribute background \cite{SuperK2003} (Fig.~\ref{fig:purification}). Each stage targets a different contaminant: reverse osmosis and deionization remove dissolved ionic species that would otherwise shorten the ultraviolet absorption length, filtration removes the particulates responsible for Mie scattering, ultraviolet sterilization suppresses biological growth, and degassing removes dissolved radon and oxygen that contribute radioactive and chemical backgrounds, respectively. The purified water is continuously recirculated, since even a sealed volume slowly degrades through leaching from surfaces and residual biological activity, and its transparency is monitored in situ, often by injecting calibrated light from lasers or LEDs at known positions and measuring its attenuation across the detector volume. In the largest detectors, a controlled vertical temperature gradient is maintained to suppress convection, which would otherwise stir up any settled particulates and mix water of differing purity.

Biological contamination is a persistent concern, particularly in warmer or open-pond installations, where bacterial and algal growth can degrade transparency over time and, in extreme cases, coat photosensor surfaces; recirculation, sterilization, and light exclusion all contribute to its control. When the water is chemically doped, for example with gadolinium or sodium chloride for neutron tagging, as discussed in Section~\ref{subsec:doping}, the purification system faces the additional challenge of maintaining the dopant at a uniform, stable concentration while still removing other contaminants, which requires a purification loop that is transparent to the dopant ion but not to impurities. The accumulated operational experience of Auger, HAWC, Super-Kamiokande, and others demonstrates that with appropriate purification and monitoring the optical properties of the water can be maintained stable over many years \cite{AllekotteLongTerm2005,SuperK2003}, which is a prerequisite for the long, uniform exposures these experiments require, and the continuous record of water transparency is itself one of the primary diagnostics of detector health. The lengths reached in practice are well below the $>\SI{100}{m}$ of ideal pure water (Sec.~\ref{subsec:water_optics}): about \SI{60}{m}, rising to \SI{75}{m} after nitrogen sealing, in the JUNO water pool \cite{JUNOWCD2026}, against more than \SI{15}{m} at \SI{400}{nm} for LHAASO and \SIrange{5}{16}{m} at \SI{405}{nm} for HAWC, as quoted in \cite{SWGODoubleLayer2023}.

\subsection{Environmental and operational considerations}
\label{subsec:environmental}

The deployment environments of WCDs are as varied as their geometries, and each imposes distinct constraints. High-altitude surface arrays such as SWGO, sited at \SI{4770}{m}, must contend with intense ultraviolet flux, large diurnal temperature swings, the risk of freezing, low atmospheric pressure, high wind loads, and the logistical difficulty of transporting and assembling equipment in remote locations with limited infrastructure \cite{SWGO2019,SWGOManufacture2023}. Freezing is a particular concern, since ice has different optical properties from water and its formation can mechanically damage tanks and bladders; mitigation may require insulation, heating, or the choice of a site and tank design that keep the water above freezing year-round. The reduced atmospheric overburden at high altitude is the very reason such sites are chosen for air-shower detection, since the shower is sampled closer to its maximum, but it also means a higher ambient particle flux and a more demanding radiation environment for the electronics.

Distributed arrays additionally require each station to operate autonomously, typically on solar power with local data acquisition, local timing referenced to a common clock, and wireless communication, since running power and signal cables to thousands of stations over thousands of square kilometers is infeasible \cite{PierreAuger2015NIM}. This autonomy places a premium on low power consumption, robustness, and remote diagnostics, since physical access to any given station may be difficult and infrequent. Underground detectors face a different set of concerns: rock overburden and its associated radioactivity, radon emanation from cavern walls that must be sealed against, the management of very large water volumes in a confined space with the associated safety implications, and seismic considerations for a massive mechanical structure. The overburden that shields an underground detector from cosmic rays is its reason for being sited deep, but the surrounding rock is also a source of neutrons and gamma rays that the outer water volume must veto. In every case, the environmental context feeds back into the choices of material, geometry, and photosensor discussed above, so that the detector cannot be designed in isolation from its site.

\section{Photosensor Technologies}
\label{sec:photosensors}

\begin{figure}[htbp]
\centering
\resizebox{\linewidth}{!}{%
\begin{tikzpicture}[>=Latex,font=\footnotesize]
\tikzset{ph/.style={cyan!60!black,-{Latex[length=2.5pt]},thick},
         el/.style={red!70!black,-{Latex[length=2.2pt]},thick},
         glass/.style={thick,gray!55!black}}
\begin{scope}[shift={(0,0)}]
  \draw[glass] (-1,2) arc (180:0:1);
  \draw[glass] (-1,2)--(-1,0.3)--(1,0.3)--(1,2);
  \draw[very thick,blue!60!black] (-0.97,2.12) arc (180:0:0.97);
  \foreach \x in {-0.5,0,0.5}{\draw[ph] (\x,3.7)--(\x,3.1);}
  \draw[thick] (-0.55,1.75)--(-0.1,1.55);
  \draw[thick] (0.55,1.45)--(0.1,1.25);
  \draw[thick] (-0.55,1.15)--(-0.1,0.95);
  \draw[thick] (0.55,0.85)--(0.1,0.65);
  \draw[ultra thick] (-0.3,0.42)--(0.3,0.42);
  \draw[el] (0,2.55)--(-0.4,1.75);
  \draw[el] (-0.4,1.75)--(0.4,1.45);
  \draw[el] (0.4,1.45)--(-0.4,1.15);
  \draw[el] (-0.4,1.15)--(0.4,0.85);
  \draw[el] (0.4,0.85)--(0,0.48);
  \node[font=\scriptsize,anchor=west] at (1.1,2.7) {photocathode};
  \node[font=\scriptsize,anchor=west] at (1.1,1.3) {dynodes};
  \node[font=\scriptsize,anchor=west] at (1.1,0.42) {anode};
  \node[align=center] at (0,-0.5) {(a) dynode PMT\\ gain $G\approx\delta^{N}$};
\end{scope}
\begin{scope}[shift={(5.2,0)}]
  \draw[glass] (-1,2) arc (180:0:1);
  \draw[glass] (-1,2)--(-1,0.3)--(1,0.3)--(1,2);
  \draw[very thick,blue!60!black] (-0.97,2.12) arc (180:0:0.97);
  \foreach \x in {-0.5,0,0.5}{\draw[ph] (\x,3.7)--(\x,3.1);}
  \foreach \yy in {1.45,1.15}{
     \fill[gray!40] (-0.8,\yy) rectangle (0.8,\yy+0.14);
     \foreach \x in {-0.7,-0.5,...,0.7}{\draw[thin] (\x,\yy)--(\x+0.04,\yy+0.14);}
  }
  \draw[ultra thick] (-0.6,0.5)--(0.6,0.5);
  \draw[el] (0,2.55)--(0,1.62);
  \foreach \x in {-0.3,0,0.3}{\draw[el] (0,1.12)--(\x,0.55);}
  \node[font=\scriptsize,anchor=west] at (1.1,1.35) {MCP stack};
  \node[font=\scriptsize,anchor=west] at (1.1,0.5) {anode};
  \node[align=center] at (0,-0.5) {(b) MCP-PMT\\ short, well-defined path};
\end{scope}
\begin{scope}[shift={(10.4,0)}]
  \draw[glass,fill=blue!6] (0,1.5) circle (1.3);
  \foreach \a in {0,45,...,315}{
    \begin{scope}[shift={(0,1.5)},rotate=\a]
      \draw[fill=gray!40,thin] (0.35,-0.14) rectangle (0.85,0.14);
      \draw[very thick,blue!60!black] (0.9,-0.18)--(0.9,0.18);
    \end{scope}}
  \foreach \y in {0.6,1.2}{\draw[ph] (2.1,1.5+\y*0.7+0.5)--(1.45,1.5+\y*0.5+0.05);}
  \node[font=\scriptsize,anchor=west] at (1.4,2.95) {pressure vessel};
  \node[font=\scriptsize,anchor=west] at (1.4,0.35) {small PMTs};
  \node[align=center] at (0,-0.5) {(c) multi-PMT module\\ directional sensitivity};
\end{scope}
\begin{scope}[shift={(15.0,0)}]
  \foreach \i in {0,...,4}{\foreach \j in {0,...,4}{
     \draw[fill=gray!15,thin] ({-0.8+0.32*\i},{0.6+0.32*\j}) rectangle ++(0.3,0.3);}}
  \fill[red!60] (0.12,1.24) rectangle ++(0.3,0.3);
  \draw[ph] (0.3,3.3)--(0.27,1.6);
  \node[font=\scriptsize,anchor=west] at (1.0,1.7) {fired microcell};
  \node[font=\scriptsize,anchor=west] at (1.0,0.9) {APD $+$ $R_q$};
  \node[align=center] at (0.0,-0.5) {(d) SiPM\\ Geiger-mode cell array};
\end{scope}
\end{tikzpicture}%
}
\caption{Schematic cross-sections of the photosensor technologies used in water Cherenkov detection. (a)~Dynode PMT: a photoelectron released from the photocathode is multiplied by secondary emission at successive dynodes. (b)~Microchannel-plate PMT, in which the dynode chain is replaced by one or more channel plates, giving a more compact structure and better timing. (c)~Multi-PMT module, in which many small tubes behind a common window provide intrinsic directional sensitivity and redundancy. (d)~Silicon photomultiplier, an array of Geiger-mode avalanche-photodiode microcells with individual quenching resistors, whose summed output is proportional to the number of fired cells.}
\label{fig:photosensors}
\end{figure}
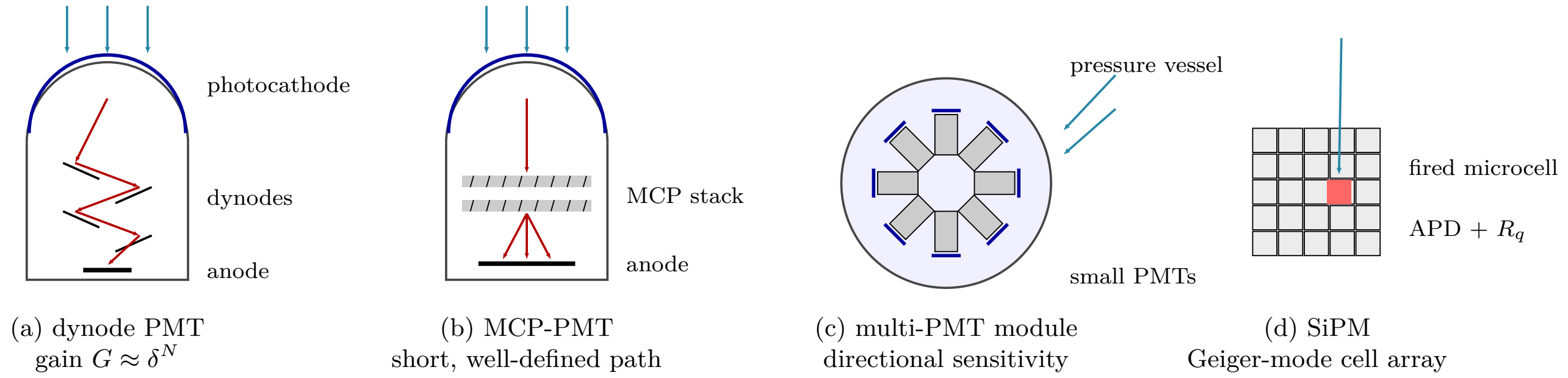

The photosensor is the component that converts Cherenkov light into an electronic signal, and its properties (quantum efficiency, timing resolution, dynamic range, gain stability, physical size, and cost) propagate directly into the physics reach of the detector. The diversity of WCD applications has driven a corresponding diversity of photosensor solutions, and the choice among them is one of the defining decisions in any WCD design. Figure~\ref{fig:photosensors} sketches the four main families discussed below.

\subsection{Conventional large-area photomultiplier tubes}
\label{subsec:conventional_pmt}

The large-area photomultiplier tube (PMT) remains the workhorse of water Cherenkov detection. In a PMT, a photon striking the bialkali photocathode liberates a photoelectron by the photoelectric effect with a wavelength-dependent probability, the quantum efficiency, and the photoelectron is then focused onto a chain of dynodes held at successively higher potentials, at each of which secondary emission multiplies the electron number. With $N$ dynodes of mean secondary-emission factor $\delta$, the overall gain is
\begin{equation}
    G \simeq \delta^{N},
    \label{eq:pmt_gain}
\end{equation}
so that a single photoelectron produces a measurable charge pulse at the anode with a gain of the order of $10^{6}$--$10^{7}$ \cite{Leo1994,Grupen2008}. Because $G$ depends exponentially on the number of stages and on the dynode voltage, its stability must be monitored continuously, as discussed in Section~\ref{subsec:calibration}. In distributed surface arrays such as Auger, HAWC, and LAGO, 8- to 9-inch PMTs with bialkali photocathodes and a peak quantum efficiency of the order of \SI{20}{\percent} provide a well-understood, robust, and comparatively inexpensive readout \cite{PierreAuger2015NIM,HAWC2013,Kaptanoglu2018R5912}. The operating gain is set by the experiment and can be well below the nominal range quoted above: in the Auger surface detector, the high voltage of each PMT is adjusted so that the peak pulse height of a vertical muon corresponds to a fixed number of ADC channels, which gives a mean gain of about $3.4\times10^{5}$ for a mean of $\approx94$ photoelectrons per VEM \cite{AugerCalib2006}. In the large neutrino detectors, the emphasis shifts to maximizing photocathode coverage with the largest available tubes: Super-Kamiokande is instrumented with 20-inch PMTs \cite{SuperK2003}, and Hyper-Kamiokande will use an improved 20-inch tube with a peak quantum efficiency raised to about \SI{30}{\percent} and, through a redesigned dynode and collection geometry, roughly doubled overall detection efficiency relative to the original Super-K tubes \cite{HyperKPMT2020}.

Several performance parameters govern the suitability of a PMT for a given application. The quantum efficiency and the photocathode area together set the light-collection capability. The transit-time spread, the jitter in the arrival time of the anode pulse for photons arriving at the same instant, limits the timing resolution and hence the quality of ring-imaging and vertex reconstruction; it ranges from several nanoseconds for the large hemispherical-dynode tubes down to well under a nanosecond for small tubes \cite{PMT20inchReview2025}. The dark-noise rate, arising from thermionic emission at the photocathode, sets a floor on the single-photoelectron sensitivity and must be kept low for low-energy or low-rate applications. Afterpulsing, produced when residual gas ions drift back to the photocathode and release further electrons microseconds after the primary pulse, complicates the interpretation of signals on long timescales, as in supernova-neutrino detection. Gain stability, linearity, and insensitivity to the local magnetic field round out the list, and all of these must be balanced against cost and against the sheer number of channels required, which for the largest detectors runs to tens of thousands. As a quantitative example, the transit-time spread (FWHM) of the 20-inch tube was reduced from about \SI{6.7}{ns} for the Super-Kamiokande R3600 to about \SI{2.6}{ns} for the Box\&Line R12860 developed for Hyper-Kamiokande. For a Gaussian response these FWHM values correspond to $\sigma\approx\SI{2.8}{ns}$ and $\approx\SI{1.1}{ns}$, consistent with the single-photon timing resolutions of \SIrange{2}{3}{ns} and \SI{1}{ns} quoted for the two tubes in the design report \cite{HyperK2018}. The dark rate of the R12860 is targeted at about \SI{4}{kHz} at the temperature of the detector water \cite{HyperK2018,HyperKPMT2020}.

\subsection{Microchannel-plate PMTs}
\label{subsec:mcp_pmt}

Microchannel-plate photomultipliers (MCP-PMTs) replace the conventional dynode chain with one or more microchannel plates, thin glass wafers perforated by millions of microscopic channels, each acting as a continuous-dynode electron multiplier. A photoelectron entering a channel is multiplied by successive wall collisions as it is accelerated along the channel, producing gain in a far more compact structure than a dynode chain, with several attendant advantages: improved timing resolution, because the electron path length is short and well defined; better spatial uniformity of response across the photocathode; and reduced afterpulsing. Large-area 20-inch MCP-PMTs were developed in China for JUNO, where high detection efficiency and uniformity across a very large number of channels are essential to the energy-resolution goals of the experiment; mass production achieved an average quantum efficiency at \SI{400}{nm} of about \SI{32}{\percent}, with the best tubes reaching \SI{35}{\percent} \cite{JUNO_MCP_PMT2021}; the mean photon-detection efficiency of the JUNO MCP-PMTs is \SI{30.1}{\percent} \cite{JUNOWCD2026}. Their timing, however, is not superior to that of conventional dynode tubes of the same size. In the JUNO mass-characterization campaign, the transit-time distribution of the NNVT 20-inch MCP-PMTs is non-Gaussian and is characterized by a truncated standard deviation of $\approx\SI{7.0}{ns}$, compared with $\approx\SI{1.3}{ns}$ (Gaussian $\sigma$) for the Hamamatsu dynode tubes \cite{JUNOPMTMassTest}. The sub-nanosecond timing associated with the MCP technology applies to small-format devices and not to the 20-inch tubes discussed here. The same technology has been considered for cosmic-ray and gamma-ray applications, where timing is at a premium. The MCP approach illustrates how photosensor development is increasingly driven by the specific reconstruction requirements of the host experiment rather than by generic figures of merit alone, and how a photosensor originally developed for one experiment can propagate to others once the manufacturing base exists.

\subsection{Multi-PMT optical modules}
\label{subsec:mpmt}

An alternative to a single very large tube is a module packing many small PMTs into one pressure vessel. The Hyper-Kamiokande multi-PMT (mPMT) module groups a number of 3-inch PMTs (19 per module in the baseline design) behind a common window, providing intrinsic directional sensitivity, finer granularity, improved photon-counting capability, and a degree of redundancy \cite{HyperKmPMT2025}. A first purpose of the mPMTs in Hyper-Kamiokande is the calibration of the water absorption: without them, the statistical uncertainty on this measurement is above \SI{5}{\percent}, with 300 modules it falls to $\sim\SI{2}{\percent}$, and with the 808 modules foreseen it reaches \SI{1}{\percent} \cite{HyperKmPMT2025}. The advantages follow from the segmentation: several small tubes viewing the same region resolve the direction from which light arrives, which a single large tube cannot; they count individual photons more cleanly because each tube sees fewer of them; and the failure of one tube degrades the module only slightly rather than losing a large photocathode area outright. The same concept underlies the digital optical modules of the KM3NeT neutrino telescope, which house dozens of 3-inch PMTs in a glass sphere \cite{KM3NeT2016}. The trade-off is one of complexity and calibration effort, with many more channels, each needing its own high-voltage and readout, against the gains in angular resolution and particle identification. For the next generation of large detectors, the mPMT concept is increasingly attractive as the cost of small PMTs and their associated electronics falls; it is also under study for the outer, low-fill-factor array of SWGO \cite{SWGOFinal2025}.

\subsection{Silicon photomultipliers}
\label{subsec:sipm}

Silicon photomultipliers (SiPMs) are arrays of avalanche photodiodes operated in Geiger mode, in which each microcell discharges fully when triggered by a single photoelectron and is then quenched and recharged; the summed output of many such cells gives a signal proportional, up to saturation, to the number of detected photons. The photon-detection efficiency is conventionally written as
\begin{equation}
    \mathrm{PDE}(\lambda) = \mathrm{QE}(\lambda)\,\varepsilon_{\mathrm{geom}}\,P_{\mathrm{trig}},
    \label{eq:pde}
\end{equation}
the product of the intrinsic quantum efficiency, the geometrical fill factor of the active area, and the avalanche-triggering probability. SiPMs offer high peak PDE (of the order of \SIrange{40}{60}{\percent} for near-ultraviolet-sensitive devices \cite{FBK_SiPM2019}), a compact and rugged solid-state form factor, low operating voltage, excellent single-photon timing, and insensitivity to magnetic fields. These properties make them attractive for compact and modular WCD concepts, including hemispherical light-trap detectors \cite{HemisphericalWCD2026}, and for space-based Cherenkov instruments, where the low voltage and ruggedness are decisive. Their principal drawbacks in the WCD context are a dark-count rate that is high at room temperature and strongly temperature-dependent, a limited dynamic range set by the finite number of microcells per device, and optical crosstalk, in which a photon generated in one avalanche triggers a neighboring cell. These are managed through cooling, careful cell sizing, timing-based rejection of the random dark-count background, and appropriate front-end design, and they are the subject of active device-level development, including for next-generation ring-imaging detectors \cite{SiPM_RICH2026}. As SiPM technology matures and costs decline, their role in water Cherenkov detection is expected to grow, potentially in hybrid schemes that combine them with PMTs.

\subsection{Wavelength-shifting techniques}
\label{subsec:wls}

Wavelength shifting is a light-collection scheme rather than a photosensor class, and can be combined with any of the sensors discussed above. It improves light collection by shifting the wavelength of the Cherenkov photons into a band better matched to the photosensor. Water-soluble wavelength-shifting compounds absorb ultraviolet Cherenkov photons that would otherwise be lost to water absorption or fall outside the photosensor sensitivity, re-emitting them isotropically at longer wavelengths, where both the water transmission and the photocathode quantum efficiency are higher. A recent demonstration of doping ultrapure water with the wavelength shifter 4-methylumbelliferone at the part-per-million level reported roughly a threefold increase in detected Cherenkov light yield without measurable loss of transparency, a substantial gain for low-energy applications and muon-veto systems \cite{Nyanda2025_4MU}. Wavelength-shifting fibers or plates can similarly collect light over a large area and channel it to a small, inexpensive photosensor, a scheme particularly suited to modular designs. In every case, the gains in collected light must be weighed against the loss of timing and directional information introduced by the isotropic re-emission, by the finite fluorescence lifetime of the shifter, and by the transport time within a fiber or plate, so that wavelength shifting is most attractive where total light yield matters more than timing or direction.

\subsection{Comparative analysis}
\label{subsec:photosensor_comparison}

No single photosensor is optimal across all WCD applications; the appropriate choice depends on whether the design prioritizes photocathode coverage, timing, granularity, cost per unit area, or robustness in a harsh environment. Table~\ref{tab:photosensors} summarizes the principal characteristics of the technologies discussed above as a guide to this multidimensional trade-off.

\begin{table}[htbp]
\centering
\caption{Comparison of photosensor technologies for water Cherenkov detection. Quantum efficiency (QE, probability that a photon releases a photoelectron), collection efficiency (CE, probability that the photoelectron initiates the multiplication process) and photon-detection efficiency (PDE) are distinct quantities and are not directly comparable across rows: for PMTs the peak QE is quoted, for SiPMs the peak PDE $=\mathrm{QE}\,\varepsilon_{\mathrm{geom}}P_{\mathrm{trig}}$. The transit-time spread (TTS) definition is given for each entry. Dynode PMTs \cite{Kaptanoglu2018R5912,SuperK2003,HyperK2018,PMT20inchReview2025}; MCP-PMT (NNVT, JUNO) \cite{JUNO_MCP_PMT2021,JUNOPMTMassTest,PMT20inchReview2025}; multi-PMT modules \cite{HyperKmPMT2025}; SiPM \cite{FBK_SiPM2019,SiPM_RICH2026}.}
\label{tab:photosensors}
\small
\begin{tabular}{p{3.4cm}p{2.6cm}p{3.9cm}p{2.5cm}p{1.8cm}}
\toprule
Technology & Peak QE (PDE for SiPM) & TTS (definition) & Dynamic range$^{a}$ & Rel.\ cost/area$^{b}$ \\
\midrule
Dynode PMT, 20\,inch (R3600 / R12860) & $\sim$20--25\% / $\sim$30\% (QE) & \SI{6.7}{ns} / \SI{2.6}{ns} (FWHM); $\approx$\SI{1.3}{ns} (Gaussian $\sigma$, HPK tubes in JUNO) & wide & moderate \\
MCP-PMT, 20\,inch (NNVT, JUNO) & $\sim$32\% mean at \SI{400}{nm} (QE) & $\approx$\SI{7.0}{ns} (truncated standard deviation; non-Gaussian) & wide & higher \\
Multi-PMT module (19 $\times$ \SI{7.7}{cm} PMTs) & n.q.$^{c}$ & n.q.$^{c}$; reported as better than the \SI{50}{cm} PMT \cite{HyperKmPMT2025} & wider than the \SI{50}{cm} PMT; charge range \SIrange{1}{100}{p.e.} per PMT \cite{HyperKmPMT2025} & n.q.$^{c}$ \\
SiPM (NUV-sensitive) & 40--60\% (PDE) & $<$\SI{1}{ns} (single-photon timing resolution) & limited by number of microcells & falling \\
\bottomrule
\end{tabular}
\\[2pt]
{\footnotesize $^{a}$ At nominal gain, before saturation. $^{b}$ Per unit photocathode (active) area, at the production volumes of the cited experiments. $^{c}$ n.q.: not quoted in the cited source.}
\end{table}

\section{Signal Formation and Event Reconstruction}
\label{sec:signal_reconstruction}

Having produced and collected Cherenkov light, a WCD must translate the resulting photosensor signals into physical quantities: the type, energy, direction, and arrival time of the particles that traversed the detector. The reconstruction strategy depends strongly on the detector geometry, ranging from the interpretation of a single integrated pulse in a compact surface tank to full ring imaging in a giant cavern.

\subsection{Cherenkov light propagation and collection}
\label{subsec:light_propagation}

Within the detector volume, the Cherenkov photons propagate directly to the photosensors or reach them after one or more reflections from the liner. The balance between direct and reflected light distinguishes the two fundamental modes of WCD operation. In a small, diffusively lined tank, the directional information of the original Cherenkov cone is largely scrambled by multiple reflections, and the detector effectively integrates the total light produced; the arrival-time distribution of the photons then reflects the geometry of the tank and the position of the track rather than the emission cone, showing a prompt component from direct light followed by a tail from photons that have undergone one or more reflections, each of which adds a path-length delay. In this integrating mode, the observable is essentially the total charge, and the design goal is to collect it uniformly regardless of where in the tank the particle passed. In a large, transparent volume, by contrast, a substantial fraction of the light reaches the photosensors directly, preserving the ring pattern and enabling directional reconstruction; here the walls are made absorptive or are simply far away, so that reflected light does not blur the ring. The reflectivity of the liner, the transparency of the water, and the photosensor coverage together determine both the total collected light and the degree to which directional information survives, and the choice of operating mode is one of the first decisions in a detector design, following directly from whether the science requires calorimetry or imaging.

\subsection{Signal characterization and resolution}
\label{subsec:signal_characterisation}

The primary observables extracted from each photosensor are the integrated charge, which measures the number of collected photoelectrons and hence the local energy deposition, and the signal timing, characterized by the first-photon arrival time and the pulse shape \cite{PierreAuger2015NIM,HAWC2013,Kaptanoglu2018R5912}. Because photoelectron counting obeys Poisson statistics, the number of photoelectrons collected for a mean expectation $\bar N_{\mathrm{pe}}(E)=\langle N_{\mathrm{pe}}\rangle$ fluctuates by $\sqrt{\bar N_{\mathrm{pe}}}$. For a response that is linear in the deposited energy, $\bar N_{\mathrm{pe}}\propto E$, this gives the ideal, photoelectron-limited resolution
\begin{equation}
    \frac{\sigma_E}{E} \simeq \frac{1}{\sqrt{N_{\mathrm{pe}}}} \oplus c,
    \label{eq:resolution}
\end{equation}
where $c$ collects the energy-independent contributions (calibration, water-attenuation drifts, and geometry-dependent response) and $\oplus$ denotes addition in quadrature \cite{FabjanGianotti2003,Leo1994}. Eq.~\eqref{eq:resolution} is the best case. The general expression, obtained by propagating the Poisson fluctuation of $N_{\mathrm{pe}}$ through the response function, is given by Eq.~\eqref{eq:resolution_general},
\begin{equation}
    \frac{\sigma_E}{E} \approx \frac{1}{\sqrt{\bar N_{\mathrm{pe}}}\,\left|\,\mathrm{d}\ln\bar N_{\mathrm{pe}}/\mathrm{d}\ln E\,\right|},
    \label{eq:resolution_general}
\end{equation}
which reduces to the photoelectron-limited term of Eq.~\eqref{eq:resolution} (i.e., for $c\to 0$) only when $\mathrm{d}\ln\bar N_{\mathrm{pe}}/\mathrm{d}\ln E=1$. Saturation, non-linear response, or position-dependent collection modify this relation through the logarithmic slope in the denominator of Eq.~\eqref{eq:resolution_general}: a slope below unity degrades the resolution, while a slope above unity improves it. It is also necessary to distinguish three quantities: the resolution on the measured charge, which is set by photoelectron statistics; the resolution on the energy deposited in the detector, which in addition includes the response variations just listed; and the resolution on the primary energy of the shower, which is dominated by shower-to-shower fluctuations and is not given by Eq.~\eqref{eq:resolution} or Eq.~\eqref{eq:resolution_general}. Because $N_{\mathrm{pe}}$ is the product of the chain in Eq.~\eqref{eq:npe}, every design lever of Fig.~\ref{fig:efficiency_chain} translates directly into resolution through $\bar N_{\mathrm{pe}}$ in Eqs.~\eqref{eq:resolution} and~\eqref{eq:resolution_general}.

In surface-array tanks, the total integrated charge, calibrated in units of the signal from a vertical through-going muon (Section~\ref{subsec:calibration}), is the workhorse observable \cite{AugerCalib2006}. The pattern of charges across the array encodes the lateral distribution of the shower and hence its energy and core position: the signal $S(r)$ at a distance $r$ from the shower axis is fitted with a lateral distribution function, and the signal $S(r_{\mathrm{opt}})$ at the reference distance $r_{\mathrm{opt}}$ for which shower-to-shower fluctuations are minimal serves as the energy estimator (\SI{1000}{m} for the \SI{1.5}{km} Auger grid, hence $S(1000)$) \cite{Newton2007LDF,PierreAuger2015NIM,HAWC2013}. The timing of the signals across the array, meanwhile, encodes the geometry of the shower front as it sweeps across the ground. To first order, the front is a plane moving along the shower axis, to which a curvature correction is added, so that the arrival time at a station at position $\vec{x}_i$ is
\begin{equation}
    t_i = t_0 + \frac{\hat{n}\cdot(\vec{x}_i-\vec{x}_c)}{c} + \Delta t_{\mathrm{curv}}(r_i),
    \label{eq:front}
\end{equation}
where $\hat{n}$ is the propagation direction of the shower (to be reconstructed), $\vec{x}_c$ the core position, and $\Delta t_{\mathrm{curv}}$ a curvature correction that grows with the distance $r_i$ from the axis. The direction is obtained by fitting Eq.~\eqref{eq:front} to the observed arrival times, i.e., by minimizing $\chi^2=\sum_i (t_i^{\mathrm{obs}}-t_i)^2/\sigma_{t,i}^2$ \cite{Allekotte2008NIMA}. For $N$ stations with timing uncertainty $\sigma_t$ spanning a lever arm $D$, the angular resolution scales roughly as $\delta\theta\sim c\,\sigma_t/(D\sqrt{N})$. The effective $\sigma_t$ is not set by the electronics alone: it is dominated by the intrinsic fluctuations of the shower front, and is of the order of tens of nanoseconds or more per station, particularly at low station multiplicity. Together with the array spacing and the shower energy, this yields angular resolutions from a fraction of a degree to a few degrees; the Auger surface array, for example, reaches better than $1.6^{\circ}$ for events with more than three stations and better than $0.9^{\circ}$ with more than six \cite{PierreAuger2015NIM}. Within a single station, the pulse shape (its rise time, width, and decay) carries additional information about the type and trajectory of the particle \cite{Allekotte2008NIMA}, since a compact electromagnetic deposit produces a different temporal profile from that of a through-going muon. The dynamic range required is large, since a station near the shower core may see a signal thousands of times larger than one far out in the tail. This is one reason detectors often combine a large and a small photosensor, or a high- and low-gain readout of the same tube, so that both the faint and the intense signals are recorded without saturation \cite{AugerPrime2016,Abusleme2020JUNO}.

\subsection{Particle identification}
\label{subsec:particle_id}

The secondary particles reaching a ground-based WCD fall into three broad components: the electromagnetic component of electrons, positrons, and photons; the muonic component; and, less commonly, the hadronic component. The electromagnetic component produces compact, bright signals as the particles shower and stop within the water, depositing all their energy over a short path. Through-going muons, by contrast, cross the entire tank as minimum-ionizing particles, depositing energy at a nearly constant rate along an extended track and producing a characteristic signal whose magnitude depends mainly on the path length in water; this makes the through-going muon both a calibration standard and a tag for the hadronic showers in which muons are abundant. The hadronic component, when present, produces more complex signals through nuclear interactions in the water. The relative weighting of these components, inferred from the charge and timing of the signals and from their distribution across the array, is the basis of particle identification in a WCD and, ultimately, of the discrimination between gamma-ray and cosmic-ray primaries that determines the sensitivity of a gamma-ray observatory \cite{Schoorlemmer2019,SWGODoubleLayer2023}.

\subsection{Muon tagging in double-layer detectors}
\label{subsec:muon_tagging}

The double-layer geometry sharpens this discrimination by separating the muonic and electromagnetic components spatially, exploiting the difference in penetrating power described in Section~\ref{subsubsec:double_layer}. Electromagnetic particles are largely absorbed in the upper chamber, while penetrating muons pass into the optically isolated lower chamber and produce a signal there \cite{SWGODoubleLayer2023}. Because muons are far more abundant in hadron-induced showers than in gamma-induced showers, a lower-chamber signal flags a candidate event as hadronic background, and the fraction of events so tagged, together with the number of tagged muons, provides a statistical estimator of the primary type. The discrimination power of this technique depends on primary energy and zenith angle: at higher energies, showers contain more muons and the tagging is more effective, while at large zenith angles the increased atmospheric depth alters the muon-to-electromagnetic ratio. It is optimized through the relative sizing and optical treatment of the two chambers: a deeper upper chamber absorbs the electromagnetic component more completely, while a larger lower chamber intercepts more muons. It is the central figure of merit for gamma-ray observatories such as SWGO, where the achievable background rejection directly sets the sensitivity to faint sources. Because of punch-through (Sec.~\ref{subsubsec:double_layer}), a lower-chamber signal is not a pure muon tag: its purity must be quoted together with the mistag rate for gamma-induced showers, as a function of primary energy and zenith angle.

\subsection{Ring-imaging Cherenkov reconstruction}
\label{subsec:rich}

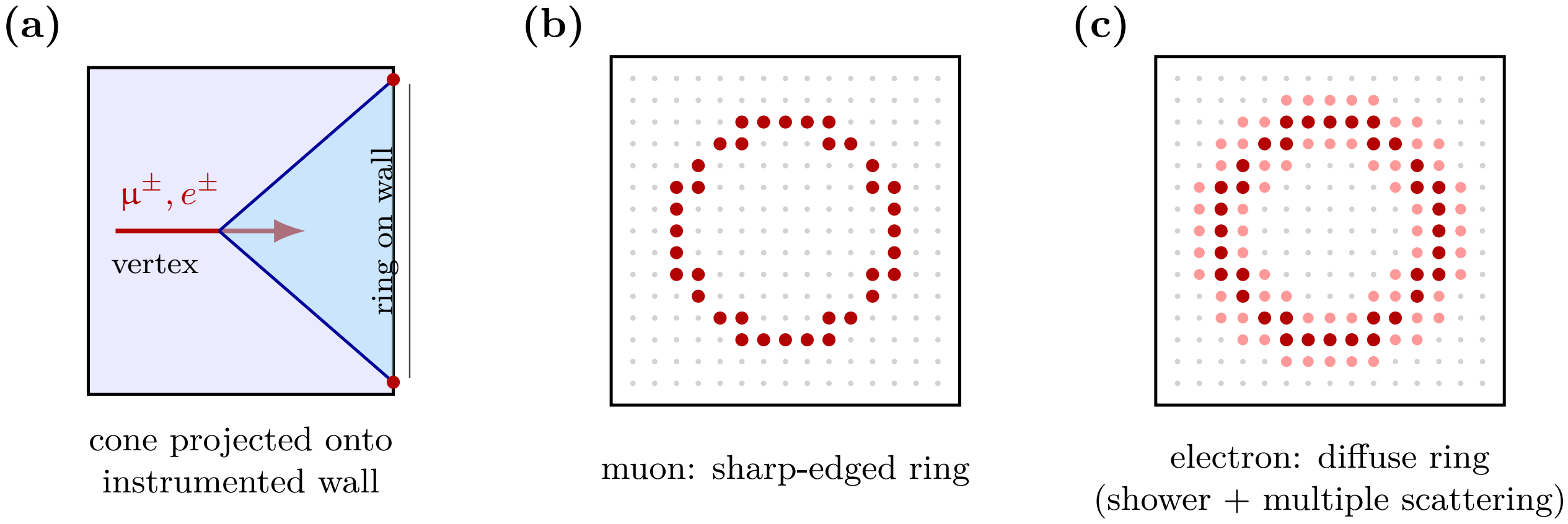
\begin{figure}[htbp]
\centering
\resizebox{\linewidth}{!}{%
\begin{tikzpicture}[>=Latex,font=\footnotesize]
\begin{scope}[shift={(0,0)}]
  \fill[blue!8] (0,0) rectangle (2.8,3);
  \draw[thick] (0,0) rectangle (2.8,3);
  \coordinate (V) at (1.2,1.5);
  \draw[red!70!black,very thick,->] (0.25,1.5) -- (V) -- (2.0,1.5);
  \node[red!70!black,anchor=south] at (0.75,1.55) {$\upmu^{\pm},e^{\pm}$};
  \fill[cyan!30,opacity=0.5] (V) -- (2.8,0.11) -- (2.8,2.89) -- cycle;
  \draw[blue!60!black,thick] (V) -- (2.8,0.11);
  \draw[blue!60!black,thick] (V) -- (2.8,2.89);
  \fill[red!70!black] (2.8,0.11) circle (0.06);
  \fill[red!70!black] (2.8,2.89) circle (0.06);
  \node[font=\scriptsize,anchor=east] at (V) [xshift=-0.05cm,yshift=-0.3cm] {vertex};
  \draw[gray!60!black,thin] (2.95,0.15) -- (2.95,2.85);
  \node[font=\scriptsize,rotate=90,anchor=south] at (2.98,1.5) {ring on wall};
  \node[font=\bfseries,anchor=south east] at (-0.1,3.05) {(a)};
  \node[align=center] at (1.4,-0.6) {cone projected onto\\ instrumented wall};
\end{scope}
\begin{scope}[shift={(6.4,1.5)}]
  \draw[thick] (-1.6,-1.6) rectangle (1.6,1.6);
  \foreach \x in {-1.4,-1.2,...,1.4}{\foreach \y in {-1.4,-1.2,...,1.4}{
    \pgfmathsetmacro{\d}{sqrt(\x*\x+\y*\y)}
    \pgfmathparse{abs(\d-1.0)<0.11 ? 1 : 0}
    \ifdim\pgfmathresult pt>0.5pt
      \fill[red!70!black] (\x,\y) circle (0.06);
    \else
      \fill[gray!35] (\x,\y) circle (0.025);
    \fi}}
  \node[font=\bfseries,anchor=south east] at (-1.7,1.55) {(b)};
  \node[align=center] at (0,-2.2) {muon: sharp-edged ring};
\end{scope}
\begin{scope}[shift={(11.4,1.5)}]
  \draw[thick] (-1.6,-1.6) rectangle (1.6,1.6);
  \foreach \x in {-1.4,-1.2,...,1.4}{\foreach \y in {-1.4,-1.2,...,1.4}{
    \pgfmathsetmacro{\d}{sqrt(\x*\x+\y*\y)}
    \pgfmathparse{abs(\d-1.0)<0.13 ? 2 : (abs(\d-1.0)<0.34 ? 1 : 0)}
    \ifdim\pgfmathresult pt>1.5pt
      \fill[red!70!black] (\x,\y) circle (0.06);
    \else\ifdim\pgfmathresult pt>0.5pt
      \fill[red!40!white] (\x,\y) circle (0.05);
    \else
      \fill[gray!35] (\x,\y) circle (0.025);
    \fi\fi}}
  \node[font=\bfseries,anchor=south east] at (-1.7,1.55) {(c)};
  \node[align=center] at (0,-2.3) {electron: diffuse ring\\ (shower $+$ multiple scattering)};
\end{scope}
\end{tikzpicture}%
}
\caption{Ring-imaging reconstruction in a large water Cherenkov detector (schematic hit maps). (a)~The Cherenkov cone emitted along the track projects onto the instrumented wall as a ring. (b)~A muon travels in a nearly straight line and produces a sharp-edged ring of hit PMTs. (c)~An electron initiates a short electromagnetic shower whose many low-energy secondaries are multiply scattered, producing a superposition of slightly displaced rings that appears diffuse \cite{SuperK2003}. The different ring sharpness is the basis of muon/electron separation and hence of flavor identification.}
\label{fig:ring}
\end{figure}

In the large underground detectors, the preserved Cherenkov ring pattern enables a far more detailed reconstruction (Fig.~\ref{fig:ring}). A charged particle produced in a neutrino interaction radiates a cone of light that projects onto the instrumented wall as a ring, and the pattern of hit PMTs, together with their arrival times, is fitted to reconstruct the vertex, direction, momentum, and identity of the parent particle. The fit maximizes the likelihood of the observed charges $q_i$ and times $t_i$ over all PMTs, including those with no signal, through the log-likelihood in Eq.~\eqref{eq:ring_likelihood},
\begin{equation}
    \ln\mathcal{L}(\vec{v},\hat{d},p,\mathrm{PID}) = \sum_{i}\ln P\!\left(q_i,t_i\,\middle|\,\vec{v},\hat{d},p,\mathrm{PID}\right),
    \label{eq:ring_likelihood}
\end{equation}
where $\vec{v}$ is the vertex, $\hat{d}$ the direction, $p$ the momentum, and $\mathrm{PID}$ the particle hypothesis. Particle identification then follows from the likelihood ratio between hypotheses evaluated with Eq.~\eqref{eq:ring_likelihood}, for example $\ln(\mathcal{L}_e/\mathcal{L}_\upmu)$ \cite{SuperK2003}. The position of the ring fixes the direction; its opening angle constrains the velocity and hence, combined with the momentum, the mass, although for relativistic particles ($\beta\approx 1$) the angle saturates, so this constraint is useful mainly near the Cherenkov threshold; and the total collected charge measures the energy, or the momentum for relativistic particles. The sharpness of the ring distinguishes particle types: a muon, which travels in a nearly straight line and does not shower, produces a sharp-edged ring, whereas an electron, through its electromagnetic shower and the multiple scattering of the low-energy electrons within it, produces a superposition of many slightly displaced rings that appears fuzzy \cite{SuperK2003}. This muon/electron separation is the basis of the flavor identification in neutrino-oscillation measurements. Events with a single ring are separated from those with several, the latter arising from multi-particle final states, a capability central to the neutrino-flavor and proton-decay analyzes of Super-Kamiokande and, prospectively, Hyper-Kamiokande \cite{SuperK2003,HyperK2018}. This ring-imaging mode represents the fullest exploitation of the directional information carried by Cherenkov light, and it is the reason the large neutrino detectors invest in transparent water, high photocathode coverage, and good timing.

\subsection{Calibration methods}
\label{subsec:calibration}

Robust calibration underpins every WCD measurement, since the raw observables, photosensor charges and times, must be converted into physical quantities through a chain of calibration constants that may drift over the life of the experiment. In surface arrays, the omnipresent flux of atmospheric muons provides a natural standard candle: the mean charge deposited by a vertical, central through-going muon defines the vertical-equivalent-muon (VEM) unit, $Q_{\mathrm{VEM}}$, in terms of which all station signals are expressed, so that a signal is quoted as $S=Q/Q_{\mathrm{VEM}}$. Since vertical muons cannot be selected directly in every tank, the position of the peak of the charge histogram of omnidirectional muons is monitored continuously and related to $Q_{\mathrm{VEM}}$ through a reference measurement with a dedicated muon telescope \cite{AugerCalib2006,PierreAuger2015NIM}. This provides a common and continuously available energy scale across a large array, one that automatically tracks slow changes in water clarity or photosensor gain. At the level of individual photosensors, the single-photoelectron response, the charge distribution produced by isolated photoelectrons, is used to monitor and equalize gains, since its peak position fixes the gain and its width the charge resolution. Dedicated light-injection systems using lasers or LEDs at known positions and times provide timing, charge, and uniformity calibration, allowing the relative timing of thousands of channels to be aligned to sub-nanosecond precision, and in the large detectors the same injected light measures the water attenuation length in situ by comparing the light received at different distances from the source. Radioactive sources lowered into the detector, and samples of cosmic-ray muons and their decay (Michel) electrons, whose spectrum extends to about \SI{53}{MeV}, supply additional independent calibration points that anchor the absolute energy scale \cite{LAGO2026,SuperK2003}. Together, these methods maintain the stable, well-understood energy and timing scales on which the physics results depend, and the continuous monitoring they provide is itself a primary diagnostic of the health of the detector.

\section{Monte Carlo Simulation Frameworks}
\label{sec:simulation}

\begin{figure}[htbp]
\centering
\resizebox{\linewidth}{!}{%
\begin{tikzpicture}[
  bx/.style={draw,rounded corners=2pt,thick,align=center,font=\footnotesize,minimum height=1.15cm,minimum width=3.6cm},
  arr/.style={-{Latex[length=3pt]},thick},
  lab/.style={font=\scriptsize,align=center,text=gray!45!black}]
\node[bx,fill=red!8]  (p)  at (0,0)    {Primary spectrum\\ and composition};
\node[bx,fill=blue!8] (as) at (5.0,0)  {Air-shower generator\\ (CORSIKA, AIRES)};
\node[bx,fill=blue!8] (th) at (10.0,0) {Thinning \&\\ resampling};
\draw[arr] (p)--(as); \draw[arr] (as)--(th);
\node[lab,anchor=south] at (as.north) {hadronic models:\\ Sibyll, EPOS-LHC, QGSJET-II};
\node[bx,fill=gray!12]  (gp) at (10.0,-2.6) {Ground particles\\ (type, $E$, $\vec{x}$, $t$, $\hat{d}$)};
\node[bx,fill=cyan!14]  (ds) at (5.0,-2.6)  {Detector simulation\\ Geant4 / WCSim / Offline\\ Cherenkov $+$ optical transport};
\node[bx,fill=gray!12]  (rs) at (0,-2.6)    {Photosensor \& electronics\\ response, trigger};
\draw[arr] (th.south) -- (gp.north);
\draw[arr] (gp)--(ds); \draw[arr] (ds)--(rs);
\node[bx,fill=green!12] (rc) at (0,-5.2)    {Reconstruction \&\\ analysis};
\node[bx,fill=yellow!14] (va) at (5.0,-5.2) {Calibration data \&\\ validation (VEM, $t$-spectra)};
\draw[arr] (rs)--(rc);
\draw[arr,dashed] (va)--(ds);
\draw[arr,dashed] (va)--(rc);
\node[bx,dashed,fill=orange!10,minimum width=3.9cm] (fs) at (10.0,-5.2) {Fast simulation:\\ parameterization or ML surrogate};
\draw[arr,dashed] (gp.south) -- (fs.north);
\draw[arr,dashed] (fs.south) -- ++(0,-0.9) -| (rc.south);
\end{tikzpicture}%
}
\caption{Monte Carlo simulation chain for a ground-based water Cherenkov array. An air-shower generator, driven by an assumed primary spectrum and a hadronic-interaction model, produces the particles reaching the ground after thinning and resampling \cite{CORSIKA1998,Kobal2001Thinning,Billoir2008Thinning}; these are injected into a detailed optical-photon simulation \cite{Geant42003,WCSim,Argiro2008Offline} followed by a model of the photosensor and electronics. A fast parameterization or machine-learning surrogate (dashed) can replace the detailed optical transport, and calibration data close the loop by validating the inputs and outputs of the chain.}
\label{fig:simchain}
\end{figure}
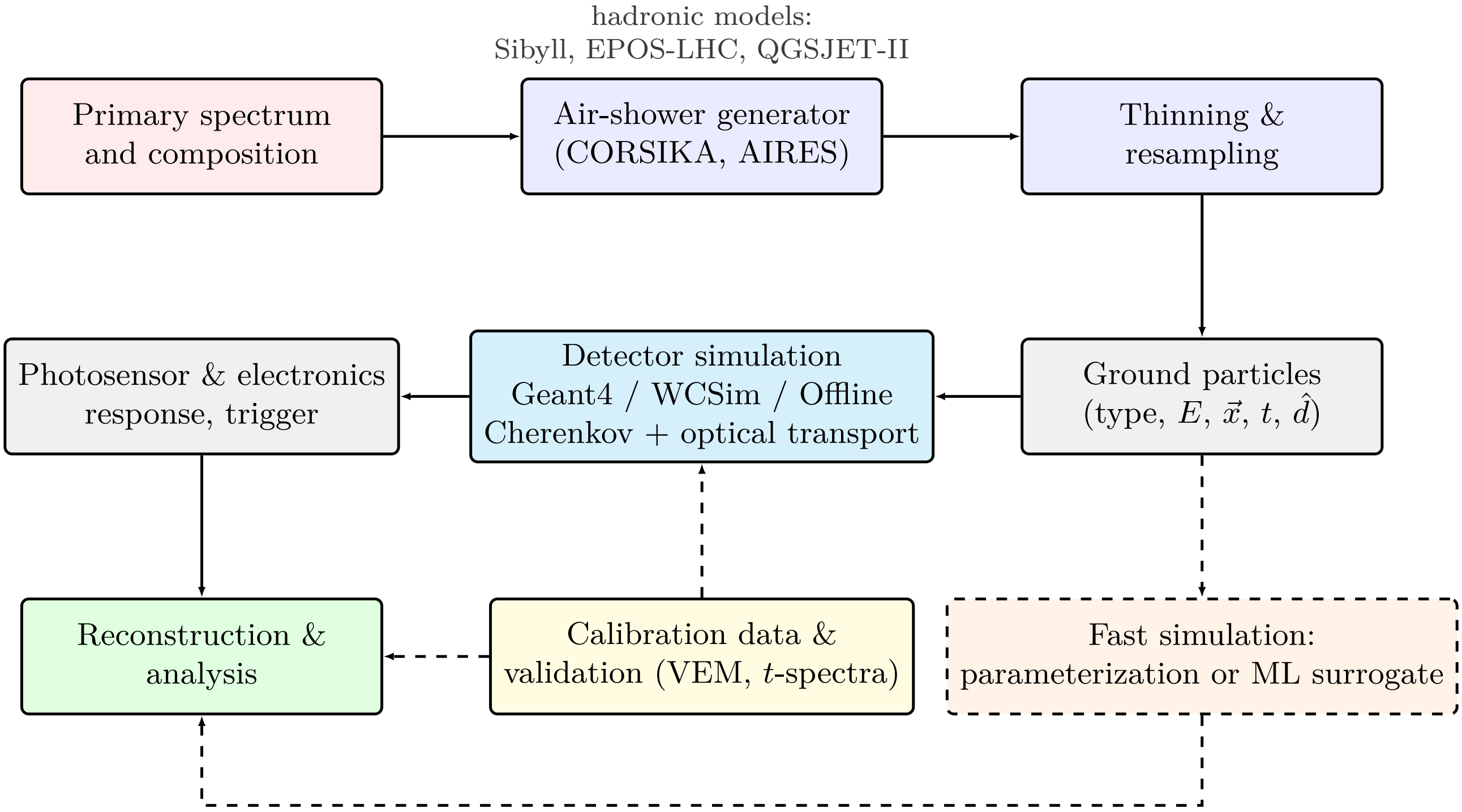

Simulation is indispensable at every stage of a WCD's life, from the optimization of geometry and photosensor placement in the design phase, through the interpretation of calibration data, to the extraction of physics results from reconstructed events. Because the Cherenkov signal depends on a chain of processes (particle transport, photon generation, optical propagation, and photosensor response) that is difficult to treat analytically, Monte Carlo methods are the standard tool. Figure~\ref{fig:simchain} summarizes the chain for a ground-based array.

\subsection{Geant4 detector modeling}
\label{subsec:geant4}

Geant4 is the most widely used toolkit for modeling the detector response of WCDs \cite{Geant42003,Geant42006,Geant42016}. It provides a flexible description of the detector geometry and materials, a comprehensive set of electromagnetic and hadronic physics processes governing the transport of the primary and secondary particles, and, critically for WCDs, a dedicated treatment of optical photons. The Cherenkov process generates optical photons along charged-particle tracks according to the Frank--Tamm spectrum, with the correct polarization and angular distribution; these photons are then propagated through the water subject to absorption, Rayleigh scattering, and boundary processes of reflection and refraction at the liner and photosensor surfaces, with optional wavelength shifting. The photosensor response is modeled by folding the arriving photon flux with the wavelength-dependent quantum efficiency, the collection efficiency, and the electronic noise of the device.

\begin{figure}[htbp]
\centering
\resizebox{\linewidth}{!}{%
\begin{tikzpicture}[every node/.style={font=\footnotesize}]
\begin{scope}[shift={(0,0)}]
  \def\w{3.6}\def\h{2.8}\def\ry{0.6}
  \begin{scope}
    \clip (0,0) -- (0,\h) arc (180:360:{\w/2} and \ry) -- (\w,0)
          arc (0:-180:{\w/2} and \ry) -- cycle;
    \fill[blue!11] (0,-\ry) rectangle (\w,\h);
  \end{scope}
  \draw[thick] (0,0)--(0,\h);
  \draw[thick] (\w,0)--(\w,\h);
  \draw[thick] (\w,0) arc (0:-180:{\w/2} and \ry);
  \draw[thick,dashed] (0,0) arc (180:0:{\w/2} and \ry);
  \draw[thick] (\w/2,\h) ellipse ({\w/2} and \ry);
  \foreach \px in {0.85,1.55,2.25,2.95}{
     \fill[gray!40] (\px,0.04) ++(-0.16,0) arc (180:360:0.16 and -0.09);
     \draw[thin,gray!55!black] (\px-0.16,0.04)--(\px+0.16,0.04);}
  \coordinate (A) at (1.15,\h+0.5);
  \coordinate (Bp) at (2.55,0.35);
  \draw[red!75!black,very thick,->] (A)--(Bp);
  \node[red!70!black,anchor=south east,font=\small] at (A){$\upmu$};
  \coordinate (Pc) at ($(A)!0.5!(Bp)$);
  \fill[red!75!black] (Pc) circle (0.04);
  \def\trackang{-58}\def\cang{41}\def\Lc{1.15}
  \coordinate (eA) at ($(Pc)+({\trackang+\cang}:\Lc)$);
  \coordinate (eB) at ($(Pc)+({\trackang-\cang}:\Lc)$);
  \fill[cyan!25,opacity=0.4] (Pc)--(eA) arc ({\trackang+\cang}:{\trackang-\cang}:\Lc)--cycle;
  \draw[blue!55!black,thin] (Pc)--(eA);
  \draw[blue!55!black,thin] (Pc)--(eB);
  \foreach \t in {0.2,0.5,0.8}{
    \coordinate (ph) at ($(eA)!\t!(eB)$);
    \draw[cyan!55!black,-{Latex[length=2pt]},thin] (Pc)--(ph);}
  \node[cyan!55!black,anchor=west,font=\scriptsize,align=left] at (\w+0.06,1.6){Cherenkov\\photons};
  \node[anchor=south west,align=left] at (0.02,\h+1.05){(a) sketch of a muon\\ crossing the tank};
\end{scope}
\begin{scope}[shift={(6.6,0)}]
\begin{axis}[
  width=6.4cm,height=4.6cm,
  xlabel={signal (VEM)},ylabel={counts (arb.)},
  ylabel near ticks,
  axis lines=box,
  xmin=0,xmax=5,ymin=0,ymax=1.15,ytick=\empty,
  xtick={0,1,2,3,4,5},
  title={(b) expected muon charge spectrum},title style={font=\footnotesize},
]
\addplot[blue!60!black,very thick,fill=blue!20,domain=0:5,samples=120]
  {exp(-0.5*(((x-0.95)/0.22)+exp(-((x-0.95)/0.22))))/0.6065} \closedcycle;
\draw[red!60!black,dashed,thick] (axis cs:1,0)--(axis cs:1,1.05);
\end{axis}
\end{scope}
\begin{scope}[shift={(13.2,0)}]
\begin{axis}[
  width=6.4cm,height=4.6cm,
  xlabel={photon arrival time (ns)},ylabel={photons (arb.)},
  ylabel near ticks,
  axis lines=box,
  xmin=0,xmax=60,ymin=0,ymax=1.1,ytick=\empty,
  xtick={0,10,20,30,40,50,60},
  title={(c) expected arrival-time distribution},title style={font=\footnotesize},
]
\addplot[cyan!55!black,very thick,fill=cyan!20,domain=0:60,samples=120]
  {0.35*exp(-x/6)+0.65*exp(-x/22)} \closedcycle;
\end{axis}
\end{scope}
\end{tikzpicture}%
}
\caption{Illustrative sketch of the signals produced by an atmospheric muon crossing a water Cherenkov detector tank. (a)~An inclined muon traverses the cylindrical tank and radiates a forward cone of Cherenkov photons that reach the floor PMTs by direct and reflected paths. (b)~Expected shape of the muon charge spectrum in vertical-equivalent-muon (VEM) units, with its peak near 1\,VEM, the quantity used for calibration \cite{PierreAuger2015NIM,AugerCalib2006}. (c)~Expected shape of the photon arrival-time distribution at a PMT, with a prompt rise followed by an exponential tail from reflected light. All panels are schematic and are not simulation output or measured data.}
\label{fig:geant4}
\end{figure}
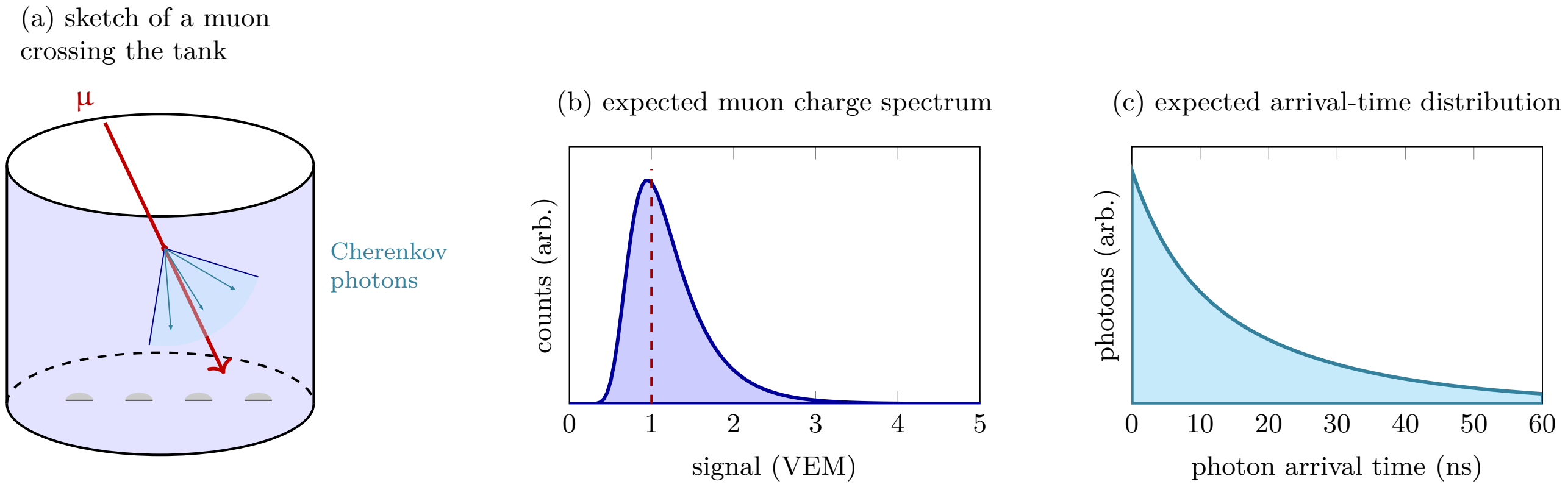

The treatment of optical photons deserves emphasis, because it is what distinguishes a WCD simulation from a generic particle-physics simulation and because it is computationally the most demanding part. Each optical photon is generated with a wavelength sampled from the Frank--Tamm spectrum and a direction on the Cherenkov cone, and is then tracked step by step until it is absorbed, escapes, or is detected, with the competing processes of bulk absorption, Rayleigh scattering, and boundary interaction evaluated at each step from the material properties supplied by the user. At each boundary, the photon may be reflected specularly or diffusely, refracted, or absorbed, according to a model of the surface. Geant4 implements the widely used UNIFIED surface model \cite{LevinMoisan1996}, which distinguishes specular-spike, specular-lobe, and Lambertian (diffuse) reflection; a Tyvek liner is described by a predominantly diffuse reflection and a polished surface by a specular one, and the fidelity of this surface model is as important as the bulk optical properties. The physics list chosen for the charged-particle transport must be appropriate to the energy range, combining the standard electromagnetic processes with a hadronic model suitable for the secondary interactions of shower particles in water. The fidelity of the whole simulation rests on the accuracy of the material optical properties supplied to it (the refractive index and absorption length of the water, the scattering length, and the reflectivity spectrum of the liner), which are among the most important inputs to validate against measurement, since an error in any of them propagates directly into the predicted photoelectron yield and timing \cite{WCDGeant4Characterization2025}. Figure~\ref{fig:geant4} sketches the signals expected from a muon crossing a tank: the Cherenkov cone, the muon charge spectrum, and the photon arrival-time distribution.

\subsection{Dedicated WCD simulation frameworks}
\label{subsec:frameworks}

Several experiment-level frameworks wrap Geant4 with the geometry, optics, and electronics models needed by a specific class of detector. WCSim, developed by the water-Cherenkov neutrino community, provides a configurable Geant4-based description of cylindrical ring-imaging detectors with PMT and multi-PMT readout, and is used in the design studies of Hyper-Kamiokande and of intermediate and near detectors \cite{WCSim}. The Offline framework of the Pierre Auger Observatory integrates a Geant4 module for the surface-detector tanks within a modular chain of event simulation and reconstruction \cite{Argiro2008Offline}, and the ARTI framework used by the LAGO collaboration couples air-shower generation, geomagnetic and atmospheric effects, and Geant4-based detector response in a single workflow for the distributed network \cite{ARTI2022}. The Super-Kamiokande simulation and analysis chain is described together with the detector \cite{SuperK2003}. The HAWC and SWGO collaborations follow the same pattern, driving a Geant4-based description of their tanks with air showers generated by CORSIKA \cite{HAWCCrab2017,SWGODoubleLayer2023,SWGOFinal2025}. Cross-checking independent frameworks against one another is a valuable means of exposing framework-specific artifacts.

\subsection{Air-shower simulation interfaces}
\label{subsec:corsika}

For ground-based cosmic-ray and gamma-ray detectors, the WCD simulation must be driven by a realistic description of the extensive air shower that delivers particles to the detector \cite{Engel2011EAS}. This is provided by dedicated air-shower codes, most prominently CORSIKA \cite{CORSIKA1998} and, in some Latin American collaborations, AIRES \cite{Sciutto1999AIRES}. These codes transport the cascade initiated by a primary cosmic ray or gamma ray through the atmosphere, following the hadronic and electromagnetic interactions that multiply the particle number down to ground level, and they output the type, energy, position, arrival time, and direction of every particle reaching the observation level. A significant source of systematic uncertainty enters here through the hadronic-interaction models \cite{Riehn2020SIBYLL,Pierog2015EPOS,Ostapchenko2011QGSJET}, which must extrapolate accelerator measurements to energies and kinematic regions beyond those directly measured; the choice of model affects the predicted muon content of showers in particular, a long-standing issue in cosmic-ray physics known as the muon puzzle \cite{Albrecht2022MuonPuzzle,Aab2021AugerMuon}. The ground-level particles are then injected into the detector simulation with appropriate sampling of the shower core position and arrival direction over the array. Because the number of particles in a high-energy shower is prohibitively large, the cascade output is typically generated with a thinning algorithm \cite{Kobal2001Thinning} and the thinned particles are regenerated, with the appropriate statistical weights, at the detector interface \cite{Billoir2008Thinning,PierreAuger2015NIM}. Because a single expensive air-shower simulation can be reused by placing its core at many random positions relative to the array, the interface between the air-shower and detector simulations (the coordinate transformations, the particle injection, and the resampling of showers to build adequate statistics without introducing artifacts) is itself a non-trivial part of the simulation chain and a common source of subtle errors \cite{PierreAuger2015NIM}.

\subsection{Computational cost and acceleration}
\label{subsec:fast_sim}

Full optical-photon tracking is computationally expensive, since a single energetic particle can produce many thousands of Cherenkov photons, each of which must be followed through absorption, scattering, and reflection until it is detected or lost \cite{Geant42003,Geant42016}; simulating the very large event samples required for array-level studies, which may involve millions of showers each sampled at many core positions, can be prohibitive if every photon is followed individually. Three strategies are used to reduce the cost.

The first is hardware acceleration: because optical photons are independent of one another, their propagation maps naturally onto graphics processors, and GPU-based ray-tracing of optical photons has been demonstrated as a drop-in accelerator of Geant4-based chains for large liquid and water detectors \cite{Opticks2023}. The second is parameterization: fast-simulation approaches replace the detailed optical transport with parameterized response functions or precomputed lookup tables that map an incident particle's type, energy, and entry geometry directly onto an expected signal distribution, the parameterization having been derived once from a limited set of full simulations \cite{Argiro2008Offline}. This can accelerate the simulation by orders of magnitude at the cost of some loss of fidelity, particularly in the tails of the distributions and for unusual geometries. The third, more recent, is the use of machine-learning surrogates, neural networks trained on full simulations to emulate the detector response at a fraction of the computational cost while capturing correlations that simple parameterizations miss \cite{Paganini2018CaloGAN,Carminati2017MLCalo,LAGOParticleClass2024}. In all cases the gain in speed is traded against fidelity, and the parameterization or surrogate must be validated against the full simulation across the whole relevant parameter range before it is trusted for physics.

\subsection{Validation against experimental data}
\label{subsec:validation}

A simulation is only as trustworthy as its agreement with data, and validation is therefore a continuous activity rather than a one-time check \cite{Allekotte2008NIMA,PierreAuger2015NIM}. WCD simulations are validated by comparing simulated and measured distributions of the key observables: the charge or VEM spectrum of atmospheric muons \cite{AugerCalib2006}, the photon arrival-time distribution \cite{Kaptanoglu2018R5912}, the lateral distribution of signals across the array \cite{PierreAuger2015NIM,HAWCCrab2017,LHAASOWCDA2021}, and the muon signal in double-layer detectors \cite{SWGODoubleLayer2023}. The atmospheric-muon spectrum is especially valuable for validation because it is always available, requires no external beam, and probes the same optical physics that governs the signals of interest \cite{AugerCalib2006,PierreAuger2015NIM}. The dominant systematic uncertainties typically arise from imperfect knowledge of the water optical properties (the absorption and scattering lengths and their time dependence \cite{PopeAndFry1997}) and of the photosensor response model, including the quantum efficiency, the collection efficiency, and the single-photoelectron charge distribution \cite{Kaptanoglu2018R5912,Grupen2008,Leo1994}; quantifying and propagating these uncertainties is an essential part of any simulation-based analysis \cite{PierreAuger2015NIM,SWGODoubleLayer2023}. The continual feedback between calibration measurement and simulation refinement, in which discrepancies between simulated and measured distributions drive improvements in the input models, is what allows a WCD to serve as a quantitative instrument whose systematic uncertainties are understood and controlled \cite{PierreAuger2015NIM,Allekotte2008NIMA,LAGO2026}.

The statement that calibration and simulation are constitutive can be made quantitative with a few illustrative sensitivities. These are not uncertainty budgets, which are specific to each experiment.

\textit{Water absorption:} Because the photoelectron yield scales with the water transmission, $T_{\mathrm{water}}\simeq\exp(-L_{\mathrm{eff}}/\Lambda)$, where $L_{\mathrm{eff}}$ is the mean photon path and $\Lambda$ the absorption length, the fractional sensitivity is $\mathrm{d}\ln N_{\mathrm{pe}}/\mathrm{d}\ln\Lambda=L_{\mathrm{eff}}/\Lambda$. For an assumed $L_{\mathrm{eff}}\approx\SI{3}{m}$ in a diffusely lined tank (illustrative; it depends on tank size and liner reflectivity) and $\Lambda=\SI{17}{m}$, the nominal value used in \cite{SWGODoubleLayer2023}, a \SI{20}{\percent} decrease of $\Lambda$ lowers the yield by about \SI{4}{\percent}. The absorption lengths in operating arrays span a much wider range (more than \SI{15}{m} at \SI{400}{nm} for LHAASO and \SIrange{5}{16}{m} at \SI{405}{nm} for HAWC, as quoted in \cite{SWGODoubleLayer2023}), and for $\Lambda=\SI{5}{m}$ the same \SI{20}{\percent} change gives about \SI{14}{\percent}. The photon arrival-time distributions are only weakly affected provided that $\Lambda$ remains above $\sim\SI{10}{m}$ \cite{SWGODoubleLayer2023}.

\textit{Liner reflectivity:} The reflectivity of Tyvek is quoted as \SI{92}{\percent} at \SI{450}{nm} \cite{Nozka2011,SWGODoubleLayer2023} and as of the order of \SI{95}{\percent} for the Auger tanks \cite{AugerPrototype2004}. A photon that undergoes $n$ reflections survives with probability $\rho^{n}$, so this small spread is amplified: for $n=5$ and $n=10$, \SI{92}{\percent} instead of \SI{95}{\percent} reduces the surviving fraction by about \SI{15}{\percent} and \SI{28}{\percent}, respectively (illustrative, since real photons have a distribution of reflection numbers). At low energies the effect of the wall material is larger still: an upper chamber with white walls and bases yields $2.9$ photoelectrons per \SI{20}{MeV} of gamma-ray energy, against $1.0$ for an entirely black chamber \cite{SWGODoubleLayer2023}.

\textit{Photosensor response and geometry:} Since $N_{\mathrm{pe}}$ is linear in $Q(\lambda)$ in Eq.~\eqref{eq:npe}, a relative error on the effective quantum efficiency propagates one-to-one; the simulations of \cite{SWGODoubleLayer2023} use, for instance, \SI{20}{\percent} and \SI{30}{\percent} for the two PMT models considered. Geometry details matter as well: protruding the base of the downward-facing PMT by $\approx\SI{10}{cm}$ into the upper chamber increases the mean light yield of the lower chamber by a factor of $1.6$ \cite{SWGODoubleLayer2023}.

\textit{Calibration:} In the Auger surface detector, the peak of the charge histogram, from which $Q_{\mathrm{VEM}}$ is obtained, is determined every minute with a precision of \SI{3}{\percent}, the on-line rate-based estimate of the pulse-height peak is precise to \SI{6}{\percent}, and its dependence on atmospheric pressure of about \SI{0.1}{\percent} per \si{g\,cm^{-2}} amounts to up to \SI{3}{\percent} over a year in the trigger level \cite{AugerCalib2006}. An independent determination of $Q_{\mathrm{VEM}}$ from decay electrons agrees with the histogram method to \SI{0.5}{\percent}, within its \SI{4}{\percent} uncertainty \cite{AugerCalib2006}.

\textit{Hadronic interaction models:} For ground-particle arrays, the dominant external uncertainty is the muon content predicted by the hadronic models, which affects the composition measurement and the muon-based gamma/hadron separation alike \cite{Albrecht2022MuonPuzzle,Aab2021AugerMuon}; no experiment-independent number can be given.

\section{Applications Across Disciplines}
\label{sec:applications}

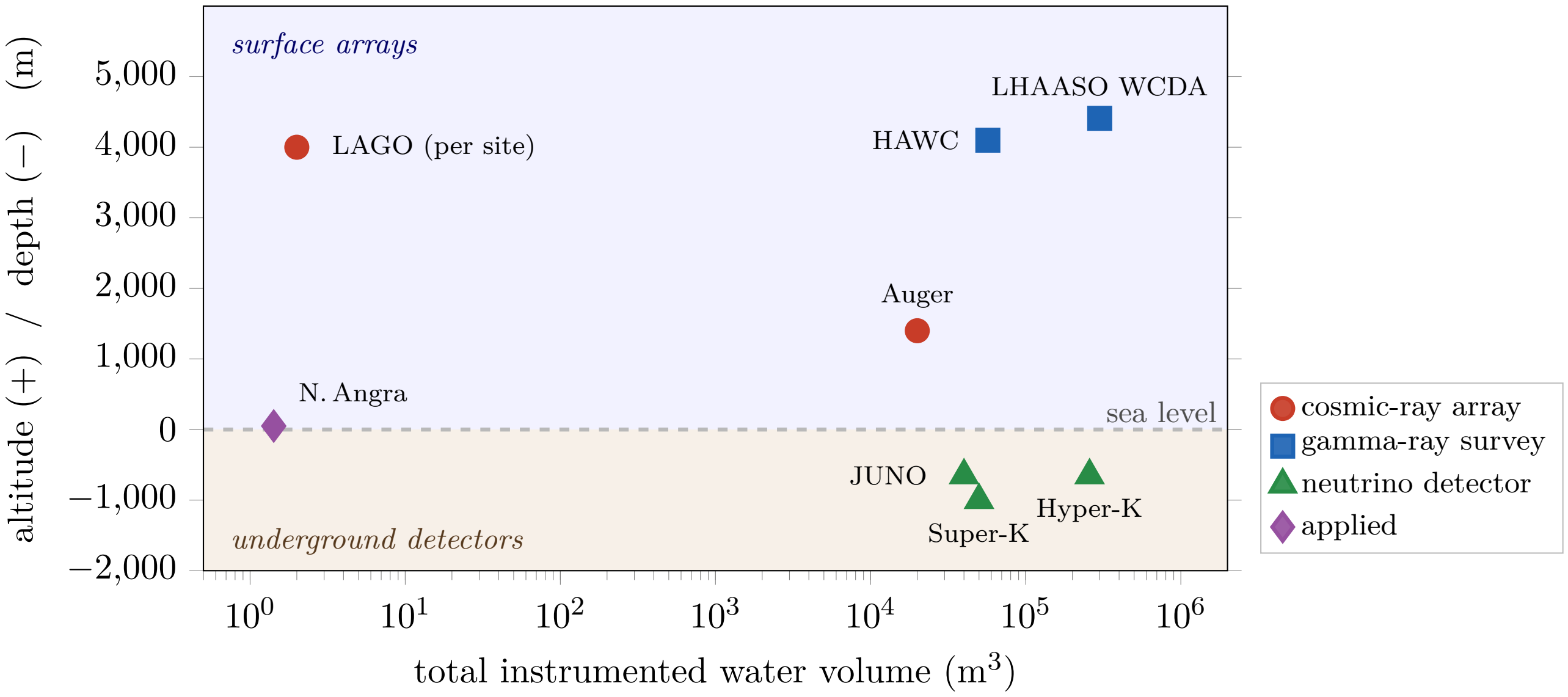
\begin{figure}[htbp]
\centering
\resizebox{\linewidth}{!}{%
\begin{tikzpicture}
\begin{axis}[
  width=12.5cm,height=7.6cm,
  xlabel={total instrumented water volume (m$^3$)},
  ylabel={altitude ($+$) \ / \ depth ($-$)\quad (m)},
  xmode=log,xmin=0.5,xmax=2e6,ymin=-2000,ymax=6000,
  ytick={-2000,-1000,0,1000,2000,3000,4000,5000},
  tick align=outside,
  xtick pos=bottom,
  axis on top=true,
  clip=false,
  every axis plot/.append style={very thick},
  legend style={font=\footnotesize,at={(1.18,0.03)},anchor=south,
     draw=gray!50,fill=white,fill opacity=0.92,text opacity=1,row sep=1pt},
  legend cell align=left,
]
\addplot[draw=none,fill=blue!5,forget plot] coordinates
  {(0.5,0)(2e6,0)(2e6,6000)(0.5,6000)}\closedcycle;
\addplot[draw=none,fill=brown!12,forget plot] coordinates
  {(0.5,-2000)(2e6,-2000)(2e6,0)(0.5,0)}\closedcycle;
\addplot[gray!55,dashed,forget plot] coordinates {(0.5,0)(2e6,0)};
\node[anchor=north west,font=\footnotesize\itshape,blue!40!black] at (axis cs:0.62,5800){surface arrays};
\node[anchor=south west,font=\footnotesize\itshape,brown!45!black] at (axis cs:0.62,-1950){underground detectors};
\node[anchor=south east,font=\footnotesize,gray!60!black,inner sep=2pt] at (axis cs:1.9e6,0){sea level};

\addplot[only marks,mark=*,crCol,mark size=3.2pt]
  coordinates {(2.0e4,1400) (2,4000)};
\addlegendentry{cosmic-ray array}
\addplot[only marks,mark=square*,grCol,mark size=3.2pt]
  coordinates {(5.7e4,4100) (3.0e5,4410)};
\addlegendentry{gamma-ray survey}
\addplot[only marks,mark=triangle*,nuCol,mark size=4.2pt]
  coordinates {(5.0e4,-1000) (2.58e5,-650) (4.0e4,-650)};
\addlegendentry{neutrino detector}
\addplot[only marks,mark=diamond*,apCol,mark size=4.2pt]
  coordinates {(1.42,50)};
\addlegendentry{applied}

\node[anchor=south,font=\scriptsize]      at (axis cs:2.0e4,1400+150){Auger};
\node[anchor=west, font=\scriptsize]      at (axis cs:2.8,4000){LAGO (per site)};
\node[anchor=east, font=\scriptsize]      at (axis cs:4.5e4,4100){HAWC};
\node[anchor=south,font=\scriptsize]      at (axis cs:3.0e5,4410+150){LHAASO WCDA};
\node[anchor=north,font=\scriptsize]      at (axis cs:5.0e4,-1000-150){Super-K};
\node[anchor=north,font=\scriptsize]      at (axis cs:2.58e5,-650-150){Hyper-K};
\node[anchor=east, font=\scriptsize]      at (axis cs:2.8e4,-650){JUNO};
\node[anchor=south west,font=\scriptsize] at (axis cs:1.7,150){N.\,Angra};
\end{axis}
\end{tikzpicture}%
}
\caption{Comparative landscape of water Cherenkov detector experiments across application domains, on a plane of total instrumented water volume versus deployment altitude (positive) or underground depth (negative; approximate rock overburden). Marker shape and color indicate the application domain, and the shaded bands separate surface instruments from underground detectors. Volumes are totals over the whole instrument (Auger: 1660 tanks of 12\,m$^3$; HAWC: 300 tanks of about 190\,m$^3$; LHAASO WCDA: estimated from its $78\,000$\,m$^2$ area and an assumed depth of about 4\,m; Super-K, Hyper-K, and JUNO: nominal water masses), except for LAGO, which is a network of independent sites and is plotted per site. SWGO is omitted because its final configuration has not yet been fixed. Parameters from Table~\ref{tab:experiments}.}
\label{fig:landscape}
\end{figure}

The preceding sections have treated the WCD as a single class of instrument defined by a common detection physics. This section surveys the principal domains in which that instrument is applied, showing how the same underlying technology is adapted to very different scientific goals. The scientific results themselves are described only briefly; the focus remains on how the detector is configured for each purpose. Figure~\ref{fig:landscape} places the representative experiments discussed below on a common plane of instrumented water volume versus deployment altitude or depth, and their principal parameters are collected in Table~\ref{tab:experiments}.

\subsection{Cosmic-ray physics}
\label{subsec:cosmic_rays}

The study of ultra-high-energy cosmic rays is the domain in which the distributed WCD array reaches its fullest expression. The Pierre Auger Observatory combines a surface array of about 1660 water Cherenkov stations, spread over \SI{3000}{km^2}, with fluorescence telescopes that view the same showers from the side on clear moonless nights, forming a hybrid detector in which the two techniques cross-calibrate one another \cite{PierreAuger2015NIM}. The surface array reconstructs the energy and arrival direction of cosmic rays from the pattern and timing of station signals (the lateral distribution of the signal fixes the energy, and the relative arrival times of the shower front across the array fix the direction), and underpins measurements such as the energy spectrum above $10^{18}$\,eV \cite{AugerSpectrum2020}. The muon content of the showers, to which the deep water tanks are particularly sensitive, carries information on the mass of the primary. Determining that mass composition is one of the central and most difficult goals of the field, because it bears directly on the origin of the highest-energy particles in nature and because it depends on the uncertain hadronic-interaction models discussed in Section~\ref{subsec:corsika} \cite{Albrecht2022MuonPuzzle,Aab2021AugerMuon}. The AugerPrime upgrade addresses this by adding a scintillator surface detector and a radio antenna above each existing tank, together with a small PMT that extends the dynamic range of the tank readout, so that the complementary responses of the water Cherenkov and scintillator detectors, the former more sensitive to muons and the latter to the electromagnetic component, allow the two shower components to be disentangled event by event, sharpening the mass-composition measurement \cite{AugerPrime2016,AugerPrimeSSD2025,AugerPrimeStatus2025}. Machine-learning reconstruction applied to the WCD signals themselves has also been shown to access the shower maximum \cite{AugerDeepXmax2021}. On a smaller scale, the LAGO network deploys water Cherenkov detectors across a wide range of altitudes and geomagnetic latitudes to study transient astrophysical phenomena, the influence of the atmosphere on secondary-particle production, and space-weather effects such as Forbush decreases, in which the cosmic-ray flux dips following solar activity, while also serving as a distributed platform for training and outreach across its member institutions \cite{LAGO2017,LAGO2026,LAGOParticleClass2024}.

\subsection{Ground-based gamma-ray astronomy}
\label{subsec:gamma_ray}

In gamma-ray astronomy, the WCD array offers a wide field of view and a near-continuous duty cycle that complement the sharp angular resolution but limited exposure of imaging atmospheric Cherenkov telescopes \cite{Hinton2009TeVA}. Where an imaging telescope observes a small patch of sky for the fraction of the time that it is dark and clear, a water Cherenkov array views the entire overhead sky continuously, day and night, which makes it uniquely suited to surveying large areas, monitoring variable sources, and catching unpredictable transients. The technique was pioneered by Milagro \cite{Milagro2000}. HAWC surveys the northern sky at energies from a few hundred GeV to beyond \SI{100}{TeV}, using its array of large water tanks to sample air showers continuously and reconstructing each shower's direction and energy from the timing and charge across the array \cite{HAWC2013,HAWCCrab2017}; it has reported multiple Galactic sources with emission above \SI{56}{TeV} \cite{HAWC56TeV2020}. LHAASO combines a water Cherenkov detector array, whose WCDA covers the sub-TeV to tens-of-TeV range with a very large instrumented water surface \cite{LHAASOWCDA2021}, with a kilometer-square array of scintillator and muon detectors (KM2A), whose muon detectors provide the background rejection at the highest energies; it is the KM2A that has detected gamma rays at PeV energies from Galactic sources capable of accelerating particles to those energies, the so-called PeVatrons \cite{LHAASOKM2A2021,LHAASO2021Nature}. SWGO will bring a wide-field water Cherenkov survey instrument to the southern hemisphere for the first time, siting a double-layer WCD array at \SI{4770}{m} in the Atacama to view the Galactic center, which passes near the zenith at southern latitudes, and the southern sky, in complementarity with the imaging telescopes of the Cherenkov Telescope Array Observatory \cite{SWGO2019,SWGODoubleLayer2023,SWGOFinal2025}. Across these instruments, the essential detector-physics theme is the discrimination of the rare gamma-ray-induced showers from the overwhelming cosmic-ray background, which outnumbers them by orders of magnitude and which is achieved through the muon-tagging and shower-sampling capabilities of the WCD discussed in Sections~\ref{subsec:particle_id} and~\ref{subsec:muon_tagging}; the effectiveness of this discrimination, more than any other single factor, sets the sensitivity of the instrument.

\subsection{Neutrino physics}
\label{subsec:neutrinos}

The neutrino-physics application exploits the ring-imaging capability of large, transparent water volumes described in Section~\ref{subsec:rich}. The Kamiokande-II and IMB detectors recorded the neutrino burst of SN1987A \cite{Hirata1987,Bionta1987}, and Super-Kamiokande has, over decades, measured atmospheric and solar neutrino oscillations (the atmospheric measurement providing the first compelling evidence that neutrinos have mass \cite{SuperK1998Osc}), searched for proton decay, and stood ready to detect the burst of neutrinos from a galactic supernova, all through the reconstruction of Cherenkov rings from the charged leptons produced in neutrino interactions \cite{SuperK2003}. The muon/electron ring-sharpness discrimination is what allows the experiment to distinguish muon-neutrino from electron-neutrino interactions and hence to measure the oscillation between flavors. The heavy-water Cherenkov detector SNO extended the approach to the flavor-sensitive detection of solar neutrinos \cite{SNO2000}. Super-Kamiokande's loading with gadolinium (SK-Gd) adds efficient neutron tagging (Section~\ref{subsec:doping}) \cite{SKGd2022}. Hyper-Kamiokande will extend these measurements with a far larger target mass and improved photosensors, with the measurement of leptonic charge-parity violation, a possible ingredient in explaining the matter--antimatter asymmetry of the universe, among its central goals \cite{HyperK2018}. JUNO, though a liquid-scintillator experiment at its core, relies on a \SI{40}{kton} water Cherenkov veto to reject the backgrounds induced by cosmic muons, illustrating the role of the WCD as an enabling subsystem even in experiments built around a different primary target \cite{JUNOWCD2026}. Cost-driven concepts such as CHIPS, which places detector modules in a flooded mine pit, aim to bring large-volume water Cherenkov neutrino detection within reach of more modest budgets \cite{CHIPS2015}. At the highest energies, the same principle is applied at cubic-kilometer scale in natural media, in the deep-sea and lake neutrino telescopes KM3NeT and Baikal-GVD and in the Antarctic ice of IceCube \cite{KM3NeT2016,BaikalGVD2023,IceCube2017Instr}, where the photosensors are deployed on sparse strings in the medium instead of lining a vessel.

\subsection{Applied and emerging uses}
\label{subsec:applied}

Beyond fundamental physics, water Cherenkov detection is finding applied roles that exploit the same detection principle in new contexts. The Neutrino Angra experiment, sited at the Angra dos Reis nuclear power plant in Brazil, uses a compact \SI{1.42}{m^3} water Cherenkov target doped with \SI{0.3}{\percent} gadolinium, placed about \SI{30}{m} from the core of the Angra II reactor, to explore the non-intrusive monitoring of reactor power through the detection of the antineutrinos emitted by the reactor core. Its main challenge is the cosmic-ray background at sea level, and simulations indicate that the reactor-on and reactor-off states could be distinguished after a minimum of about ten days of data taking \cite{NeutrinoAngra2015}. The principle is the following: because the antineutrino flux tracks the fission rate, and because antineutrinos cannot be shielded, such a detector could in principle verify the operating state of a reactor from outside the containment, a capability of interest for safeguards and non-proliferation \cite{NeutrinoAngra2015}. The same motivation drives gadolinium-doped water concepts for reactor monitoring \cite{SweanyGd2011,WATCHMAN2015}. The same Cherenkov principle, with solid rather than water radiators, underlies compact silicon-photomultiplier-based instruments that have been proposed and characterized for CubeSat missions monitoring energetic protons in low Earth and geostationary orbit. The intrinsic energy threshold of the Cherenkov mechanism, which responds only to particles above a velocity threshold, allows such instruments to flag the high-energy proton enhancements of solar energetic-particle events that threaten spacecraft electronics and aircraft crews \cite{ONeill2025HEPI}. The same physics of Cherenkov emission in water and tissue also underlies imaging techniques in radiation therapy, where the faint Cherenkov light produced by a therapeutic beam is imaged to visualize the beam and verify the delivered dose \cite{Jarvis2014Cherenkov,Glaser2014Cherenkov}, a distinct regime that nonetheless shares the underlying radiation physics reviewed here. Within water Cherenkov detection proper, LAGO-type tanks are also used for muon radiography and for neutron-based soil-moisture sensing \cite{LAGO2026,BetancourtNaCl2025}. These emerging applications suggest that the reach of Cherenkov detection continues to broaden beyond its origins in particle and astroparticle physics, carried by the same combination of low cost, scalability, and well-understood response that made water Cherenkov detectors successful there.

\subsection{Chemical doping for enhanced capabilities}
\label{subsec:doping}

\begin{figure}[htbp]
\centering
\resizebox{\linewidth}{!}{%
\begin{tikzpicture}[>=Latex,font=\footnotesize]
\draw[thick,rounded corners=4pt,fill=blue!6] (-0.5,-1.1) rectangle (13.5,3.4);
\node[font=\scriptsize,anchor=north west,text=gray!50!black] at (-0.4,3.3) {water $+$ Gd salt};
\draw[decorate,decoration={snake,amplitude=1pt,segment length=6pt},thick,purple!70!black,->] (-0.3,1.5) -- (1.8,1.5);
\node[purple!70!black,anchor=south] at (0.7,1.6) {$\bar\nu_e$};
\fill (2.0,1.5) circle (0.07);
\node[anchor=north,font=\scriptsize] at (2.0,1.35) {p};
\draw[red!70!black,very thick,->] (2.0,1.5) -- (3.0,2.5);
\node[red!70!black,anchor=south east] at (2.5,2.2) {$e^{+}$};
\fill[cyan!35,opacity=0.55] (2.0,1.5)--(3.1,2.9)--(3.5,2.2)--cycle;
\node[cyan!55!black,font=\scriptsize,align=left,anchor=west] at (3.7,2.7) {prompt\\ Cherenkov light};
\draw[thick,gray!60!black,->,decorate,decoration={random steps,segment length=5pt,amplitude=2pt}] (2.0,1.5) -- (7.5,0.7);
\node[gray!50!black,font=\scriptsize,anchor=north] at (4.5,0.85) {$n$ thermalizes};
\fill[cyan!35,opacity=0.5] (8.0,0.7) circle (1.0);
\foreach \a in {20,55,95,140,200}{\draw[orange!70!black,thick,->,decorate,decoration={snake,amplitude=0.8pt,segment length=5pt}] (8.0,0.7) -- ++(\a:0.9);}
\node[star,star points=8,star point ratio=0.5,draw=orange!70!black,fill=orange!25,minimum size=0.55cm] at (8.0,0.7) {};
\node[font=\scriptsize,anchor=north] at (8.0,-0.4) {capture on Gd};
\node[cyan!55!black,font=\scriptsize,align=left,anchor=west] at (9.4,1.8) {delayed light from\\ $\sim$8\,MeV $\gamma$ cascade};
\def\yt{-4.2}
\draw[thick,-{Latex}] (-0.3,\yt) -- (12.9,\yt);
\node[anchor=west] at (12.95,\yt) {$t$};
\draw[very thick,cyan!55!black] (2.0,\yt) -- (2.0,\yt+1.0);
\draw[very thick,cyan!55!black] (8.0,\yt) -- (8.0,\yt+0.7);
\node[font=\scriptsize,anchor=north] at (2.0,\yt-0.05) {prompt};
\node[font=\scriptsize,anchor=north] at (8.0,\yt-0.05) {delayed};
\draw[<->,thick] (2.0,\yt+1.3) -- (8.0,\yt+1.3) node[midway,above,font=\scriptsize,align=center] {$\Delta t\approx\SI{115}{\micro\second}$ (delayed coincidence)\\ e.g.\ \SI{111}{ppm} elemental Gd (first SK-Gd loading)};
\end{tikzpicture}%
}
\caption{Neutron tagging by gadolinium loading (schematic). An electron antineutrino interacts with a proton by inverse beta decay, producing a positron, which radiates prompt Cherenkov light, and a neutron. The neutron thermalizes and is captured on a gadolinium nucleus, which de-excites through a gamma cascade of about 8\,MeV total energy, producing a delayed burst of Cherenkov light. The delayed coincidence between the two signals tags the event; the neutron capture time depends on the Gd concentration (here, $115\pm1\,\upmu$s at $111\pm2$\,ppm of elemental Gd, as measured in the first SK-Gd loading) \cite{BeacomVagins2004,SKGd2022}.}
\label{fig:gd}
\end{figure}
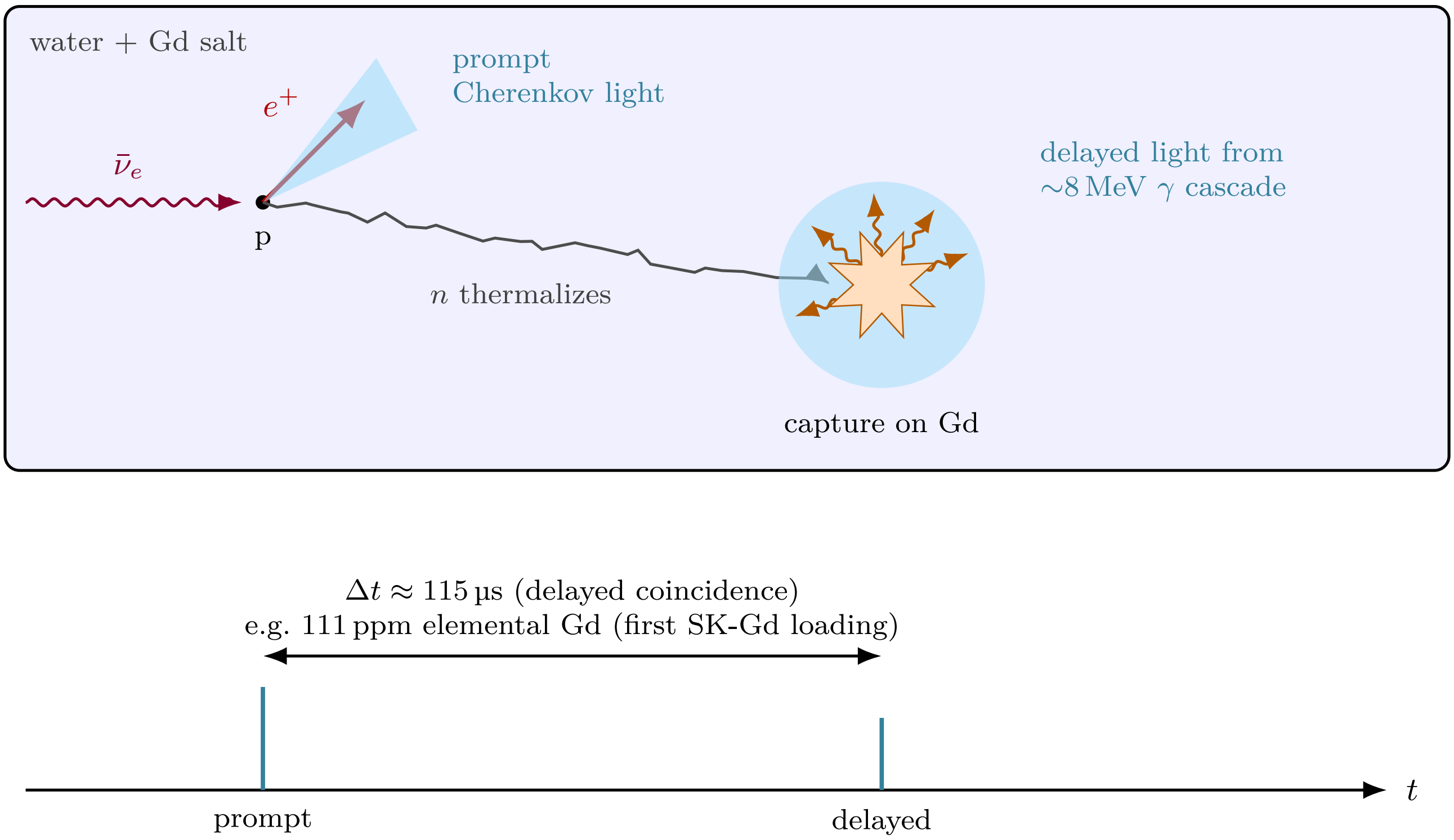

A recurring theme across applications is the chemical modification of the water to extend its detection capabilities, particularly for neutrons. A neutron is uncharged and produces no Cherenkov light directly, but in pure water it can be tagged indirectly through capture on hydrogen, which releases a single \SI{2.2}{MeV} gamma ray whose Compton electrons give a faint signal close to the detection threshold; neutron tagging in pure water has been demonstrated by Super-Kamiokande \cite{Zhang2015SKNeutronTagging}, but with limited efficiency. Doping the water raises the tagging efficiency considerably. Dissolving a gadolinium salt in the water, as proposed in \cite{BeacomVagins2004} and implemented in SK-Gd \cite{SKGd2022}, exploits the very large thermal-neutron-capture cross-section of gadolinium, among the largest of any stable nucleus, and the energetic gamma cascade of about \SI{8}{MeV} total energy that follows capture, which produces a detectable burst of Cherenkov light from the resulting electrons (Fig.~\ref{fig:gd}). The delayed coincidence between the prompt signal of a positron and this later neutron-capture signal tags inverse-beta-decay events with high efficiency, sharpening the identification of electron antineutrinos and improving sensitivity to the diffuse supernova neutrino background \cite{BeacomVagins2004,SKGd2022,SweanyGd2011}.
Doping with sodium chloride offers an alternative neutron-tagging route through capture on chlorine, which emits a gamma cascade of about \SI{8.6}{MeV}, at the price of a much smaller capture cross-section than gadolinium. In light water, salt mass fractions of several percent are needed for efficient tagging \cite{BetancourtNaCl2025,Sidelnik2020Neutron}, which is practical for small tanks, such as those of LAGO \cite{LAGO2026}, but not for kiloton-scale volumes. Large-scale salt loading in a different medium does not extrapolate to this regime: the salt phase of SNO used $\approx\SI{2}{t}$ of NaCl in \SI{1000}{t} of heavy water, a mass fraction of only $\approx0.2\%$ \cite{SNO2000}. In every case, the benefit of the added capability must be balanced against the impact of the dopant on water transparency and on the complexity of the purification system, which must now maintain a uniform dopant concentration while continuing to remove other impurities, a trade-off that is itself an active area of detector development and one where the experience gained by SK-Gd is guiding the design of future detectors.

\begin{table}[htbp]
\centering
\caption{Representative water Cherenkov detector experiments, their principal parameters, and the performance metrics reported in the cited detector or performance papers. The metrics are not directly comparable across rows, since they refer to different quantities, energies and selection cuts: Super-Kamiokande values are for electrons of \SIrange{4.9}{16.1}{MeV} (SK-I); LHAASO values are for WCDA-1 only; HAWC $\psi_{68}$ is the 68\% containment angle in the nine size bins of the Crab analysis; Hyper-Kamiokande values are design values, and SWGO and Neutrino Angra values come from simulations. u.g.: underground; n.q.: not quoted in the cited source.}
\label{tab:experiments}
\footnotesize
\begin{tabular}{p{2.3cm}p{2.8cm}p{2.6cm}p{1.9cm}p{4.6cm}}
\toprule
Experiment (domain) & Water vol./area & Photosensors & Site / depth & Performance metric and reference \\
\midrule
Pierre Auger SD (cosmic rays) & \SI{12}{m^3}/tank; 1660 tanks, $\sim$\SI{3000}{km^2}, \SI{1.5}{km} spacing & 3$\times$9$^{\prime\prime}$ PMT (+ small PMT) & Argentina, $\sim$\SI{1400}{m} a.s.l. & Angular resolution $<1.6^{\circ}$ (more than 3 stations) and $<0.9^{\circ}$ (more than 6 stations); energy resolution $(16\pm1)\%$ at the lowest and $(12\pm1)\%$ at the highest energies \cite{PierreAuger2015NIM}; $Q_{\mathrm{VEM}}$ peak to \SI{3}{\percent} \cite{AugerCalib2006} \\
LAGO (cosmic rays) & variable & typically 1$\times$(8--9)$^{\prime\prime}$ PMT & multi-site, sea level to \SI{4300}{m} a.s.l. & n.q.; calibration with Michel electrons, complementary to the VEM scheme and stable across sites \cite{LAGO2026} \\
HAWC (gamma rays) & $\sim$\SI{190}{m^3}/tank (\SI{4.5}{m} of water) $\times$300 (294 instrumented), \SI{22000}{m^2} & 3$\times$8$^{\prime\prime}$ + 1$\times$10$^{\prime\prime}$ & Mexico, \SI{4100}{m} & $\psi_{68}$ from $1.03^{\circ}$ (smallest events) to $0.17^{\circ}$ (largest events); sensitive up to $\sim$\SI{100}{TeV} \cite{HAWCCrab2017} \\
LHAASO WCDA (gamma rays) & \SI{78000}{m^2} (3120 cells of \SI{5}{m}$\times$\SI{5}{m}); \SI{4}{m} of water above the PMTs & 8$^{\prime\prime}$ + 1.5$^{\prime\prime}$ (WCDA-1); 20$^{\prime\prime}$ (WCDA-2, -3) & China, \SI{4410}{m} & WCDA-1: sensitivity 65\,mCU per year; \SI{97.7}{\percent} (\SI{99.8}{\percent}) cosmic-ray rejection at $\sim$\SI{1}{TeV} ($\sim$\SI{6}{TeV}) with $\sim$\SI{50}{\percent} photon acceptance; angular resolution $\approx0.45^{\circ}$ at \SI{1}{TeV} and $<0.2^{\circ}$ above \SI{6}{TeV}; energy resolution \SI{33}{\percent} at $\sim$\SI{6}{TeV} \cite{LHAASOWCDA2021} \\
SWGO (gamma rays) & double-layer tanks (\SI{5.2}{m} pathfinder) & PMT, mPMT & Chile, \SI{4770}{m} & Simulation, idealized: background rejection $\sim10^{3}$ at a few TeV; angular resolution of several arcmin at \SI{10}{TeV} \cite{SWGODoubleLayer2023} \\
Super-Kamiokande (neutrinos) & \SI{50}{kton} (\SI{32}{kton} inner detector) & 11\,146 $\times$ 20$^{\prime\prime}$ (SK-I) & Japan, \SI{1000}{m} u.g. & Electrons of \SIrange{4.9}{16.1}{MeV}: energy resolution from \SI{20.9}{\percent} to \SI{12.6}{\percent}, angular resolution from $36.7^{\circ}$ to $20.6^{\circ}$, vertex resolution from \SI{182}{cm} to \SI{50}{cm} \cite{SuperK2003} \\
Hyper-Kamiokande (neutrinos) & \SI{258}{kton} (\SI{187}{kton} fiducial) & 20\,000 $\times$ 20$^{\prime\prime}$ + 808 mPMT & Japan, \SI{650}{m} u.g. & Design: inner-detector PMT single-photon detection efficiency \SI{24}{\percent} (\SI{12}{\percent} in Super-K) and timing resolution \SI{1}{ns} (\SIrange{2}{3}{ns}); CP-violation discovery coverage \SI{76}{\percent} at $3\sigma$ \cite{HyperK2018}; water-absorption calibration to $\sim\SI{1}{\percent}$ with 808 mPMTs \cite{HyperKmPMT2025} \\
JUNO WCD (veto) & \SI{40}{kton} & 2404 $\times$ 20$^{\prime\prime}$ MCP-PMT & China, $\sim$\SI{650}{m} u.g. & Muon-tagging efficiency $>\SI{99}{\percent}$; fast-neutron background $\sim$\SI{0.1}{\per\day}; attenuation length $\approx$\SI{60}{m}, $\approx$\SI{75}{m} after nitrogen sealing; mean PDE \SI{30.1}{\percent} \cite{JUNOWCD2026} \\
Neutrino Angra (applied) & \SI{1.42}{m^3} Gd-doped target (\SI{0.3}{\percent} Gd) plus water shielding & 32 (target) + 8 (veto) + 4 per shield, 8$^{\prime\prime}$ R5912 & Brazil, sea level, $\sim$\SI{30}{m} from the core & Simulation: $\sim5\times10^{3}$ antineutrino interactions per day; selection efficiency \SI{61}{\percent} (S1) and \SI{43}{\percent} (S2); $S/\sqrt{BG}=6.1\pm0.2$ and $7.4\pm0.5$ in \SI{24}{h}; detection at \SI{95}{\percent} C.L.\ after $\geq10$ days \cite{NeutrinoAngra2015} \\
\bottomrule
\end{tabular}
\end{table}

\section{Current Challenges and Future Directions}
\label{sec:challenges}

Water Cherenkov detection is a mature technology, but it is far from static. The demands of next-generation experiments (larger arrays, better background rejection, lower cost per unit) continue to drive innovation across every subsystem discussed in this review. Section~\ref{subsec:synthesis} first compares the principal design choices and maps science goals onto detector configurations (Tables~\ref{tab:tradeoffs} and~\ref{tab:goalmap}); the open challenges collected in Table~\ref{tab:challenges} are discussed in the remaining subsections.

\subsection{Critical synthesis: design choices and trade-offs}
\label{subsec:synthesis}

The preceding sections describe the building blocks of a WCD one by one. This subsection compares them: for each major design choice it states the regime in which the choice is preferable and what limits it (Table~\ref{tab:tradeoffs}), and it then maps representative science goals onto the detector configuration they require (Table~\ref{tab:goalmap}).

\textit{Single- versus double-layer tanks:} The single-layer tank is the cheapest and most robust unit, and its gamma/hadron information comes only from the signal pattern across the array and from the topology of the hits far from the core \cite{Milagro2000}; compact single-layer units with machine-learning muon identification have been proposed as an alternative \cite{Conceicao2021}. The double-layer tank provides a per-tank muon tag at the price of a second chamber, a bladder and a second PMT, and its performance depends critically on the depth of the upper chamber. In the simulations of \cite{SWGODoubleLayer2023}, a \SI{1}{GeV} gamma ray still yields $\approx38$ photoelectrons in the lower chamber for a \SI{2.5}{m} upper chamber, against $\approx40$ from a \SI{2}{GeV} muon, and an upper depth of at least \SI{2.5}{m} is required for efficient gamma/hadron separation. With this geometry, a background rejection of $\sim10^{3}$ at a few TeV is obtained, a factor of at least $\sim30$ better than the quoted HAWC and LHAASO values \cite{SWGODoubleLayer2023}. These results are idealized (vertical showers at the array center, no uncorrelated noise hits), and for inclined showers the signal-to-noise ratio decreases because secondaries can penetrate through the sides of the tanks \cite{SWGODoubleLayer2023}. The factor of $\sim30$ should therefore be read as an upper bound until full-array simulations with realistic noise, inclined showers and edge effects are available.

\textit{Tanks versus ponds:} Tanks are modular, can be flat-packed and transported to remote sites, and do not depend on a large water supply or on civil works, which is why they are used in sparse arrays. Ponds offer a higher active-area fraction and a lower cost per unit area for dense arrays \cite{LHAASOWCDA2021}, but they require optical isolation of the cells, control of convection and of biological growth over a large surface, and the infrastructure to circulate and purify a very large water volume. The choice is therefore set by array density, site access and water availability rather than by detection physics.

\textit{PMT, multi-PMT module or SiPM:} Large dynode PMTs are the mature solution for large volumes, with a wide dynamic range, a peak quantum efficiency of \SIrange{20}{30}{\percent} and a transit-time spread of \SIrange{2.6}{7}{ns} (Table~\ref{tab:photosensors}). Multi-PMT modules are preferable when directional sensitivity and granularity are needed, at the price of many more channels to calibrate \cite{HyperKmPMT2025}. SiPMs reach a peak photon-detection efficiency of \SIrange{40}{60}{\percent} \cite{FBK_SiPM2019}, which for a given photon yield could reduce the required photosensitive area by up to about a factor of two, but this has to be weighed against their dark-count rate, limited dynamic range and the need for cooling \cite{SiPM_RICH2026}. A quantified cost comparison for SiPM arrays of the area required in a large water volume is not available in the works cited here, and we therefore do not quote one; for compact, modular or space-borne instruments SiPMs are preferable, whereas for large volumes the case remains open.

\textit{Pure versus doped water:} In pure water, neutrons can be tagged only through capture on hydrogen, with limited efficiency \cite{Zhang2015SKNeutronTagging}. Gadolinium loading gives efficient tagging through the $\sim\SI{8}{MeV}$ capture cascade \cite{BeacomVagins2004,SKGd2022}, but requires a purification system that is transparent to the dopant and a check of the effect on water transparency. Sodium chloride has a much smaller capture cross-section and requires salt mass fractions of several percent, which restricts it to small tanks \cite{BetancourtNaCl2025,Sidelnik2020Neutron}.

\begin{table}[htbp]
\centering
\caption{Design choices compared: regime in which each is preferable, main advantage and main limitation. Qualitative entries are drawn from the cited sources; numerical entries are quoted from them.}
\label{tab:tradeoffs}
\footnotesize
\begin{tabular}{p{2.5cm}p{4.0cm}p{4.3cm}p{4.3cm}}
\toprule
Choice & Preferable when & Main advantage & Main limitation \\
\midrule
Single-layer tank & Large, sparse arrays where cost and robustness dominate (UHECR, wide-field surveys) & Lowest cost and complexity per unit; autonomous operation \cite{PierreAuger2015NIM,HAWC2013} & No per-tank muon tag; gamma/hadron separation relies on array-level patterns \cite{Milagro2000} \\
Double-layer tank & Gamma/hadron separation at TeV energies drives the sensitivity (SWGO) & Per-tank muon tag; $\sim10^{3}$ rejection at a few TeV in idealized simulation \cite{SWGODoubleLayer2023} & Second chamber, bladder and PMT; electromagnetic punch-through (mistag); upper chamber $\gtrsim\SI{2.5}{m}$ deep \\
Segmented pond & Very large instrumented area at one site with water and civil-works access & High active-area fraction; lower cost per unit area \cite{LHAASOWCDA2021} & Optical isolation of cells; convection and biological growth over a large surface \\
Underground cavern & Low-energy neutrino physics, proton decay, supernova bursts & Ring imaging; low radioactive background \cite{SuperK2003,HyperK2018} & Cost grows with volume and photocathode coverage; civil engineering \\
Large dynode PMT & Large volumes; wide dynamic range & Mature technology; \SIrange{20}{30}{\percent} peak QE & TTS \SIrange{2.6}{7}{ns}; cost per area (Table~\ref{tab:photosensors}) \\
Multi-PMT module & Directional sensitivity and granularity needed & Directionality; redundancy \cite{HyperKmPMT2025} & Many channels to read out and calibrate \\
SiPM & Compact, modular or space-borne instruments & PDE \SIrange{40}{60}{\percent}; sub-ns single-photon timing \cite{FBK_SiPM2019} & Dark counts; limited dynamic range; large-area cost not established \cite{SiPM_RICH2026} \\
Pure water & Neutron tagging not required, or cost-limited & No dopant handling & Neutron tagging only through hydrogen capture, limited efficiency \cite{Zhang2015SKNeutronTagging} \\
Gd-doped water & Antineutrino spectroscopy; diffuse supernova background; reactor monitoring & Efficient neutron tagging \cite{BeacomVagins2004,SKGd2022} & Dopant-transparent purification loop; effect on transparency \\
NaCl-doped water & Small tanks & Simple and inexpensive & Small capture cross-section; several percent salt \cite{BetancourtNaCl2025,Sidelnik2020Neutron} \\
\bottomrule
\end{tabular}
\end{table}

\begin{table}[htbp]
\centering
\caption{Science goal, required detector configuration, dominant limitation and key performance metric.}
\label{tab:goalmap}
\footnotesize
\begin{tabular}{p{2.9cm}p{4.2cm}p{4.2cm}p{3.8cm}}
\toprule
Science goal & Required configuration & Dominant limitation & Key metric \\
\midrule
UHECR spectrum and composition & Large sparse single-layer array, plus scintillator and radio detectors (AugerPrime) \cite{AugerPrime2016} & Hadronic-model dependence of the muon content (muon puzzle) \cite{Albrecht2022MuonPuzzle,Aab2021AugerMuon}; calibration stability & Signal at $r_{\mathrm{opt}}$ in VEM; muon-number resolution; $X_{\max}$ \\
Northern TeV--PeV gamma-ray survey & Dense single-layer array or pond at high altitude \cite{HAWC2013,LHAASOWCDA2021} & Cosmic-ray background; stability of water and photosensors & Background rejection; angular resolution; effective area \\
Southern wide-field survey & Double-layer array, high fill factor, \SI{4770}{m} \cite{SWGODoubleLayer2023,SWGOFinal2025} & Punch-through mistag; cost per unit & Gamma/hadron rejection ($\sim10^{3}$ at a few TeV, idealized); effective area \\
Atmospheric and solar neutrinos, proton decay & Underground cavern with high photocathode coverage \cite{SuperK2003,HyperK2018} & Water attenuation; photocathode coverage; radioactive background & $e/\upmu$ separation; vertex and energy resolution \\
Antineutrino spectroscopy, diffuse supernova background, reactor monitoring & Gd-doped water; compact volume for reactors \cite{SKGd2022,NeutrinoAngra2015} & Dopant transparency; neutron-capture efficiency & Neutron-tagging efficiency; capture time \\
Space weather, muon radiography, soil moisture & Network of small, low-cost tanks \cite{LAGO2026} & Site-to-site calibration; environmental drifts & Rate stability; VEM calibration \\
\bottomrule
\end{tabular}
\end{table}

\subsection{Scalability and cost optimization}
\label{subsec:cost}

As arrays grow towards square-kilometer instrumented areas and detector masses towards hundreds of kilotons, cost per unit becomes the dominant design constraint. The principal cost drivers (tank manufacture, photosensors, water-purification plant, front-end electronics, and deployment logistics) must each be attacked to make the largest facilities affordable. The SWGO and LHAASO programs have demonstrated the value of modular, mass-producible designs and of exploiting economies of scale in tank and photosensor procurement \cite{SWGOManufacture2023,LHAASOWCDA2021}, while cost-driven concepts such as CHIPS pursue radical savings by reusing existing excavations \cite{CHIPS2015}. Establishing a low and predictable cost per detection unit is arguably the central engineering challenge for the next generation of large WCD arrays.

\subsection{Advanced photosensor development}
\label{subsec:future_photosensors}

Photosensors remain both a major cost and a major performance lever. Continuing development of large-area PMTs aims at higher quantum efficiency, better timing, and longer operational lifetime \cite{HyperKPMT2020,PMT20inchReview2025}. In parallel, the maturing of large-area SiPM arrays promises high photon-detection efficiency and excellent timing in a rugged package, provided their dark-count and dynamic-range limitations can be managed \cite{FBK_SiPM2019,SiPM_RICH2026}; hybrid readout schemes that combine the wide dynamic range of PMTs with the timing and efficiency of SiPMs are a natural avenue. For large water volumes, the decisive quantity is the cost per unit of effective photosensitive area. The works cited here do not provide a quantified comparison for SiPM arrays of the required size, so this remains an open question. Their higher photon-detection efficiency relative to PMTs (\SIrange{40}{60}{\percent} against \SIrange{20}{30}{\percent}) could reduce the required area by up to about a factor of two, but only if the dark-count rate, which needs cooling, and the limited dynamic range can be managed at that scale \cite{FBK_SiPM2019,SiPM_RICH2026}. The multi-PMT module, sitting between the single large tube and the SiPM array, offers a further point in this design space \cite{HyperKmPMT2025}. Which of these technologies dominates future WCDs will depend on the evolution of their relative cost as much as on their intrinsic performance.

\subsection{Machine-learning approaches}
\label{subsec:ml}

Machine-learning methods are increasingly applied to WCD data, both for event reconstruction and for classification. Convolutional and graph neural networks have been used to classify the particle content of WCD signals and to separate gamma-ray from cosmic-ray showers \cite{LAGOParticleClass2024}, to reconstruct the depth of shower maximum from the signals of the Auger tanks \cite{AugerDeepXmax2021}, and, in the neighboring technology of the IceCube neutrino telescope, to classify and reconstruct low-energy events \cite{IceCubeGNN2022}. Machine-learning surrogates are also being explored as fast simulation engines (Section~\ref{subsec:fast_sim}). These methods are particularly well suited to the large, structured datasets that WCD arrays produce and to the subtle, multivariate patterns that distinguish signal from background. Their main open issues are the dependence of the trained network on the simulation it was trained on, and hence on the hadronic-interaction models of Section~\ref{subsec:corsika}, and the need to propagate systematic uncertainties through the network. The reliability of these methods is not uniform. They are most reliable for classification and regression tasks that interpolate within the simulated range of energy and zenith angle, and for which the response can be validated against data that are always available, such as the atmospheric-muon (VEM) sample \cite{AugerCalib2006}, or against an independent measurement such as the fluorescence-detector $X_{\max}$ in hybrid events \cite{AugerDeepXmax2021}. They are not yet reliable for rare tails, for extrapolation outside the training range, and for composition-sensitive tasks, whose outputs inherit the muon-content uncertainty of the hadronic model used for training \cite{Albrecht2022MuonPuzzle}. As fast-simulation surrogates, they should replace the optical transport only after validation against the full simulation over the whole parameter range of interest (Sec.~\ref{subsec:fast_sim}). Their integration into real-time triggering and alert systems is an active frontier, with the promise of faster and more sensitive identification of transient events.

\subsection{Multi-messenger synergies}
\label{subsec:multi_messenger}

Finally, the wide field of view and continuous duty cycle of WCD arrays make them natural contributors to multi-messenger astrophysics. A wide-field water Cherenkov observatory can monitor the whole overhead sky continuously for transient gamma-ray emission, providing prompt alerts and follow-up for events flagged by gravitational-wave detectors, neutrino telescopes, and electromagnetic facilities \cite{HAWCCrab2017,SWGO2019}. The addition of SWGO to the southern sky, complementing HAWC and LHAASO in the north, will for the first time give near-complete water Cherenkov coverage of the transient gamma-ray sky, reinforcing the role of this detector technology in the coordinated, multi-messenger observation of the most energetic phenomena in the universe.

\begin{table}[htbp]
\centering
\caption{Summary of open challenges in water Cherenkov detection and the directions currently pursued to address them.}
\label{tab:challenges}
\small
\begin{tabular}{p{3.0cm}p{5.2cm}p{5.6cm}}
\toprule
Area & Open challenge & Direction pursued \\
\midrule
Cost scaling & Cost per detection unit for $\sim$km$^2$ arrays and $\sim$100\,kton volumes & Modular, flat-packed tanks; reuse of excavations; mass production \\
Water quality & Stable transparency over decades; biological growth; dopant uniformity & Multi-stage recirculation; in-situ monitoring; dopant-transparent loops \\
Photosensors & Cost and timing of large tubes; SiPM dark counts and dynamic range & MCP-PMTs, mPMT modules, cooled SiPM arrays, hybrid readout \\
Gamma/hadron separation & Muon tagging efficiency at low energy and large zenith angle & Double-layer tanks; hybrid scintillator/WCD arrays \\
Simulation & Photon-tracking cost; optical-property and hadronic-model uncertainties & GPU ray tracing; fast simulation; validation with calibration data \\
Reconstruction & Dependence of machine-learning methods on simulation & Domain adaptation; systematics-aware training \\
Operations & Real-time alerts and multi-messenger follow-up & Low-latency reconstruction and triggering \\
\bottomrule
\end{tabular}
\end{table}

\section{Summary and Conclusions}
\label{sec:conclusions}

Water Cherenkov detection has grown from its origins in early air-shower arrays and underground neutrino searches into one of the most versatile and productive techniques in experimental physics. This review has traced the technique from its physical foundations, the Frank--Tamm description of Cherenkov emission and the optical properties of water that govern the propagation of the signal, through the engineering of detectors that span more than four orders of magnitude in volume, the photosensor technologies that read them out, the reconstruction and calibration methods that turn their signals into physics, and the Monte Carlo frameworks that connect design to data. The survey of applications, from ultra-high-energy cosmic-ray arrays and wide-field gamma-ray observatories to giant neutrino detectors and emerging applied instruments, has shown how a single detection principle is adapted to a remarkable diversity of scientific goals.

Three cross-cutting lessons emerge. First, detector performance is set not by any single component but by the chain that runs from photon production to photoelectron detection (Eq.~\eqref{eq:npe}): the Frank--Tamm yield is fixed by nature, but the fraction of that light which becomes a usable signal is governed by the water transparency, the liner reflectivity, the photocathode coverage, and the quantum efficiency, each of which can degrade the others' gains if neglected. Second, geometry encodes physics: the choice between a single-layer tank, a double-layer muon-tagging design, an optically segmented pond, and a transparent ring-imaging volume is a choice of which particle-discrimination handle the detector exploits, and it is dictated by the science goal. Third, calibration and simulation are constitutive rather than ancillary: the vertical-equivalent-muon scale, the single-photoelectron response, and the Geant4 optical model are what make a tank of water into a quantitative instrument.

The real limitations that persist define the current research frontier (Table~\ref{tab:challenges}): the long-term stability of the water, the cost and timing of photosensors, the systematic uncertainties of the optical and hadronic-interaction models, and the trade-off between added capability and transparency in doped water. None of these is a fundamental barrier, but each is an area where incremental advances translate directly into physics reach.

With next-generation facilities such as SWGO, Hyper-Kamiokande, and JUNO now being built or commissioned, and with continuing innovation in photosensors, chemical doping, simulation, and machine-learning-based reconstruction, water Cherenkov detectors are set to remain central to particle and astroparticle physics for decades to come. Beneath this diversity, the radiation physics is common to all: every WCD, whatever its scale or purpose, rests on the generation, propagation, and detection of Cherenkov photons in water. It is hoped that by presenting the technology as a unified whole, this review will serve as a useful reference across the many communities that depend on it, and will help newcomers appreciate that the compact cosmic-ray station on a mountainside and the cathedral-sized neutrino detector deep underground are, at heart, the same instrument.

\FloatBarrier

\section*{Conflict of Interest Statement}

The authors declare that the research was conducted in the absence of any commercial or financial relationships that could be construed as a potential conflict of interest.

\section*{Author Contributions}
Conceptualization, literature review, figures, writing, and editing.

\section*{Funding}
This research was funded by the Fundação de Amparo à Pesquisa do Estado de São Paulo (FAPESP), via grant numbers 2021/01089-1, 2024/02267-9, and 2024/14769-9, and by the Conselho Nacional de Desenvolvimento Científico e Tecnológico (CNPq), grant numbers 403337/2024-0, 153839/2024-4, and 200164/2025-2.

\section*{Acknowledgments}
During the preparation of this manuscript, the author used Claude (Anthropic;
model Sonnet 5) to assist in generating the schematic figures. The author takes full responsibility for  the scientific content and accuracy of all figures presented.

\section*{Data Availability Statement}
No new data were created or analyzed in this study. Data sharing is not applicable to this article.

\bibliographystyle{unsrtnat-etal}
\bibliography{test}

\end{document}